%% file: sn-eyer.tex
\documentclass[sn-basic]{sn-jnl}

\usepackage{graphicx}%
\usepackage{multirow}%
\usepackage{amsmath,amssymb,amsfonts}%
\usepackage{amsthm}%
\usepackage{mathrsfs}%
\usepackage[title]{appendix}%
\usepackage{xcolor}%
\usepackage{textcomp}%
\usepackage{manyfoot}%
\usepackage{booktabs}%
\usepackage{algorithm}%
\usepackage{algorithmicx}%
\usepackage{algpseudocode}%
\usepackage{listings}%
\usepackage{tabularx}%

\usepackage{xspace}%
\usepackage[T1]{fontenc}%

\newcommand\gaia{\textit{Gaia}\xspace}

\newcommand{\edit}[1]{{{#1}}}

\begin{document}

\title[Machine learning methods for astronomical time series analysis]{Machine learning methods for astronomical time series analysis}


\author*[1]{\fnm{Laurent} \sur{Eyer}}\email{Laurent.Eyer@unige.ch}

\author[2]{\fnm{Nicholas} \sur{Chornay}} 

\affil*[1]{\orgdiv{Department of Astronomy}, \orgname{University of Geneva}, \orgaddress{\street{Chemin Pegasi 51}, \city{Versoix}, \postcode{1290}, \country{Switzerland}}}

\affil[2]{\orgdiv{Department of Astronomy}, \orgname{University of Geneva}, \orgaddress{\street{Chemin d’Ecogia 16}, \city{Versoix}, \postcode{1290}, \country{Switzerland}}}


\abstract{
One way to understand and unveil the mysteries of the Universe is to observe the same set of sources several times. It has indeed proved to be very useful, as celestial sources can vary on time scales commensurate with human ones. In this review, we examine the time-varying signals that are common in astrophysics and the various techniques used to analyse them, with a particular focus on the use of machine learning techniques for the analysis of time series photometry. We highlight some major multi-epoch surveys that have driven this analysis into the big data era, and describe how they address various challenges in improving our understanding of the observed celestial sources.

The discussion is viewed mostly through the lens of the \gaia mission, a multi-epoch, multi-instrument survey that repeatedly observed more than 2 billions sources over a decade. With this rich set of data, the \gaia consortium has produced some of the largest catalogues of variable sources in the field over the whole sky.
}


\maketitle

\clearpage
\pagestyle{myheadings}
\markright{Eyer \& Chornay}
{\small
\setcounter{tocdepth}{2} 
\tableofcontents
}

\clearpage

\input{sections/sect01_introduction}
\input{sections/sect02_signals}
\input{sections/sect03_surveys}
\input{sections/sect04_analysismethods}

\input{sections/sect05_machinelearning}

\input{sections/sect06_gaiahighlights}

\input{sections/sect07_conclusion}

\backmatter





\bmhead{Acknowledgements}

We would like to thank everyone who contributed over the years to the Gaia Data Processing and Analysis Consortium, especially those involved in \gaia CU7, the variability processing and analysis Coordination Unit and DPCG its associated Data Processing Center in Geneva. We thank A. Binnenfeld, D.W. Evans for their comments on parts of the manuscript. The scientific content of this review is original. ChatGPT was used to assist with stylistic improvements to the text (orthography, grammar, wording, and clarity) and to help identify potentially relevant references, which were subsequently assessed by the authors.
We are also grateful for the financial support provided throughout the years by the University of Geneva as well as by the Swiss State Secretariat for Education, Research, and Innovation (SERI), through the ``Mesures d'Accompagnement'', the Swiss ``Activit\'es Nationales Complémentaires'', and the ESA PRODEX program.




\section*{Declarations}

\bmhead{Competing interests} The authors declare no conflict of interest.

\phantomsection
\addcontentsline{toc}{section}{References}
\bibliography{sn-bibliography}

\end{document}

%% file: sections/sect01_introduction.tex

\section{Introduction}
Nature is often diverse and complex. In order to acquire knowledge in a scientific domain, it is essential to classify the natural phenomena that we observe.
This process allows us to discern what is essential and helps to determine if there is some order, some organisation in the observations, and thus to develop a representation of nature. 

Astronomy is a ``historical'' natural science and has been facing classification problems from its early developments. We recall here three classification problems related to stellar astronomy:
\begin{enumerate}
\item The classification of the brightness of stars by the ancient Greeks,
\item The Morgan--Keenan classification of stellar spectra
\citep{morgankeenenkellman1943}, and
\item The classification of light curves into variability classes,
\end{enumerate}
the last of which is currently undergoing an impressive expansion and is the focus of our review.

Indeed, we have been facing a booming period for optical surveys for more than two decades, producing ever-growing photometric time series data sets. One difficulty in this enterprise is that the observations are far from perfect. Their precision is finite, they cover only a part of what can be observed in time and wavelength, and they may also contain mistakes.
Furthermore, there is not always a perfect match (bijection) between the structure in the observations with the structure of the underlying physical processes.
There can be degeneracies, especially when dealing with partial data, so that different physical processes can produce similar observations. 
Therefore, improving every part of these three steps (observations, data classification methods, and physical models) is essential. When done well, a positive feedback loop takes place between the improved observations, better classification techniques, and advances in the understanding of the nature of the objects under study.

\begin{figure}[ht]
\centering
\includegraphics[width=\linewidth]{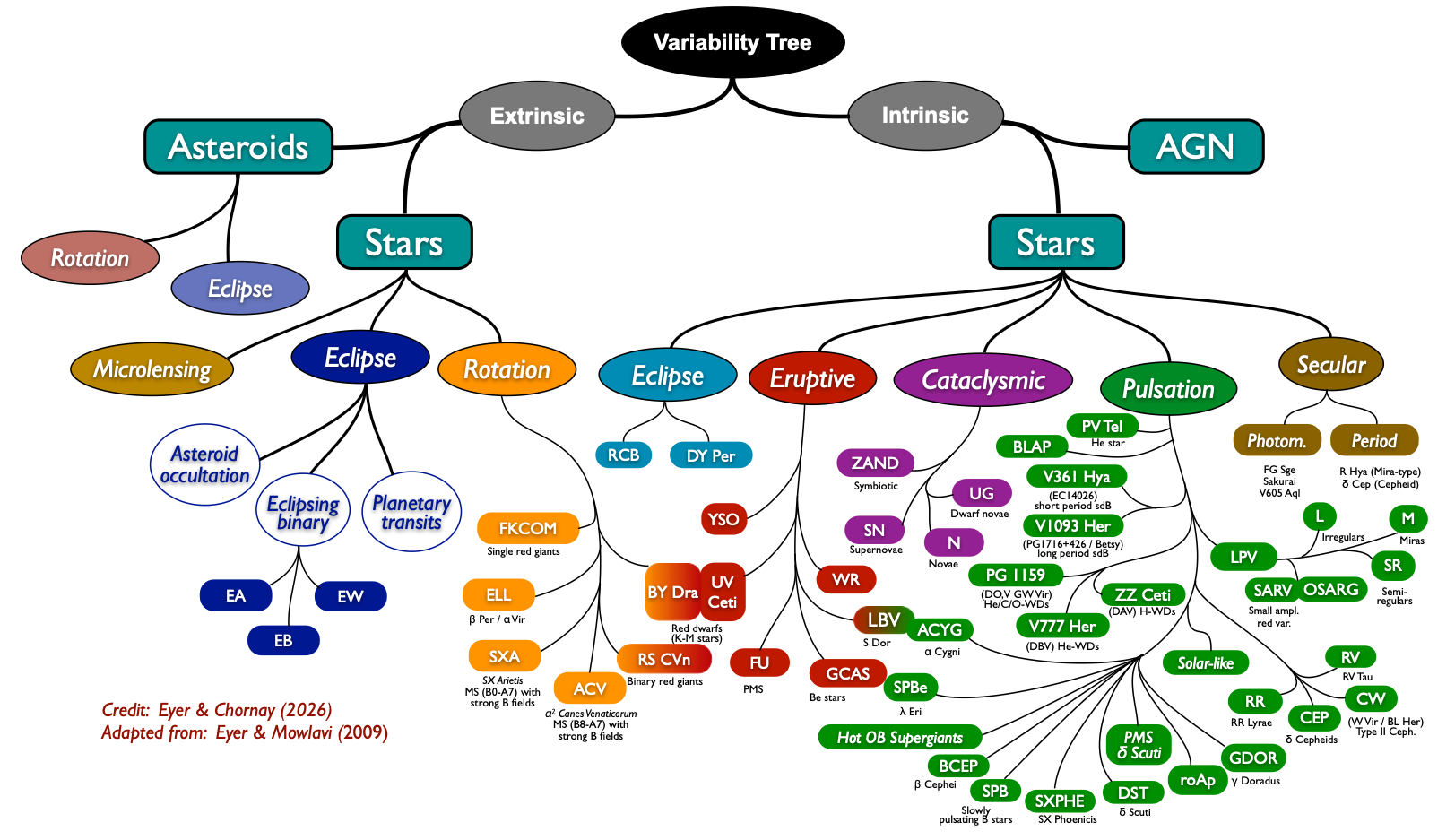}
\caption{A tree representation of the different variability classes usually found in the literature.}
\label{fig:VariabilityTree}
\end{figure}

To expand the sample and better classify the large variety of variable objects in the sky, see Fig.~\ref{fig:VariabilityTree} \citep[see also Fig. 1 of][]{eyer2019camd}, various improvements have been implemented over the years, such as: more precise information (higher signal-to-noise ratios due to bigger and better instrumentation and better calibration techniques), the inclusion of fainter objects that those improvements enable, the combination of different types of information (astrometry, multi-band photometry, spectroscopy), the use of denser sampling, longer time baselines, and so on. On the side of theory, stellar evolution and interior models, as well as stellar pulsation theory, are extremely active research topics that are maximally benefiting from observational breakthroughs \citep[see][for a review]{aerts2021astroseismologyreview}.

The analysis of astronomical data has never been straightforward, as we must rely on what exists in nature and it is near impossible to conduct experiments in the sense that one might in another field such as experimental physics or biology. However, the Universe is so rich and diverse that, by selecting the right sample of objects, we can often compensate for this limitation. This has motivated the development of a vast array of analysis methods over the years. Increasingly these methods utilise statistical and machine learning techniques (though the debate continues about where the boundary actually lies between the two). The field of Machine Learning is itself in an era of major transformation. Even though many techniques have been applied and impacted most domains of astronomy \citep{baron2019mlinastro}, there are still many new approaches and applications that are being developed.

One of the major optical surveys in the past decade has been the \gaia mission \citep{gaiacollaboration2016gaiamission}, which was launched by the European Space Agency (ESA) in 2013. Its primary objective, to deliver a multi-epoch census of more than one billion Milky Way stars, naturally relies on time domain observations, and the data collected by the spacecraft have generated a range of results, with applications including the three classical classification problems mentioned earlier: stellar magnitudes, spectral classification, and the classification of light curves. The latter task has been the focus of our group, the coordination unit 7 (CU7) of the \gaia consortium \citep{mignard2008gaiaconsortium}, with its associated data processing centre in Geneva (DPCG). That is, we are dedicated to the variability processing and analysis of the \gaia time-domain data.

The leitmotiv of this review is that the growth in knowledge benefits  when observational data, statistical or machine learning methods, and astrophysics expertises are put together.
In this review we look at the time-domain signals in astronomy, and the surveys that have provided a window into these signals.  We discuss the analysis methods used, both those more traditional and recent advances in machine learning. This discussion puts into context the methods and output of the \gaia mission. We highlight how \gaia science output has been driven by the application of these methods.

%% file: sections/sect02_signals.tex
\section{Signals in astronomy} \label{sect:signalsinastronomy}

In astronomy, a signal is typically based on a measurement of electromagnetic radiation\footnote{With notable exceptions, including gravitational waves, cosmic rays, and neutrinos.}, obtained with an appropriate detector. Of particular interest to us, especially in this article, are signals which vary with respect to time. Such signals exhibit a variety of behaviours and are generated through various astrophysical mechanisms. A fundamental scientific objective is to link these observations to the underlying physical processes, thereby inferring the physical properties of the source. These signals are generally continuous but are sampled by an instrument, resulting in an often unevenly sampled discrete time series that we need to interpret.

\subsection{Variable signals}
There is great diversity in the variable celestial sources, and many attempts have been made historically to organise them. The variability tree, as presented in Fig.~\ref{fig:VariabilityTree}, provides one such taxonomy, focused on sources that vary in brightness over time. The diagram combines variability classes that were historically derived by different people. The class definitions are somewhat heterogeneous in nature; some are based purely on data properties, while others are rooted in physical processes. There are over 100 different classes and sub-classes. Our hope is that with an in-depth analysis of data from surveys such as \gaia, LSST, TESS, and PLATO, that we will be able to further revise such classification schemes and improve our understanding of the variable physical phenomena.

But first a warning: this diagram is typical of those in the natural sciences, such as in botany or zoology, and, as such, suffers from limitations. For instance, certain classes are not clearly separated and exhibit more continuous behaviours. Some classes defy traditional classification schemes, much like, in the "animal kingdom", the platypus (Ornithorhynchus anatinus), which challenges categorisation as it is an egg-laying mammal.
It is also important to note that some classes are a mixture of diverse physical behaviours such as the RS CVn stars, which are binary stars showing chromospheric activity, possibly having spots and flares, and in certain cases showing eclipses if well oriented to the observer. 
However, very clearly, we should not disregard such classification attempts of variable sources due to the existence of some categories that challenge the classification framework.

The highest-level split is into intrinsic and extrinsic phenomena. Intrinsic phenomena refer to changes in a star's brightness properties that originate from within the star itself. These variations can occur in various forms, including pulsations, cataclysmic events, eruptions, and secular evolution. These phenomena can originate from the star's interior, surface, or its atmosphere.

Extrinsic variability is a form of variability that is not due to a change of the star itself, but to geometrical or external effects with respect to the observer, such as the rotation of a spotted star, tidal distortions (causing ellipsoidal variability) by a small and massive companion, eclipses in binary systems, and microlensing (which occurs when a massive compact object passes between a star and the observer).

Even this proposed high level division of extrinsic versus intrinsic phenomena encounters difficulties: what to think of the R CrB stars, which suddenly become highly obscured by the dust they produce.
We can probably debate whether this is intrinsic or extrinsic variability. Spots are another such grey area. They are features of the star itself, but the observed variability is usually, but not always, dominated by stellar rotation rather than changes in the spots (like their appearance, disappearance, or migration). Thus, the pure rotation-induced variability depends on the observer’s perspective relative to the star’s rotation axis.

\subsection{Some types of signals}
Before we dive into the origins of astrophysical signals, we can broadly classify them into three main categories from their global behaviour. There are three simple groups: transients, deterministic (periodic) signals, and stochastic signals.

\subsubsection{Transients}
\begin{figure}[ht]
    \centering
    \includegraphics[width=\linewidth]{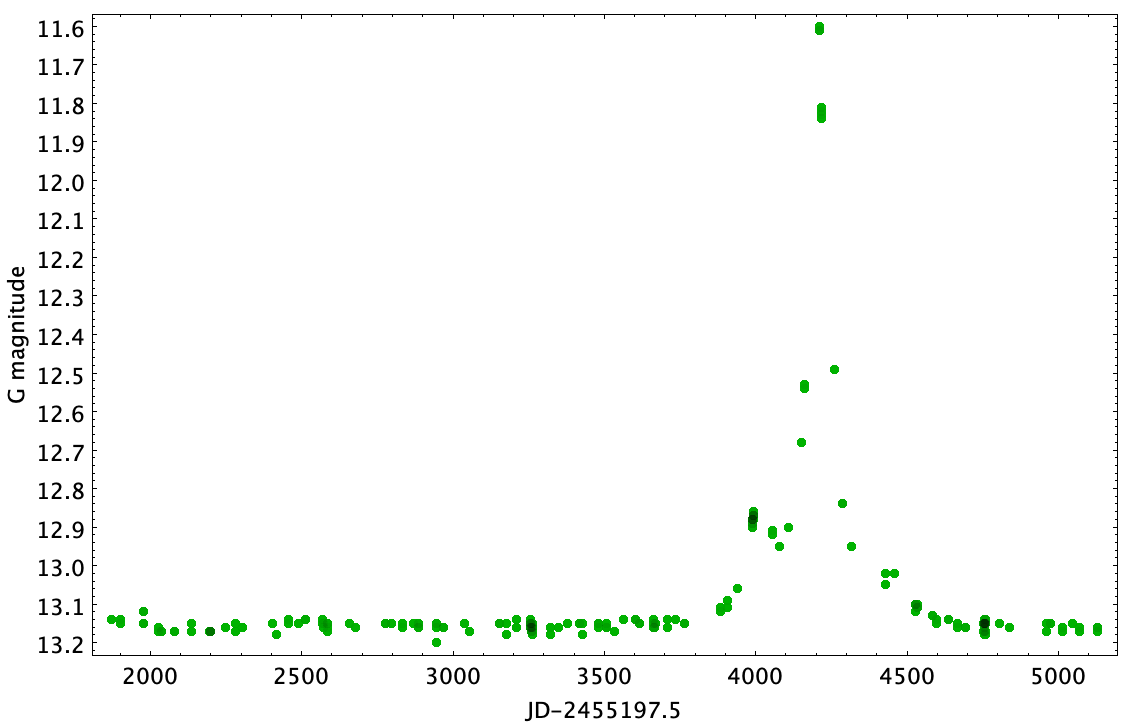}
    \caption{\edit{Microlensing event Gaia20fnr, alerted by the Gaia Science Alert system. We note an early, smaller peak, suggesting that this could be a binary-lens microlensing event \citep{wicker2026microlensing}. Here Gaia Science Alert system spans the 10 years of \gaia data.}}
    \label{fig:microlensing}
\end{figure}

Transients are variable phenomena in which the strongest variability is present only for a limited amount of time, though the length can be very long (but typically on human timescales). They can have an intrinsic or extrinsic origin. Supernovae, most important for the distance scale, present intrinsic, even destructive behaviour. The underlying nature of transients can vary widely, for example microlensing, gamma ray bursts, or R Coronae Borealis stars. \edit{As an example of transient, we display in Fig.~\ref{fig:microlensing} a beautiful microlensing as observed by \gaia taken from the Gaia Science Alert data \citep{hodgkin2021gaiasciencealert}}. There are also recurrent transients in which a star spends most of its time in a quiet, or quiescent phase and from time to time exhibits some eruption or other form of brightening, as in the cases of recurrent novae, Be stars, and FU Orionis stars. In itself, transient phenomena show a huge variety of behaviours and time scales.

\subsubsection{Periodic} \label{sect:periodicsignalsinastronomy}
\begin{figure}[ht]
    \centering
    \includegraphics[width=\linewidth]{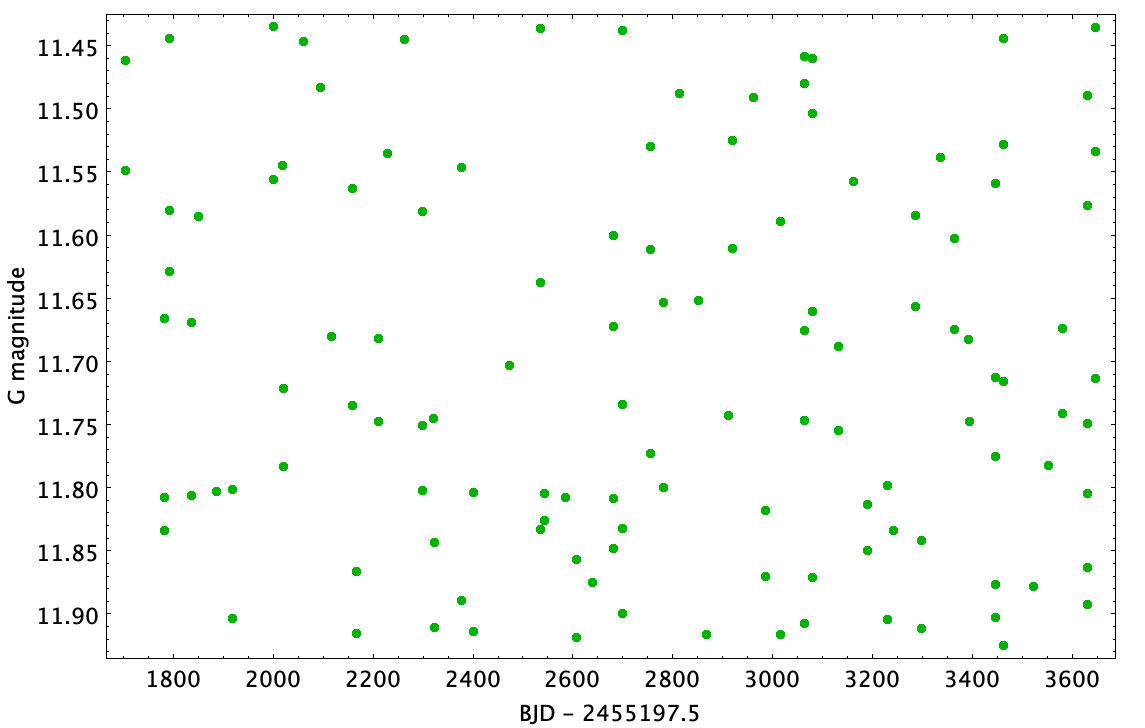}
    \caption{\edit{Light curve, i.e. apparent magnitude as a function of time of the star \gaia DR4 5818849597035446528}}
    \label{fig:rrl_lc}
\end{figure}

\begin{figure}[ht]
    \centering
    \includegraphics[width=\linewidth]{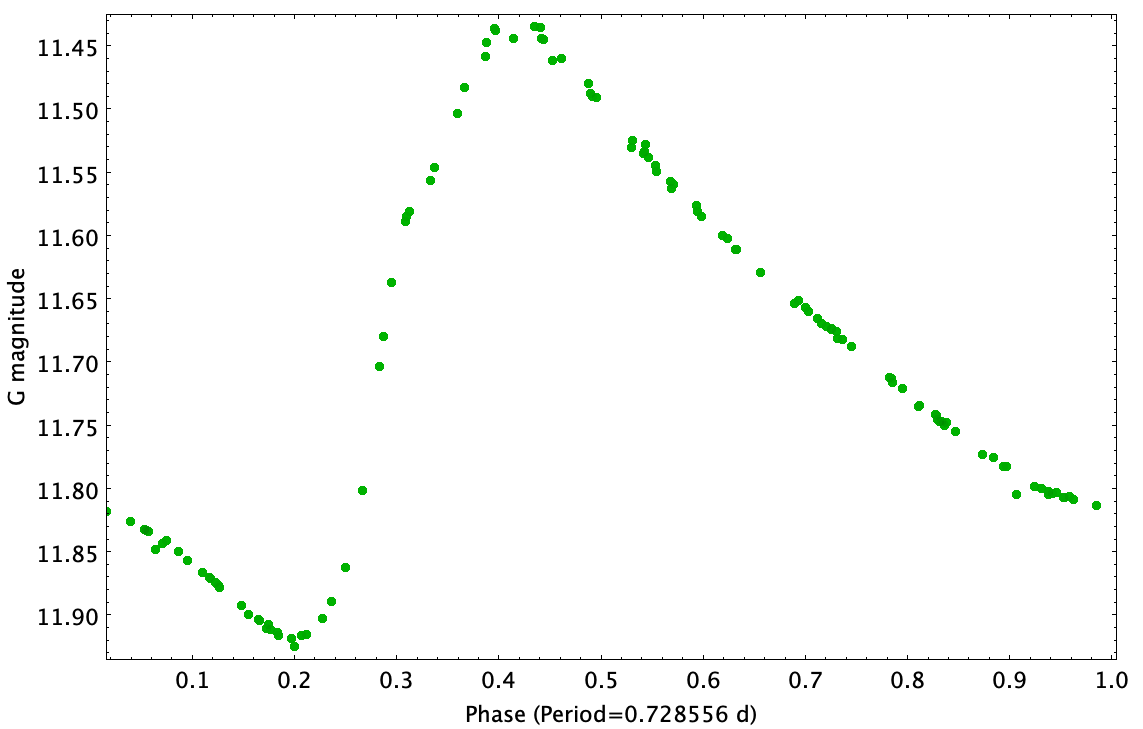}
    \caption{\edit{When the folded curve is produced with the correct period, here 0,728556 days, then the data seem very coherently behaved.}}
    \label{fig:rrl_fc}
\end{figure}

\begin{figure}[ht]
    \centering
    \includegraphics[width=\linewidth]{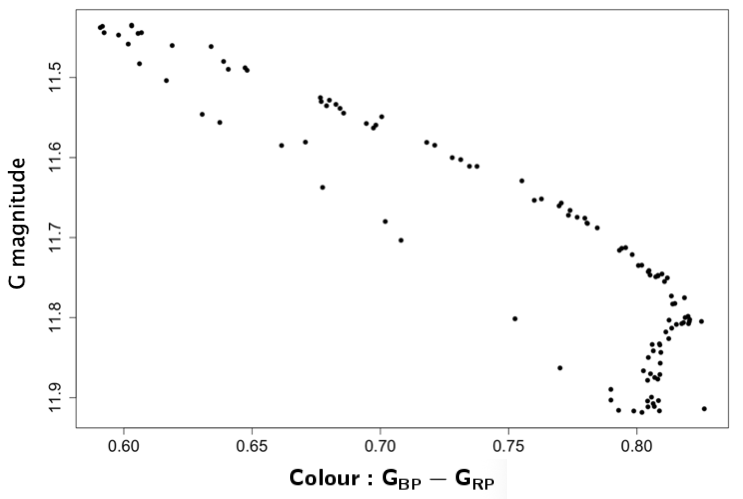}
    \caption{\edit{A very neat aspect with \gaia, as measurements are taken nearly simultaneously, is that we can also produce a colour--apparent magnitude diagram, and see that the variable phenomenon produces a loop.}}
    \label{fig:rrl_loop}
\end{figure}

\edit{Periodicity is, at its core, a straightforward concept: a signal $s(t)$ is periodic if it satisfies the condition $s(t) = s(t+P)$, where $P$ is the period.
Let us consider the brightness (apparent magnitude in the G band) of the star \gaia DR4 5818849597035446528. The light curve is shown in Fig.~\ref{fig:rrl_lc}. If we fold the data with a period $P$, that is, plot the time modulo the period (here 0.73 days), we obtain what is usually called the folded light curve (Fig.~\ref{fig:rrl_fc}).
One of the advantages of \gaia is that, because photometric measurements in different bands are obtained nearly simultaneously, we can also construct a colour-magnitude diagram and see the resulting loop, even without knowing beforehand that the system is periodic (Fig.~\ref{fig:rrl_loop}). As the star becomes brighter (ascending branch), it also becomes bluer. }

\begin{figure}[ht]
    \centering
    \includegraphics[width=\linewidth]{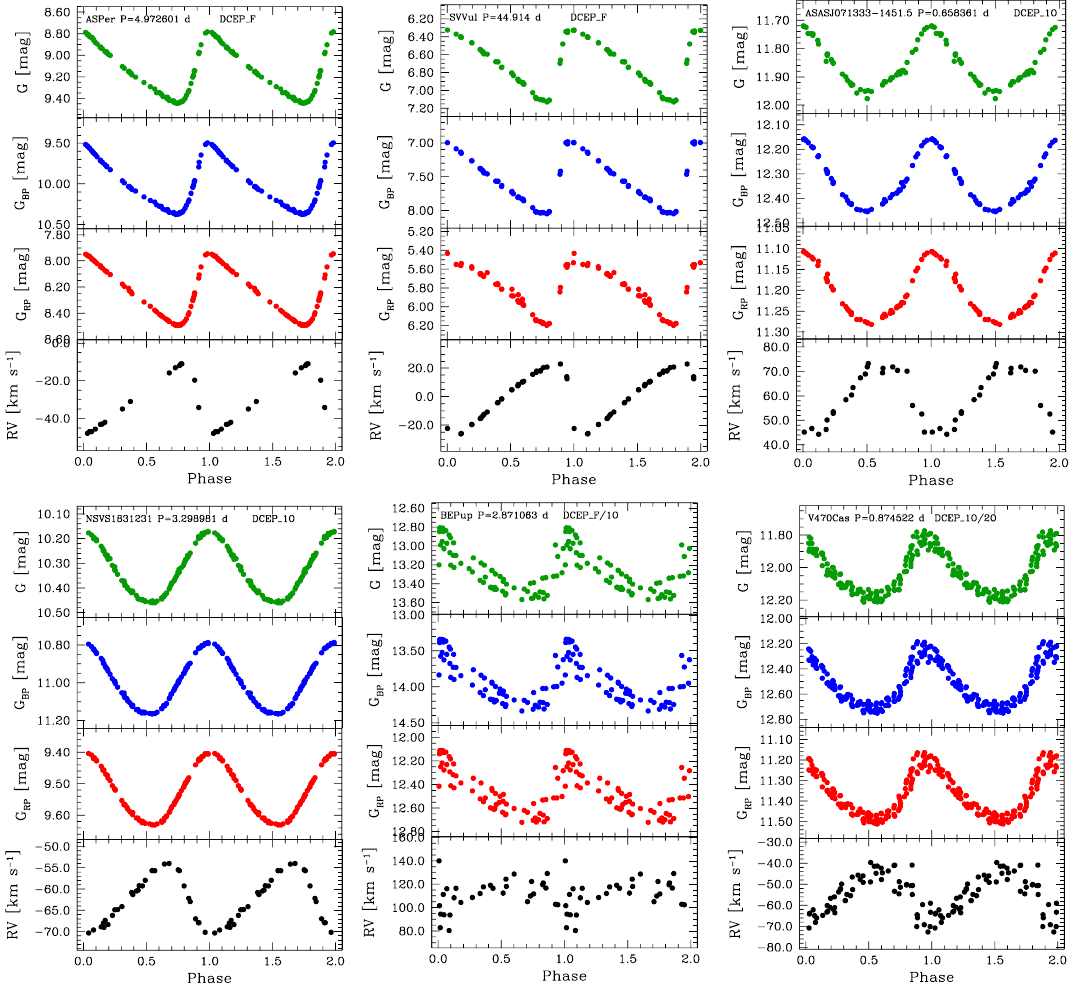}
    \caption{\edit{Classical Cepheid light curves (in broadband, represented by green, and blue and red) and radial velocity curves (black points) taken from \gaia DR3. Image reproduced with permission from \cite{ripepi2023dr3cepheids}, copyright by the author(s).}}
    \label{fig:dcep_lcs}
\end{figure}

Beyond the mathematical principle, periodic signals are common in nature and can be caused by several physical phenomena:
\begin{itemize}
\item Pulsating/oscillating stars. One of the most well-known variable star types is the Cepheid \edit{(Fig. \ref{fig:dcep_lcs})}; these stars present radial pulsations and are used to establish the distance scale via a period-luminosity relation. \edit{The example we showed to introduce the light curve, folded curve and the loop, is also a well know type, an RR Lyrae star. The pulsations of Cepheids and RR Lyrae stars have large amplitudes.} Though less dramatic, the oscillations of our own Sun are also very well known, and allow us to probe the properties of its interior, and thus its age.
\item Induced by rotation and inhomogeneities on the surface typically faint or bright spots. In some stars the spot structures are stable on the long term, such as in many Ap stars. In some other stars, such as the Sun, the spots are changing and migrating.
\item Eclipses by another star or a planet (referred to as transits) are also a periodic phenomenon.
\item It is worth mentioning also here radio astronomy with pulsars which are fast rotating neutron stars that emit rotation directional electromagnetic radiation, depicted as the lighthouse model \citep{lorimer2008}. They are characterised by extremely short periods from milliseconds to seconds.
\end{itemize}

However, nature's intricacies far surpass this straightforward notion. There are multi-periodic signals, quasi-periodic signals with amplitude or phase (or both) changes. There are drifting periods, etc. There are signals which have at the same time some periodicities and some stochastic parts.

Even the most famous  periodic variable sources, the Cepheids, have deviations from strictly periodic behaviour. 
There are for example the secular variations, a drift in the Cepheid's period caused by the structural change of the star caused by its own evolution. This period change can be a stringent test to stellar evolution models \citep{Pietrukowicz2001, Rodrguez-Segovia2022}.
The Cepheids present also cycle to cycle variations in their radial velocity \citep{Anderson2016} and this has a potentially important impact on the Baade-Wesselink method to determine the radius and mass of the Cepheids if the photometric and radial velocity measurements are not simultaneous. 
Many other pulsating variables show deviations of strict periodicity, we may cite here two other cases the $\delta$\,Scuti stars which often show amplitude modulation \cite{bowman2017}, or the RR\,Lyrae stars with the famous Blazhko effect
\citep{blazko1907,jurcsik2009, buchler2011}.

As already mentioned, if, the spotted stars like Ap stars have generally stable spots, other stars have spots that migrate and/or appear/disappear, such as pre-main sequence stars, and stars like the Sun. This creates variable signals where all the parameters may have changes in period (if there are meridional variations), amplitude (size evolution of the spots), phase (by the appearance and disappearance of spots).

For exoplanets, deviations from strict periodicity in transit timing have been scientifically fruitful (named Transit Timing Variations -- TTV), as they allow for the detection of additional planets and potentially moons \citep{sartoretti1999}.

\subsubsection{Stochastic}
A stochastic process is a very general term to describe the time variability of a (several) random variable(s). The most well known of these processes is the random walk, for which the next step depends only on the current position, it is part of the more general process known as Markov processes. Gaussian processes are stochastic processes that can be described by probability distributions that are Gaussian.

\begin{figure}[ht]
    \centering
    \includegraphics[width=\linewidth]{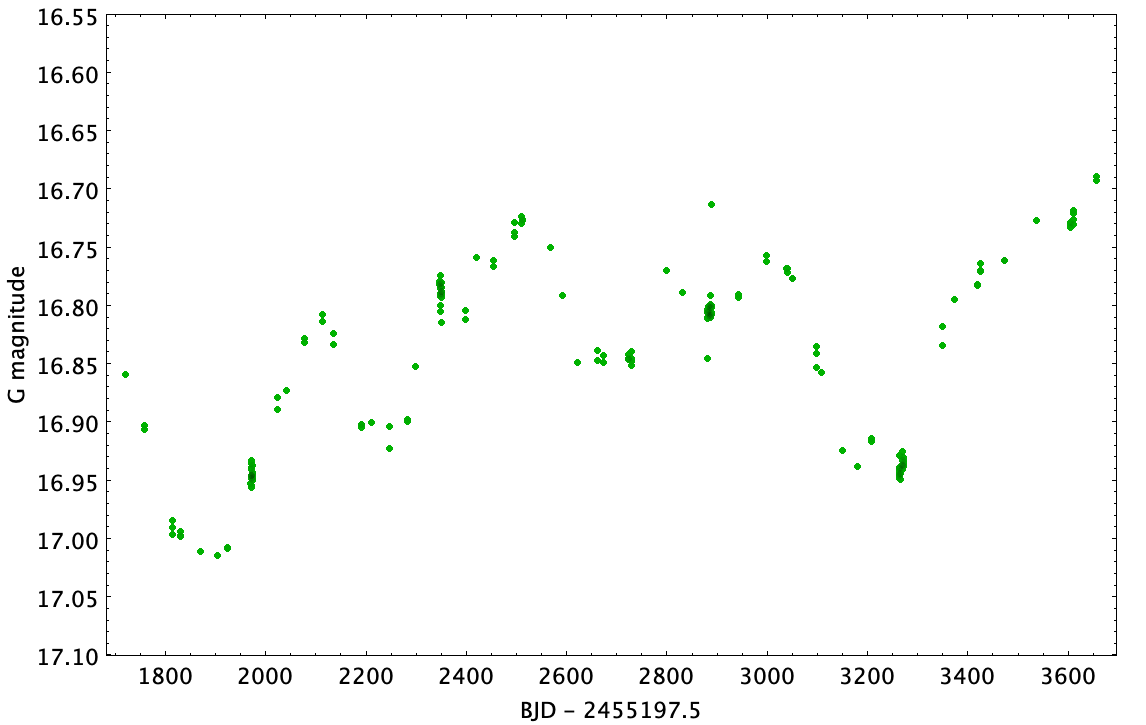}
    \caption{\edit{The AGN UVQS J170043.71+223700.2 with \gaia DR4 data, a typical example of stochastic phenomenon.}}
    \label{fig:agn}
\end{figure}

Active Galactic Nuclei (AGN) are a good example of stochastic variability \citep{Kelly2009, MacLeod2010}; they are characterised by a time scale and an amplitude of variation. Some of these properties can be determined by a Fourier transform or through a structure function. Still, periodicity may have been found in AGNs \citep{graham2015}, reminding us again that often these divisions are more theoretical simplifications. \edit{We give in Fig.~\ref{fig:agn} the example of the AGN, UVQS J170043.71+223700.2}. 

\subsubsection{A note}
The observations of a periodic signal can be modelled by a stochastic process as well as that the observations of a stochastic process can be modelled with a Fourier series. That is, we can model a signal as periodic with a period longer than our observing baseline. Obviously what is important for the choice of model to make sense and be adequate is that it in some way corresponds to the underlying physical mechanism (one test being that it explains future observations).

\subsection{Measurements}

Signals in astronomy are tightly coupled to the methods of measuring them. Thus, measurement in time-domain astronomy has two important aspects: the type of the measurement itself, and the times at which it is conducted, that is, the sampling.

\subsubsection{Type of measurements}
As already mentioned, there are three main observation methods: astrometry, photometry, and spectroscopy. These methods can produce univariate time series, where each time point is linked to a single value, such as a measurement in one photometric band or a radial velocity. In astrometry, the data is usually bivariate, with each time point corresponding to two coordinates of a sky position.
There are also the situations where each time point is associated with a vector, a spectrum. This is a domain that appears currently underdeveloped in astronomy, but with the advent of large multi epoch spectroscopic surveys, such as \gaia, CubeSpec \citep{bowman2022}, and WST \citep{mainieri2024}, this will change. Some techniques are being developed to treat these vectors, such as in \citet{binnenfeld2022}.

\subsubsection{Type of sampling}
Although we are in a golden age of large surveys (see next section), it is not (yet) possible to continuously observe the entire celestial sphere all the time, at least not at a useful depth or resolution. Thus the signals that we observe are necessarily incomplete. Any practical strategy of collecting data (be it photometry or otherwise) must consider tradeoffs between a number of competing factors: signal to noise ratios, survey depth (the faintest sources that can be usefully observed), temporal resolution, spatial resolution, sky coverage, and data volume. Moreover, the entire celestial sphere is not even visible from one location on Earth. A single telescope can only observe at night (though multiple telescopes in different geographic locations can combine data). Even space-based telescopes have limitations: it is obviously difficult to observe stars in the direction of the Sun.

Thus, it is necessary to adopt an observing strategy, ideally one that provides the most useful sampling and other properties of data for the scientific objective. For periodic sources, an ideal sampling is random with a mix of time scales between observations; otherwise there are problems of aliases (typically arising from day/night cycle on ground) related to the Nyquist limit \citep[though it is pushed higher with irregular sampling;][]{eyerbartholdi1999nyquist}. 

The irregular sampling of observations can affect period detection in several ways. It is important to distinguish between different cases, as they have different interpretations.

First, genuine periodic signals can be introduced by the observing conditions, such as seasonal effects or airmass variations. These are sometimes referred to as spurious signals, though they are real; the term ``unwanted'' would be more appropriate (if you want to study the star).
Beyond these unwanted signals, several distinct aliasing-related issues can arise:

\begin{itemize}
\item A real periodic signal is present, but the detected period is shifted to an incorrect value. This is the classical aliasing problem.
\item A signal is present in the data but it is not periodic, still a significant period is detected. For instance, a long-term trend in ground-based observations can lead to the false identification of a one-day period.
\item The algorithm used, or some unfulfilled underlying hypotheses, may produce a replication of the spectral window, here without any real signal being present.
\end{itemize}

The detailed analysis with simulations shows sometimes amusing effects for example the ability to detect signal can be a bit higher when the signal property is near the sampling as shown by \cite{pont2006transitdetectprobability}.

For transients, regular, frequent sampling is beneficial, but also good sky coverage, to maximise the chance of detecting a transient event early in its evolution so that it can be followed up. In either case, there is a trade-off between the depth of the survey and other factors, as the longer integration time required both reduces the time resolution and the number of observations. Depending on the instrument, longer exposures may preclude observations of bright sources, due to the limited dynamic range of the detector. On the other hand, a larger number of observations requires more storage space and slows down analysis.

For example, TESS observes a sector of sky continuously (every 2 minutes) for about a month at low spatial resolution and only extracts pre-selected bright targets of scientific interest in order to limit data volume (typical of space-based observatories with continuous observations).

\edit{The \gaia survey achieves both great depth and a high dynamical range, reaching 21 magnitudes between the faintest and brightest sources. This is achieved via two aspects of the design: the flux is measured across up to 9 CCDs during a field of view transit (the crossing of a source across the CCD array as the spacecraft rotates), and a gating system is used to reduce the integration time per-CCD (from its maximum value of several seconds down to hundredths of a second, with steps in between) and thereby avoid saturation for bright sources.}

\subsection{Perturbations of the celestial source signal}

The path of a photon from a celestial source can be affected by many phenomena, such as the outer layers of the star itself, the interstellar medium, the atmosphere (if observed from Earth), and the observing device. At the same time, the signal recorded by the detector includes contributions that are not intrinsic to the observed source, such as neighbouring sources, unresolved stars, diffuse Galactic light, zodiacal light, cosmic rays, airglow, scattering, and condensation trails of planes (contrails). More recently, concerns have also arisen from artificial satellite trails. Furthermore, data reduction and calibration details may also affect the result, generating biases. Thus, both data acquisition and data reduction can introduce unwanted signal, noise, or both.
Some surprising effects should be taken into account such as the speed of the shutter, particularly for short exposures.

With \gaia , there are many perturbing phenomena, that can come either from the way the data is taken or from the data reduction. 
First, the spacecraft is continuously rotating and the reading mode of the CCDs is in TDI (Time Delayed Integration) synchronised with the spacecraft spinning. Second, two fields of view are superimposed on each other on the same focal plane. The background can therefore change significantly depending on the position of the field of view: let us imagine an isolated star in the Galactic halo while the other field of view sees the Galactic bulge. Because of onboard memory limitations, some data could have been dropped (typical for the dense bulge region). Because of the limited data transfer rate from L2 to Earth, it is not possible to transmit the full CCD data (nearly one billion pixels) every 4.85 seconds to Earth. Instead, stars are first detected onboard, and only small postage stamp images are transmitted, with pixels binned in the across-scan direction for fainter sources.
As another example in the way the data is particularly processed: no real flat-fields are done. \edit{Instead, \gaia is largely self-calibrated based on its science observations, capturing sensitivity variations across the detector and tracking them over time \citep{carrasco2016gdr1photcalibration} -- } as Scott Tremaine phrased it (priv. commun. 2019): there are no flat-fields with \gaia, but star-fields. But the list of examples can go on and on, with radiation damage, effects of saturation, windowing scheme, gating, etc\ldots

\subsubsection{Random noise}
A measurement of a physical quantity made with an instrument carries some level of uncertainty. Noise reduces the precision of the measurement and may blur the signal being measured. It is an unavoidable aspect of scientific measurements. This noise also leads to a propagation of uncertainty in quantities derived from these noisy measurements. In general, noise affects the attributes/features in Machine Learning methods.

Often, noise is considered as IID (Independent and Identically Distributed) and is modelled by a normal distribution
$\mathcal{N}(\mu,\sigma^2)$, where $\mu$ is the mean and $\sigma^2$ the variance. 
In the case of IID, the noise is a white noise.

However in astronomy, even at this high-level description there are caveats to be noted:
\begin{itemize}
\item The photon noise may dominate, especially when observing faint sources, can be modelled by a Poisson distribution,
$\operatorname{Poisson}(\lambda)$,
where $\lambda$ is the mean.
Note that the variance is also $\lambda$. 
Poisson noise is semi-positive definite, i.e. its value is null or positive.
Extreme care should be taken, because the reality is that other non semi-positive definite noises may be present and any procedures to estimate a quantity should not reject negative values.
The bias, called hockey stick, in Figure 15 of \cite{evans2018} in \gaia DR2 (and also present in DR3) data is such an example.

\item There are random effects which are correlated: variation of the airmass during intra-night \citep[e.g.,][]{kruszewski2003refractioncorrection}, weather conditions changing the atmospheric properties (day to day), seasonal effects (yearly), and one-off events such as
volcanic explosions (Pinatubo, El Chichon, etc.). There can also be instrumental effects, such as differences in pixel sensitivity \citep[e.g.,][]{aigrain2015keplergp}. All these effects can introduce a red noise, that is a noise with higher amplitude at lower frequencies. This particular example of red noise shows the ambiguity of what is the noise and what is the signal. The noise for one is the signal of the other. For instance, in exoplanetary detection the red noise can be the activity of the star. Several techniques have been proposed to correct for such noise \citep[e.g.,][]{tamuz2005sysrem, mazeh2009corotsystematics}. 
\end{itemize}

\subsection{Properties of the variable sources and broad classification schemes}

We can hint that some simple classification schemes may work well, since the properties of some variability classes tend to form natural clumps, groups in basic 2- or 3-dimensional diagrams of observable quantities. In the following, we explore some of the simplest diagrams that show this.

\subsubsection{HR diagram}
The Hertzsprung–Russell (HR) diagram reflects the underlying properties of star temperature and luminosity, typically represented by colour and absolute magnitude (or apparent magnitude for stars at similar distances). 

Although several factors can shift a star position in the diagram, including interstellar extinction and reddening, multiplicity, metallicity, and rotation (depending on whether the star is viewed pole-on or equator-on), the combination of HR diagrams with multi-epoch observations reveals the regions of stellar variability and stability.

\begin{figure}[ht]
    \centering
    \includegraphics[width=0.8\linewidth]{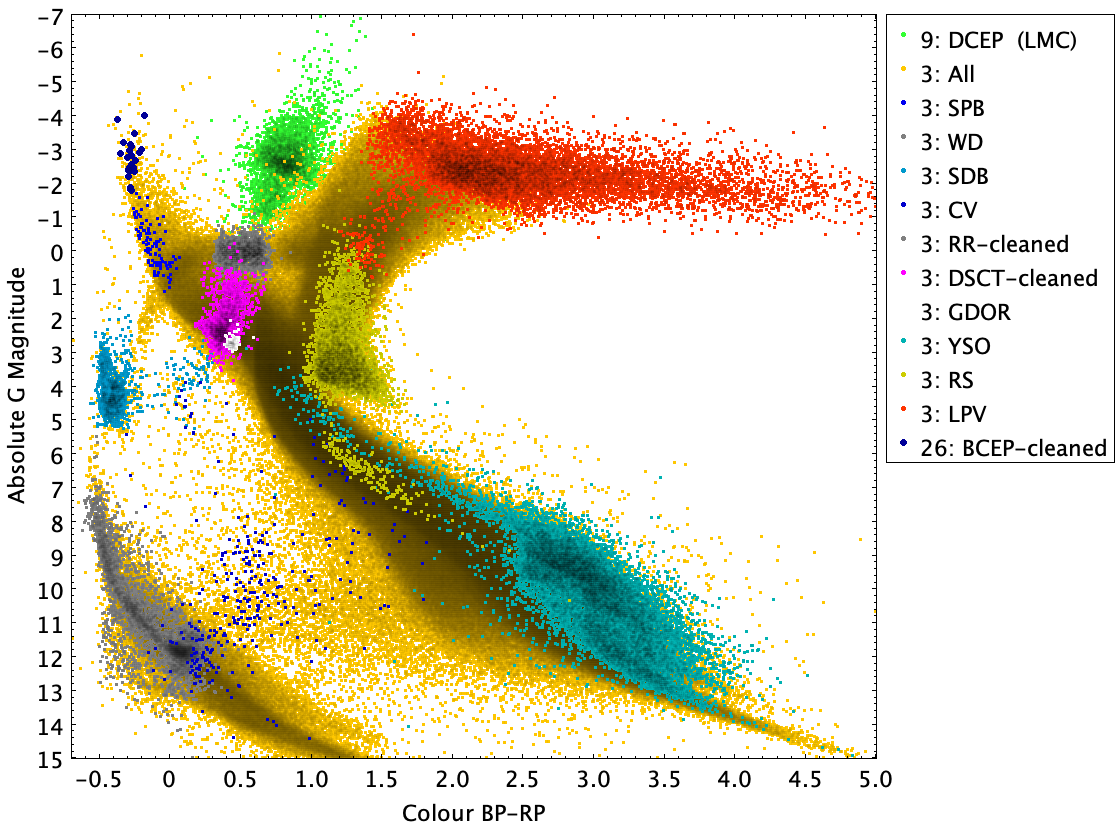}
    \caption{Positions of sources in the colour–magnitude diagram, colour-coded by variability type. The diagram is realised with low high quality data, with a correction with the extinction.}
    \label{fig:variabeinhrdiagram}
\end{figure}

Figure~\ref{fig:variabeinhrdiagram} illustrates the locations of several classes of variable stars. The diagram is both aesthetically appealing and scientifically rich. In particular, the distribution of pulsating stars traces the various instability strips. These can be modelled in detail and confronted with observations, providing stringent tests of stellar structure and evolution models, as well as of pulsation theory.

\subsubsection{Period amplitude relations}
\begin{figure}[ht]
    \centering
    \includegraphics[width=0.8\linewidth]{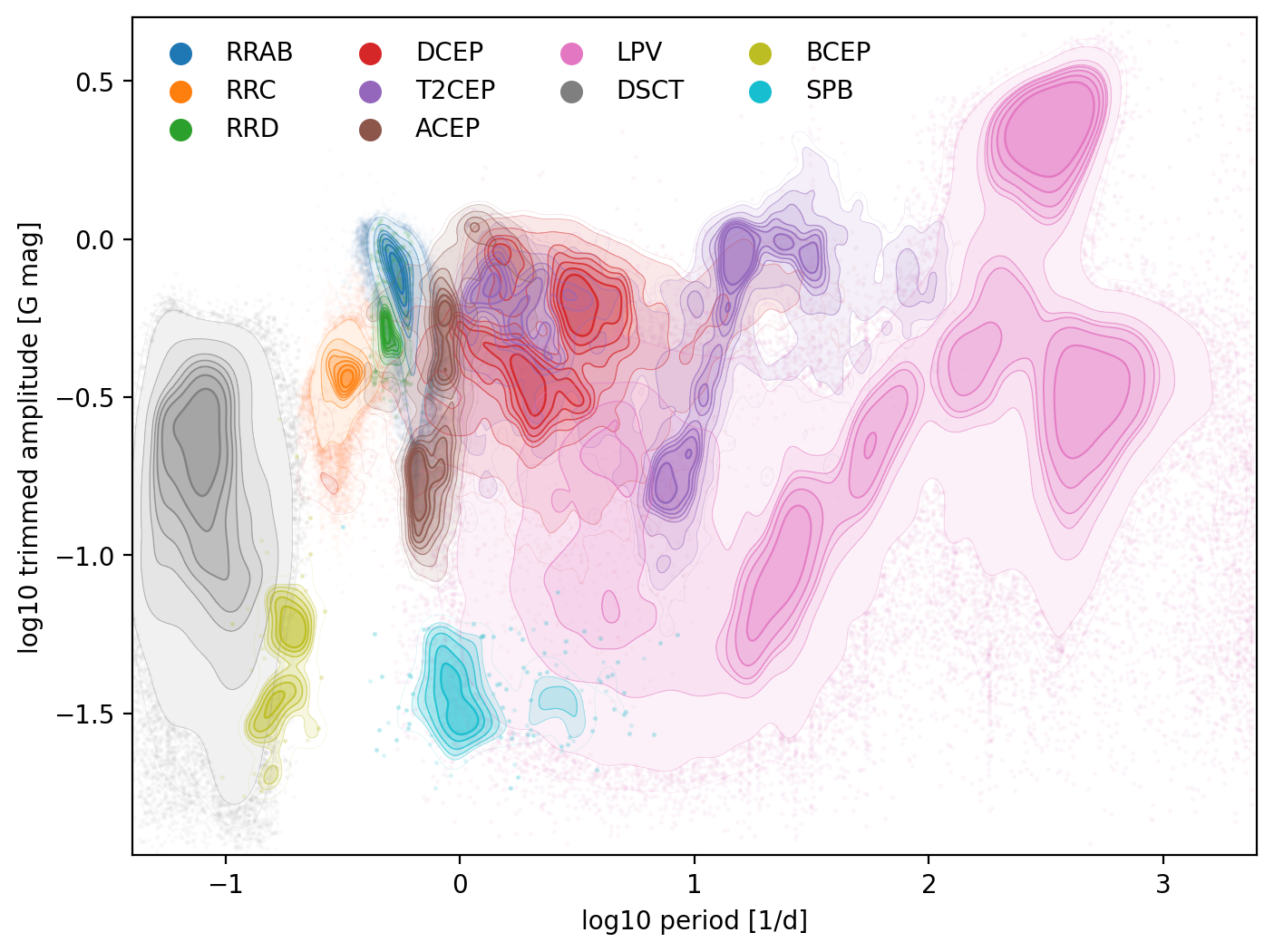}
    \caption{\edit{Period amplitude diagram for several pulsating star types from \gaia data.}}
    \label{fig:periodampltuderel}
\end{figure}

Many pulsating stars are characterised by a period and an amplitude. These quantities are independent of distance, although subtle effects can arise from cosmological corrections \citep[see, e.g.,][]{anderson2019periodredshifteffect}. Of course, the measured amplitude also depends on the photometric system used for the observations. In addition, both amplitude and period may vary with time, so their values can depend on the portion of the signal being analysed.
Metallicity can also affect these properties. Mixing populations of the same variability type but with different metallicities may blur such relations.
Despite all this, diagrams of log(period) versus log(amplitude) are striking, see Fig.~\ref{fig:periodampltuderel}. Some types of variables, such as long-period variables and Cepheids, show larger amplitudes at longer periods. Others, such as RR Lyrae stars (Bailey type ab), show the opposite trend: shorter periods correspond to larger amplitudes. 

\subsubsection{Location in the Milky Way}
As the formation process of the Milky Way follows some organisation such as in-situ formation, mergers and secular evolution, the properties of stars varies according to their location. Baade introduced the Population I and II stars, but this notion is obviously too crude. Nevertheless, it remains useful in some cases. For example, the young, massive, metal-rich Classical Cepheids belong to Population I and are found primarily in the Galactic disc, whereas the old, metal-poor RR Lyrae stars are Population II objects, predominantly found in the halo and globular clusters. Position can be associated with finer stellar proprties such as metallicity, age, or belonging to a stream or (globular or open) clusters.

\subsubsection{Period--luminosity relations}
Several pulsating stars follow period--luminosity relations. For many of them, this occurs because the period of a given pulsation mode is inversely proportional to the star's square root mean density. In various regions of the HR diagram, stars with higher luminosity tend to have greater masses. This occurs for example for stars on the main sequence and those in the Hertzsprung gap. In these stars, higher mass corresponds to lower density, so stars with longer periods are more luminous. 

\begin{figure}[ht]
    \centering
    \includegraphics[width=\linewidth]{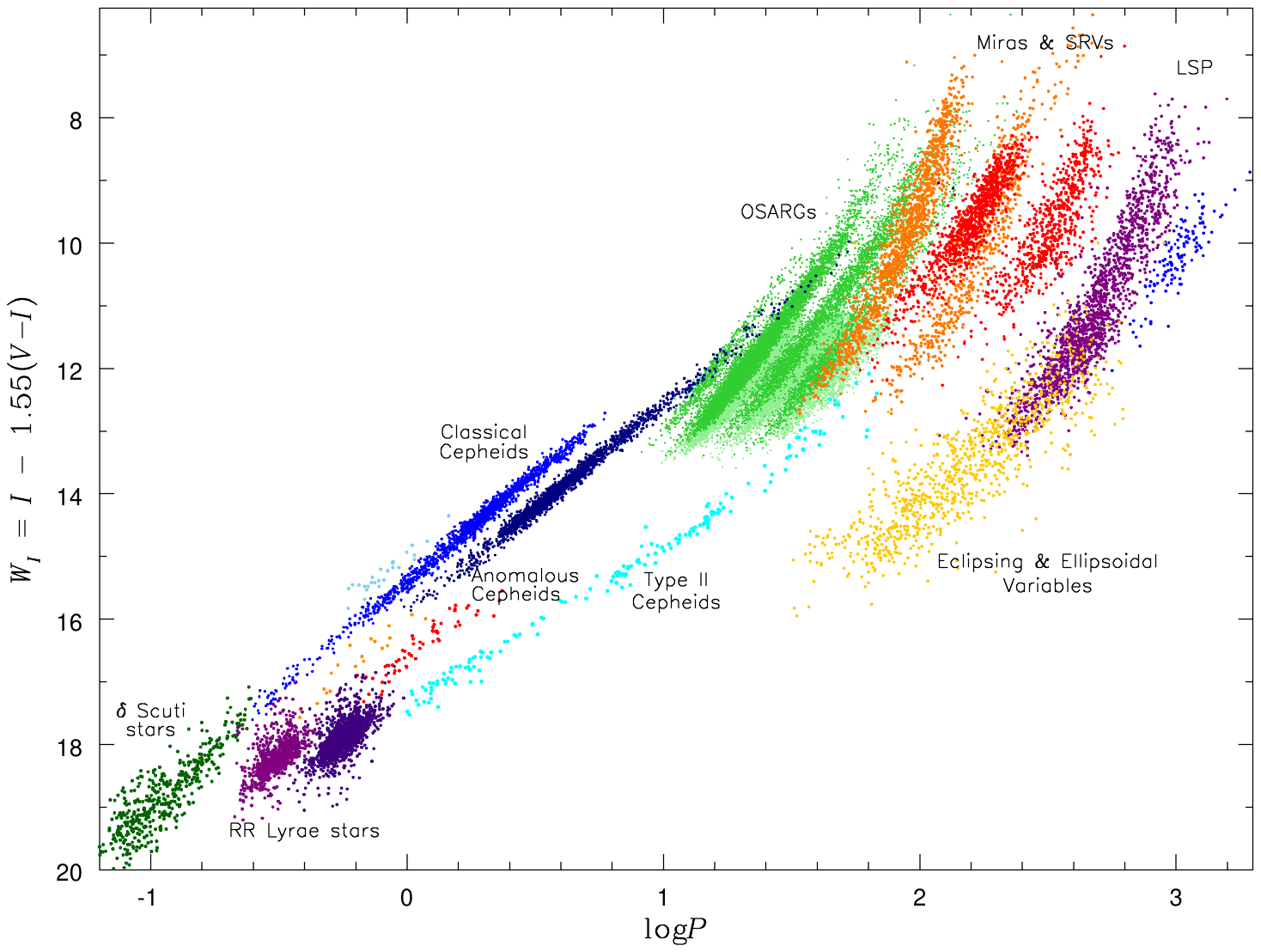}
    \caption{Period Luminosity Diagram  for $\delta$ Scuti, RR Lyrae stars, Cepheids, OSARGs and long period variables (OSARG, Semi-Regular variables, Mira stars, Long Secondary Periods from OGLE).}
    \label{fig:periodluminosityrel}
\end{figure}

So, besides the well-known period–luminosity relation for Cepheids \citep{leavitt1912periodlum}, $\delta$ Scuti, RR Lyrae stars and Long period variables have similar relations. We show in Fig.~\ref{fig:periodluminosityrel} an OGLE diagram done for the Large Magellanic Cloud, where the absolute Wesenheit magnitude is plotted as a function of the logarithm of the period (in days). Using absolute magnitude makes it possible to classify different subclasses of Cepheids, as done by \cite{ripepi2023dr3cepheids} with \gaia data. \edit{ The  Wesenheit magnitude is an extinction-independent measure derived from a combination of passbands \citep{madore1982wesenheit} that reduces the scatter in the relation. }

%% file: sections/sect03_surveys.tex
\section{Optical multi-epoch surveys}  \label{sect:opticalmultiepochsurveys}

The discovery and characterisation of large numbers of variable sources is often best accomplished on the context of a survey -- a search for signals across a broad swath of sky rather than direct targeting of a specific object. The expansion of time-domain astronomy has been driven by technological developments such as the CCD camera, the advance in CPU speed, etc., which in the past decades have allowed astronomers to observe and analyse greater numbers of celestial objects. The data resulting from such efforts has vastly expanded our knowledge and understanding, in particular when subjected to searches for variables at a large scale. More recently, surveys conducted by space missions such as \gaia have pushed past many of the limits of ground-based observations.

\subsection{Historical surveys}

The trend towards larger surveys started in the 1990s and was partly triggered by the search for the constituents of dark matter through microlensing events \citep{paczynski1986microlensing}. Three pioneering microlensing surveys repeatedly observed the Bulge and the Magellanic clouds: EROS \citep[Experience de Recherche d'Objets Sombres;][]{aubourg1993eros}, MACHO \citep[the MAssive Compact Halo Object project;][]{alcock1992macho}, and OGLE \citep[the Optical Gravitational Lensing Experiment;][]{udalski1992ogle}, of which the latter survey is still continuing.
These surveys have been sources of numerous studies not related to microlensing, which sometimes outnumber those of the original goal.
The greatest number has come from OGLE, in which about one million variable stars have been identified to date \citep{ogle2018millionstars}. 

It was also in the early 1990s, as these surveys were taking place, that the ESA Hipparcos mission observed the whole sky, conducting a space-based multi-epoch photometric survey in its wide H$_\textup{p}$ band, though the number of stars observed was limited \cite[about 120,000, of which close to 12,000 were found to be variable;][]{eyer1998phd}.

Large-scale astronomical observations were triggered by other scientific objectives, including the search for supernovae and transients (e.g. the Palomar Transient Factory (PTF) and its successors),
exoplanetary transits (including many space-based missions such as CoRoT, Kepler/K2 and TESS)
and asteroids.

In Table \ref{tab:surveys}, we present a list of time-domain astronomical surveys that have produced significant variable source outputs. Some surveys have undergone instrument upgrades (e.g. the evolution from PTF to ZTF), telescope changes (e.g. OGLE), or changes of observing strategy (e.g. the K2 campaign of Kepler); in some cases these are represented as different phases or sub-surveys. \edit{The numbers are indicative of what we were able to find in literature; often it is not straightforward to determine the total output of a survey.} 

Some survey data have also been classified multiple times, in some cases many years after their completion. Others are ongoing, in which case the published classification counts do not fully represent the scope of the survey. For example, the number of classified variable sources in \gaia has increased much faster than the number of sources overall and is expected to continue to do so.

Compilations of multi-epoch sky surveys have appeared in, among other references, \citet{becker2004deeplenssurvey}, \citet{sesar2007variableskysdss}, and \citet{catelan2023review}. 

\begin{table}[htp!]
\caption{Comparison of historical and ongoing time-domain astronomical surveys.}\label{tab:surveys}
\begin{tabular}{lllrrr}
\toprule
Category & Survey & Years Active & Sources & Variables & Classified \\
\midrule
\textbf{Microlensing} 
& EROS & 1990\,--\,2003 & 87,000,000 & & 117,234\\ 
& OGLE & 1992\,--\,present & & & 1,000,000 \\ 
& MACHO & 1992\,--\,1999 & 21,000,000 & 85,000 & 23,589 \\
& \edit{MOA} & 1996\,--\,present & 50,000,000 & 2,409,061 & \\
& \edit{SuperMACHO} & 2001\,--\,2006 & 50\,--\,100,000,000  & 84,836 & 2,323 \\
& \edit{KMTNet} & 2015\,--\,present & 228,119,100 & & \\
\midrule
\textbf{Transients}
& ROTSE-I / NSVS & 1997\,--\,2001 & 14,000,000 & 98,908 & 8,678 \\
& PTF / iPTF & 2009\,--\,2017 & 598,975,024 & & \\ 
& DES & 2013\,--\,present & & \\ 
& ASAS-SN & 2014\,--\,present & 55,000,000 & 1,500,000 & 379,000 \\ 
& ZTF & 2017\,--\,present & 4,721,018,136 & \\ 
& MeerLICHT & 2018\,--\,present & 5,500,000 & & \\ 
\midrule
\textbf{Exoplanets} 
& TrES & 2003\,--\,2011 & & & \\ 
& HATNet & 2003\,--\,present &  & & \\ 
& SuperWASP & 2004\,--\,present & 31,000,000 & 767,199 & 13,390 \\ 
& CoRoT* & 2007\,--\,2013 & \\ 
& Kepler* & 2009\,--\,2013   \\ 
& K2* & 2014\,--\,2018 \\ 
& NGTS & 2015\,--\,present \\
& TESS* & 2018\,--\,present  \\ 
\midrule
\textbf{Asteroids}
& LONEOS & 1993\,--\,1998  \\ 
& LINEAR & 1998\,--\,present & 25,000,000 & 200,000 & 7,000 \\ 
& Catalina & 2003\,--\,present & 279,000,000 & & 110,000 \\ 
& ATLAS & 2015\,--\,present & 142,000,000 & 427,000 & 214,000 \\ 
\midrule
\textbf{Other}
& Hipparcos* & 1989\,--\,1993 & 118,204 & 11,597 & 2,712 \\ 
& SDSS stripe 82 & 1998\,--\,2004 & & \\ 
& Pan-STARRS & 2010\,--\,present & 388,000,000 & 25,800,000 & 1,250,000 \\ 
& VVV(X) & 2010\,--\,present & 490,000,000 & & 1,364,732 \\ 
& \gaia* \ldots & 2013\,--\,2025 & & & \\ 
& \multicolumn{1}{r}{\ldots DR1} & 2014\,--\,2015 & 1,142,679,769 & 3,194 & 3,194 \\ 
&\multicolumn{1}{r}{\ldots DR2} & 2014\,--\,2016 & 1,692,919,135 & 547,719 & 390,449 \\ 
&\multicolumn{1}{r}{\ldots DR3} & 2014\,--\,2017 & 1,840,947,142 & 10,509,536 & 9,815,280 \\ 
\bottomrule
\end{tabular}
\footnotetext{
* Space-based.
References:
\textbf{EROS}: \citet{aubourg1993eros, kim2014eroslmc}, with the latter classifying a total of 150,115 LMC sources but removing faint and low-period S/N sources;
\textbf{OGLE}: \citet{udalski1992ogle, ogle2018millionstars};
\textbf{MACHO}: \cite{alcock1992macho} and \citet{macho1997variablestars}, with classified objects taken as periodic variables from the latter;
\edit{\textbf{MOA}: \citet{sumi2011moacount, koshimoto2023moaii}, limited general classification \citep{noda2002moalmc,li2017moaiiebs};}
\edit{\textbf{SuperMACHO}: \citet{rest2005supermachodiscrimination,huber2005supermacho,garg2010supermacho} for totals, variables, and classified respectively, with only $\delta$-Scuti being classified;}
\edit{\textbf{KMTNet}: \citet{kim2016kmtnet, chang2026kmtnetdr1};}
\textbf{ROTSE-I / NSVS}: \citet{wozniak2004nsvs}, covering only a year of observations from 1999 to 2000;
\textbf{PTF / iPTF}: \citet{law2009ptfoverview, vanroestel2018phdptf};
\textbf{ASAS-SN}: \citet{jayasinghe2018asassnvariablestars, christy2023asassngband};
\textbf{MeerLICHT}: \citet{ranaivomanana2023meerlichtSubdwarfs};
\textbf{LINEAR}: \citet{palaversa2013linearvariables};
\textbf{NGTS}: \citep{wheatley2018ngts, briegal2022ngts};
\textbf{Catalina}: \citet{drake2017catalina} and references therein;
\textbf{ATLAS}: numbers are for DR1, including data until 2017 \citep{heinze2018atlasvariablestars}
\textbf{Hipparcos}: Classified stars are periodic (not ``unsolved'') variables \citep{esa1997hipparcos, eyer1998phd}, not taking into account the later automated classifications of \citet{dubath2011hipparcosperiodicvariables} and \citet{rimoldini2012hipparcosunsolved};
\textbf{SDSS}: ;
\textbf{Pan-STARRS}: \citet{hernitschek2016panstarrsqsorr};
\textbf{VVV}: \citet{molnar2022vistavariables};
\textbf{\gaia}: \textbf{DR1}: \citet{eyer2017gaiadr1summary}. \textbf{DR2}: \citet{holl2018gaiadr2summary}. \textbf{DR3}: \citet{eyer2023dr3summary}. Numbers of classified sources do not include those whose only classification is ``short timescale'' in either the SOS package or automated classification;
}
\end{table}

\subsection{Gaia}

In 2013, ESA launched the \gaia spacecraft. \gaia is an outstanding mission in many aspects and quite unique among time domain sky surveys. The time domain nature of \gaia is less obvious at first glance than, for example, exoplanet surveys, but indeed having many observations of a given source spread out in time is a fundamental aspect of the astrometric measurements that \gaia takes. In addition to astrometry, \gaia also measures photometry in the G, BP, and RP passbands, as well as spectrophotometry and radial velocity spectra for bright sources. 
The observations follow a semi-regular scanning law, with the number of observations varying across the sky, but a typical source being visited at least six times per year. In addition to allowing whole sky coverage (with a single instrument, albeit with different configurations and a complex calibration procedure), \gaia being a space-based survey precludes some of the seasonality and day night aliases that plague ground-based surveys. The complete mission data has a baseline of over ten years. The \gaia consortium follows an iterative release process, with each release an independent reduction covering an increasingly large volume and time frame of data. This carries over into the variable star catalogues, which have grown in size and scope with each release.

\subsection{On-going and future surveys}

\edit{

This golden era of optical surveys is not finished. Existing surveys such as OGLE, ZTF, and TESS are continuing to expand their temporal baselines, and are being joined by new surveys such as BlackGEM \citep{groot2024blackgem} and PRIME \citep{sumi2025primefirstresults}. Although \gaia's data collection terminated in March 2025, its two forthcoming data releases will contain vastly more data: \gaia DR4 (2026) will have a baseline of 5.5 years and \gaia DR5 (2030) will represent the full mission duration of 10.5 years.

The Vera C. Rubin Observatory, which has just begun its operations, is expected to observe more than 10 billion stars over 10 years, in addition to countless extragalactic sources, as part of the Legacy Survey of Space and Time \citep[LSST;][]{hambleton2023lsstroadmap}. It will provide unprecedented coverage of the southern sky in six different filters, offering new opportunities but also challenges as many traditional analysis methods consider a single band at a time \citep{vanderplasivezic2015multibandperiodogram}.

In space, the ESA PLATO mission \citep{rauer2025plato} will provide remarkably precise photometry for hundreds of thousands of bright stars over selected regions of the sky, with an aim to characterise exoplanets and their hosts via transit detections and astroseismology, complemented by ground-based spectroscopy. 
NASA’s Nancy Grace Roman Space Telescope has just been launched and will observe hundreds of millions of stars in the Galactic bulge with a deep, high-cadence survey in the near infrared, as well as fields at higher latitudes in order to detect supernovae and other transients \citep{roman2025allocation}.

}

%% file: sections/sect04_analysismethods.tex
\section{Analysis methods}

In astronomy, time series analysis has been at the core of many activities, ranging from observations of planetary positions to the study of variable sources, leading to the development and adaptation of numerous methods. It is noteworthy that Carl Friedrich Gauss invented the least squares method\footnote{Here, we will not debate over the first inventor of the chi-square method, whether Gauss or Legendre and we refer to \cite{stigler1981}.} and introduced ``his'' probability distribution to address an astronomical problem: the orbit of Ceres.

With respect to other disciplines, astronomical data have some peculiarities. The time series are often sparse and unevenly sampled (necessarily for ground-based observations, under the limitations of night time and weather; exceptions being data from certain space missions such as Kepler and TESS). The data are heteroscedastic (the uncertainties are different between different measurements). The uncertainties are often correlated with their associated observations. There are many sources of outliers and biases.

The goal of the analysis techniques in astronomy is mostly to characterise and to understand. The exception is forecasting activity, such as solar cycles or the trajectories of solar system bodies. Here we describe three aspects, the detection of variability, the period search algorithm, and the modelling of light curves.

\subsection{Variability detection}

When observed with sufficient precision or over a sufficiently long period, any star can be detected as a variable; that is, its flux can be shown to change. However, based on available observations with finite precision and a finite baseline, it becomes a legitimate question to determine whether a star displays variability or does not. So, this distinction between constant and variable does not depend solely on the source itself but also on the observational setting (telescope, CCD-camera), the observing strategy (integration time, sampling) and the data reduction. If the star is considered as a constant star then all the observations, no matter how numerous, can be reduced to just two numbers: its mean and its associated uncertainty. If the star is variable then further parameters can be derived to characterise the variability.

One of the conventional methods for assessing if a celestial source is variable or not is based on hypothesis testing \citep{eyer1998phd,piquard2001tycho,eyer2005hypothesistesting}. 
The crucial steps in hypothesis testing are to formulate both the null hypothesis (that the star is constant) and the alternative hypothesis (the star has some variable behaviour); then a suitable statistic should be chosen to conduct the test \citep{sokolovsky2017variabilitydetection}, depending on both the null and alternative hypotheses, and finally a threshold of probability for the risk of misclassification (rejecting the null hypothesis when it is true) should be fixed.
Then the test is simple: the statistics are computed and transformed into a probability, called the p-value, which is compared to the threshold leading to the acceptance or rejection of the null hypothesis.
It is most important to choose the threshold value before computing the actual values, the p-value, for a given source, otherwise there might be biases introduced in the test, because the threshold could be fixed towards an acceptance (or a rejection) according to ones own feelings.

In general, in astronomy, the datasets exhibit heterogeneity, both in terms of the number of measurements (different regions of the sky have different number of measurements) and in terms of their signal to noise ratio (sources of different brightness will have different signal to noise ratio), each star is, so to speak, unique.
The hypothesis testing gives through the p-value a way to put the different data on a same footing, the one of the probability to reject the null hypothesis.

When the alternative hypothesis is a general statement like the source is variable, then we face the problem that one sole statistic is too restrictive.
One option is to use a series of statistics with the alternative hypothesis (for example measuring the linear trend), as was done in the Hipparcos mission \citep{eyer1998phd}.
We can optimise for particular variability types. For example, for periodic objects, a criterion based on the period search algorithms would be more efficient than the standard chi-square on the time series. When using multiple tests, we must consider the multiple testing problem, and possible correlations between tests, in order to determine the false alarm rate (for a single p-value, the assumption is that the distribution of p-values is flat under the null hypothesis).

A problem with hypothesis testing in its simple form is that the uncertainties should be correct and well characterised. However this is often not the case, due to systematic errors not accounted for in the calibration. This problem was explored in the analysis of data from the \gaia Andromeda Photometric Survey \citep[GAPS,][]{evans2023gaps}, a unique release of \gaia time series photometry with a 5.5\textdegree~field of view centred on M~31. An additional, magnitude-dependent photometric error was derived empirically to be added to the nominal transit errors in quadrature. The effect of this additional error was to flatten the distribution of (larger) $P$-values, better reflecting the assumption of most sources being constant, with a tail of variable sources.

Machine Learning methods are now becoming popular \citep{pashchenko2018mlvariabilitydetection}. Within \gaia, we have used such methods for variability detection \citep{eyer2017gaiadr1summary,eyer2023dr3summary}.

\subsection{Period search} \label{sect:periodsearch}
The identification of periodic signals in astronomy (Sect.\ref{sect:periodicsignalsinastronomy}), and their associated periodicities, is a particular challenge, due to both the variety of such signals and the use of noisy, sparse, and typically unevenly sampled data. It is a key effort in two respects: first, the periods associated with a phenomenon have astrophysical significance, such as the different types of pulsation; second, the assumption of periodicity overcomes some of the limitations of sparse and random sampling, replacing a sparsely sampled signal in time with a more densely sampled one in phase space.

It can be difficult to reliably identify periods in a purely automated fashion \citep{iwanek2019spottedstars}. In addition to the limitations of the measurements, one also faces the problems of aliases of genuine signals \citep{dawsonfabrycky2010dealiased}, which arise from the interaction between periodicities in the signal and in the sampling. Spurious signals can be introduced by the nature of the data collection, such as seasonal changes in the acquisition and reduction. Simplifying assumptions (for example, that the signal is sinusoidal) are often used for efficiency and to avoid false detections, but they can lead to the incorrect outcomes (for example, the detection of a harmonic). The time series may also exhibit trends, multiple periods, or shifts in period or phase over time. 

A variety of period search methods have been proposed \citep{laflerkinman1965period,deeming1975fourier}. An overview is given in the introduction of \citet{vanderplas2018understandinglombscargle} and the citations therein, which places existing methods into categories: Fourier methods, phase-folding methods, least-squares methods, and Bayesian approaches. In addition, different methods rely upon different assumptions (and are targeted at different types of periodic variability), offer varying degrees of tunability, may or may not consider measurement uncertainties, and have different computational complexities (including sensitivities to frequency sampling). The last point is particularly relevant in the context of large surveys, as it determines the feasibility of using the method on a large scale. Typically these methods are applied to a time series of fluxes or magnitudes in a single passband, though there are also methods that effectively leverage time series in multiple passbands \citep{clarke2002stringropelen,mondrik2015multiband,vanderplasivezic2015multibandperiodogram,sahavivas2017hybridperiodanalysis,huijse2018mutualinformation}, which have been given particular attention with the advent of the LSST.

Comparisons of the accuracy of period search methods have been done by \citet{heck1985pscomparison}, \citet{schwarzenberg1999periodsearch}, and \citet{graham2013periodfindingcomparison}. We note that accuracy must consider both whether the method finds the ``correct'' peak and how close it is to the ``true'' period. Often the second problem can be dealt with in a refinement step, which may be more computationally expensive but only requires evaluation on a narrow frequency range. In any case, no method can be said to be universally best in all situations. Comparison is complicated by methods that require tuning, such as those involving bins in phase whose width must be set \citep{stellingwerf1978pdm,cincotta1995entropymin,graham2013conditionalentropy}. \citet{vanderplas2018understandinglombscargle} recommends fitting a model to significant peaks and potential aliases found in a simple periodogram, and reevaluating the period based on that model's goodness of fit.

The study of eclipsing binaries with \gaia follows this prescription, though without considering aliases as those are less significant due to the \gaia scanning law \citep{eyer2005perioddetectiongaia}. Eclipsing binary light curves exhibit a variety of morphologies, meaning that a given period search method is not ideal in all cases. The eclipsing binaries specific object study within \gaia adopted a multi-step solution utilising several period search methods in order to address this challenge in an automated manner, motivated by early experiments with Hipparcos data \citep{dubath2011hipparcosperiodicvariables}. The first step in the method is to find up to twenty candidate periods using three different period search methods: Generalised Least-Squares (GLS), Phase Dispersion Minimisation, and String Length. The frequencies corresponding to the two most significant peaks from each of the methods are chosen, as well as half and twice their values, and one third and four times for GLS. These candidate frequencies are then used to fit a variety of geometric light curve models.

The unique scanning law of \gaia also results in certain regions of the sky receiving many more observations than others \citep{eyer2005perioddetectiongaia}. This can be exploited for scientific applications that would be difficult with a more typical \gaia observation pattern, such as the study of rotation modulation \citep{distefano2012rotperiods}. Such stars exhibit quasi-periodic behaviour due to surface activity and rotation. A typical period search method which considers the entire time series (much longer than the typical coherence timescale of such stars) will not necessarily identify such signals. The analysis \citep{lanzafame2018gaiadr2rotmod,distefano2023gaiadr3rotmod} performing period search on shorter segments of the time series that contain many observations, a technique related to the wavelet and short-time Fourier transforms.

\subsection{Modelling} \label{sect:modelling}

\begin{figure}[ht]
    \centering
    \includegraphics[width=0.6\linewidth]{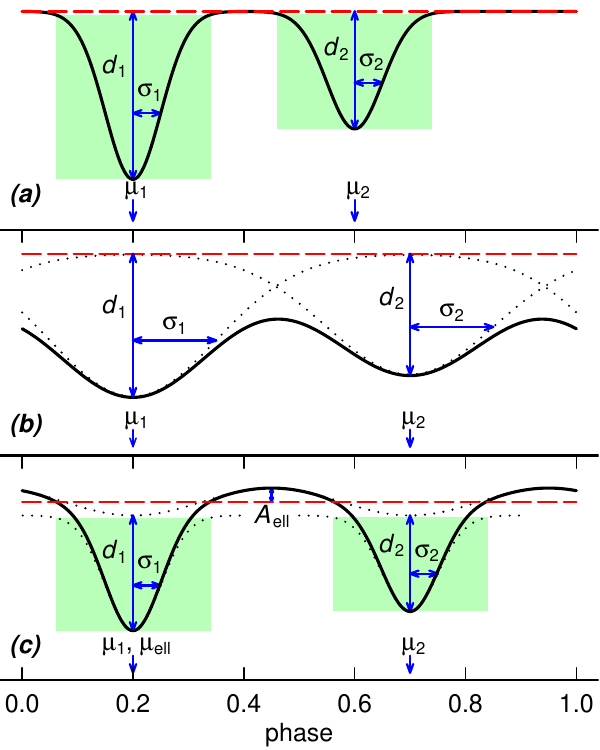}
    \caption{\edit{Schematic view of geometric models of eclipsing binary light curves. Panels (a) and (b) show light curves with well separated eclipses and continuous variability respectively, both of which are modelled by two Gaussians. Panel (c) shows a model with the addition of a cosine to model an ellipsoidal component of the variability.}}
    \label{fig:ecl_gaussian_params}
\end{figure}

\begin{figure}[!htb]
    \centering
    \includegraphics[width=\linewidth]{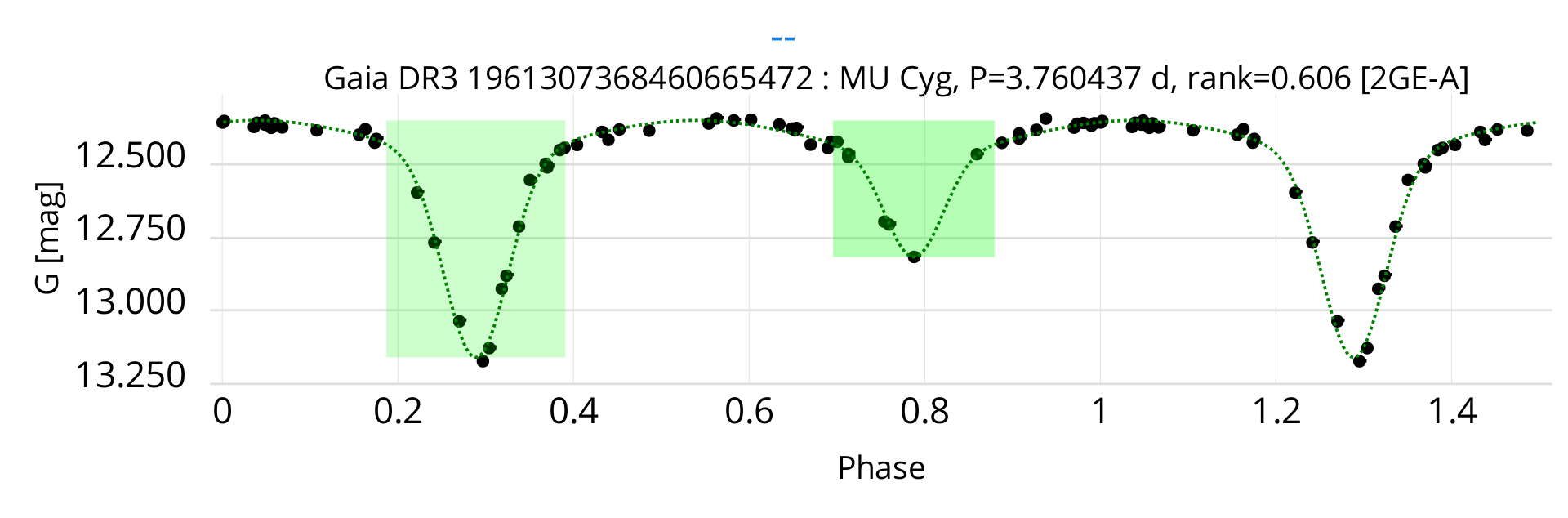}
    \caption{\edit{The \gaia DR3 light curve of the eclipsing binary MU Cyg (black points), modelled with two Gaussians and a low-amplitude cosine (dashed green line). The duration and depth of the eclipses is denoted by the pale green boxes.}}
    \label{fig:ecl_lc_fit}
\end{figure}

Characterisation of time series often involves modelling. While such modelling can consider the underlying physical process, it can also be effective to model the light curves geometrically. We can think of very simple models, such as a linear trends (or higher order polynomials), or more complex models, including harmonic models of periodic sources (that is, a Fourier decomposition), possibly even considering multiple frequencies. All of these have been explored for the variability processing of \gaia \citep{eyer2017gaiadr1summary}.

A key consideration in modelling is to choose the model complexity. It is best to start with a simple model. As we increase the complexity, the model will fit the data better, but as it is more flexible, the space for spurious solutions grows as well. This is particularly evident when the data are sparse (we can recall the fact that $n + 1$ points can be perfectly fit by a polynomial of order $n$). There exist many criteria for model comparison -- for example, the F-test, the Akaike information criterion (AIC), and the Bayesian Information Criterion (BIC).

The models of eclipsing binaries in \gaia consisting of a cosine and up to two Gaussian components. The final model is chosen based on the BIC and several empirically determined cleaning criteria designed to filter non-physical models and likely aliases. \edit{Figures \ref{fig:ecl_gaussian_params} and \ref{fig:ecl_lc_fit} show the a representation of the model parameters and a fitted model respectively, and are taken from \citet{mowlavi2023gaiadr3ecl}, where} the procedure is described in detail.

%% file: sections/sect05_machinelearning.tex



\section{Machine learning techniques}

With the advent of large multi-epoch surveys described in Sect. \ref{sect:opticalmultiepochsurveys}, the classification of large numbers of light curves has become a crucial step to exploit these surveys efficiently. We can distinguish two major avenues: first, the global classification of a survey with sufficient accumulated data, and second, the classification of transient phenomena with alert systems/alert brokers. Alert systems notify the community promptly of potential objects of interest in order to enable the most scientific value to be extracted from phenomena with a limited signature in time. Without either of these pursuits the scientific return of these surveys would be reduced significantly. Here, our focus will be on global classification and the scientific exploitation of all objects, as it is the area in which we have the most experience.

Finding objects of interest in large sets of survey data is most simply accomplished by setting thresholds on various relevant parameters \citep[e.g., the variability amplitude, or a position in a color-color diagram; ][]{sesar2007variableskysdss}. This can be effective, but typically requires either stringent cuts that result in low recall or extensive post-filtering by a human, such as manual inspection of light curves \citep[which for the largest surveys such as OGLE can number in the hundreds of thousands; e.g.][]{iwanek2022miras}. When there are many relevant parameters, the selection quickly becomes infeasible to optimize by hand, even more so in light of correlations and measurement uncertainties that are typically present in real data sets \citep[see, e.g., discussion in][]{bailey2007sne}.

Thus the adoption of machine learning methods has been an increasingly obvious (and necessary) path.
In the 1990s and early 2000s, several teams were using expert systems, with some manual interventions, tailored to the specificities of the variability type to classify and of the observation properties \citep{beaulieu1995eroscepheids, alcock1998At2ceprvtau, udalski1999lmccepheids}. \citet{waelkens1998bstars} and \citet{aerts1998gammadoradus} employed multivariate discriminant analysis to identify slowly pulsating B stars and $\gamma$ Doradus stars respectively in Hipparcos data. Some of the first machine learning methods explored were support vector machines \citep[SVMs,][]{wozniak2001svm, wozniak2004svm, willemseneyer2007hipparcossvmpca}, neural networks \citep[typically shallow networks, distinct from the deep models used widely today; e.g.][]{belokurov2004neuralnetworks, karpenka2013sneshallownn}, and self-organising maps \citep{brett2004som}. These classifications relied upon attributes derived from light curves (e.g.~moments and significant frequencies), as well as general features of the astrophysical objects (e.g.~colours). Higher-dimensional data formats were explored as well: a first application of image classification was performed by \citet{wyrzykowski2003neuralnetworks}, where the best period found for a given time series was used to create a two-dimensional magnitude phase histogram (an image of the folded light curve, corresponding to one way that a human would look at light curves) and fed to a shallow neural network to be classified.

The efforts discussed so far were often aimed at extracting a specific type of variability such as supernovae, microlensing events, or eclipsing systems. Thus they often took the form of binary classifiers. More general approaches were also developed to tackle multi-class classification problems. \citet{debosscher2007methodology} derived features from the Fourier decomposition of the light curve and used several methods (including Gaussian mixture models and Bayesian networks) that \citet{sarro2009ogleapplication} applied to OGLE data. Random Forests \citep{breiman2001random} were shown to be particularly effective in 2011 by the parallel works of \citet{richards2011variablestarsrf} and \citet{dubath2011hipparcosperiodicvariables}, with the former work applying the algorithm to OGLE and Hipparcos light curves, and the latter only to those of Hipparcos. Tree-based methods \citep[including the more recently developed XGBoost algorithm;][]{chen2016xgboost} have continued to show state-of-the-art performance in the decade since, particularly on datasets of sizes typically seen in astronomy \citep{grinsztajn2022tree}.

In the last decade, there has been a shift towards deep learning methods, motivated by successful applications in a variety of fields and advances in hardware that make training and evaluation of deep neural networks computationally fast and efficient.
Deep learning approaches typically operate on dense, regularly sampled data representations such as images. Some of the first applications in astronomy were to galaxy morphology classification \citep{dieleman2015galaxymorphology}, in the context of a public competition based on human-annotated (``citizen science'') data from the Galaxy Zoo project. This was followed up with work from \citet{huertas-company2015galaxymorphologies} and others; see \citet{huertas-company2022galaxysurveysdeeplearning} for a recent review.

Such approaches can reduce the need for feature engineering, the idea being that the model can learn the relevant features of the data on its own \citep{jamal2020neuralarchitectures}. In practice, however, they do not free the user from concerns about the data format, particularly when the data are not naturally represented as images or other commonly used data structures. Most recently, model architectures tailored for sequential inputs, such as recurrent neural networks and transformers, have seen a surge in use, particularly in the context of transient classification \citep[e.g.,][]{naul2018rnnsvariablestars,muthukrishna2019rapid,cabreravives2024alercetransformers}.

In these works, particular emphasis is often given to the choice of machine learning model. But the model is only one of many decisions to be made and problems to be solved in a machine learning effort. In this section, we separate some of these steps: feature engineering, the construction of training sets, and the choice of evaluation metrics and classification strategy. Alongside supervised approaches, we also separately note semi-supervised and unsupervised methods, which assume limitations on the availability of labels for the training data.

\subsection{Features}

The objects that we observe in the sky (including individual stars, but also unresolved binaries, active galactic nuclei, and other more complicated systems that appear as single sources from our limited observational perspective) have a brightness and spectral energy distribution that varies continuously over time. But we only observe a sampling of this function in time and wavelength (integrated over a small range of both), and these observations are noisy. We also may have additional information that complements the light curve. These observations are transformed into features for machine learning algorithms.

The objective is to define features or representations of the data that generalise well; that is, that show similarity for sources which share important observational or astrophysical characteristics. In the case of time series for example, we take our sets of observations, which exist as points in a high dimensional space, and we summarise them (reduce the dimensionality) in a way that, as much as possible, removes the dependency on the timing of our observations relative to the timing of the variability itself, as well as the apparent brightness of the object in question (which depends on its distance from us, but is separate from the consideration of the morphology of the time series). 

Certain types of features are better suited to different model architectures. We split our discussion into tabular features and unstructured features. The former can be thought of as a collection of variables, typically organised in rows and columns with each column corresponding to a given variable and each row to an object (such as the tables published in the \gaia data releases). Unstructured features are collections of values such as images or sequences (such as time series, or spectra). In astronomy, survey images are unstructured data, while the catalogues of sources and their properties derived from such images are tabular data.

New features can also be built from existing ones using techniques such as dimensionality reduction and representation learning, which overlaps with unsupervised learning (Sect. \ref{sect:unsupervised}). There are also automated approaches to sift through these features to find those that best support a particular learning objective.

\subsubsection{Tabular features}

Tabular features, as the name suggests, are the sorts of features that one usually stores in a table, where each value is associated with a key. They are typically what one thinks of as features in a machine learning context. \citet{kuegler2015featurelessclassification} further make a distinction between three types of features derived from flux or magnitude time series: features that disregard the associated measurement time (static); features derived come from period search (non-static); and other features such as trends, which are time and ordering dependent but unrelated to periodicity (quasi-static). Though the terminology has not been widely adopted it is a useful distinction and we use it to organise this section. Of course there are features not derived from time series, which form their own category \citep[metadata, to use the designation of][]{jamal2020neuralarchitectures}.

Features that ignore measurement time (static) include summary statistics such as central tendency and moments, sometimes using robust versions thereof (such as the median rather than the mean) in order to blunt the effects of outliers \citep[e.g.][used a small set of robust features to identify Be stars]{perezortiz2017oglebe}. They are typically cheap to compute.

Features from period search (non-static) include features derived from the periodogram (e.g.~power, false alarm probability), as well as from Fourier decomposition of the light curve (e.g.~relative amplitudes and phases of harmonics). Period search features can also be tuned to particular variability types, such as eclipsing binaries, for which most methods find twice the orbital period, or RRd stars, which are multiperiodic with a particular ratio between  their pulsation periods \citep{richards2012calibratedasas}.

Much has been made of the problem of finding the ``correct'' frequency, and indeed the highest power in the periodogram may not represent the true frequency of the signal (see Sect.~\ref{sect:periodsearch}). Empirically motivated, heuristic methods have been tried to deal with this issue, such as penalising high frequencies \citep{richards2011variablestarsrf} or avoiding likely aliases \citep{richards2012calibratedasas, jayasinghe2019asas2}. Motivated by Long Period Variables sometimes having dominant high-frequency aliases in \gaia observations, a novel idea was introduced by \citet{rimoldini2023gaiadr3} to separate the frequency gramme into different ``bins'' of frequency range, and extract the peaks from each of those bins as separate features. In this way the model would still have information about the low frequency peaks, even if a high-frequency peak was present with greater power.

Other (quasi-static) features include linear or polynomial trends, and measures of light curve smoothness such as Stetson variability indices \citep{stetson1996index}, Abbe values \citep[e.g.][]{mowlavi2014abbe}, and autocorrelation \citep[e.g.][]{kim2011qsosvm}. Some measures derived from pairwise difference between consecutive points \citep[e.g. the \texttt{max\_slope} and \texttt{pair\_slope\_trend} features introduced by][]{richards2011variablestarsrf} are more empirically motivated, as they depend strongly on the time sampling but provide an easy way to estimate certain features of variability such as its characteristic time scale.

Other types of features (metadata) complement the information derived from light curves. They can include, for example, the sky location of a source, astrometric information (parallax and proper motion: widely available since the advent of \gaia), the central tendency of the colour or magnitude, colours (taken as the magnitude difference between measurements in different bands), magnitude (maybe time series dependent, but also measurable in a single observation), and features related to the data acquisition such as number of observations. The line between metadata and other feature types is bit fuzzy: astrometric information results from modelling astrometric time series data, and measured colour and magnitude are summary statistics of time series data, when such data are available. But, for the purposes of generalisation, they are often treated separately.

Notably features may be missing for some objects. For example, a source with a negative parallax will not have an absolute magnitude. The feature must then either be adapted (in this case one can use astrometry-based luminosity as an alternative), set to a sensible default value, or used in for a type of model that allows for missing features, such as many tree-based models.

Many features definitions are applicable across data from different surveys, and even different research domains, once the time series data have been transformed into a consistent format. Libraries exist for calculating such features, for example FATS \citep{nun2015fats} and \texttt{cesium} \citep{naul2016cesium}, with the latter also being targeted at applications outside of astronomy.

\citet{willemseneyer2007hipparcossvmpca} and \citet{pashchenko2018mlvariabilitydetection} both used Principal Component Analysis (PCA) to reduce the size of a hand-engineered feature set, though they found slightly reduced performance as a result. Such approaches are perhaps more suited to dense features such as spectra \citep[e.g.,][]{singh1998spectrapca}. PCA was used to combine multiple time series bands by \citep{suveges2012multibandpca}. \citet{mackenzie2016clusteringfeaturelearning} derived a lower dimensional representation of light curves by breaking them into smaller chunks and clustering them. \citet{pantoja2022semisupervised} used UMAP on a larger set of unlabelled data to reduce the dimensionality before training.

\subsubsection{Unstructured features} \label{sect:unstructured}

Unstructured features can be closer to the raw data representation (such as images or spectra), and their rich structure and high dimensionality are well-suited to deep learning models. However they still require some degree of feature engineering to adapt them to different types of models and to optimise performance and generalisation. 

A natural place to start is with representations corresponding to those used by human classification, for example a light curve folded to a candidate period \citep[the first example that we are aware of being][]{wyrzykowski2003neuralnetworks}. This can also be viewed as a phase-magnitude histograms of the folded light curves, and is still in use \citep{szklenar2020ogleimagebasedclassif, szklenar2022multiinputcnnogle, monsalves2024oglecnns}. The binning and normalisation of this histogram must be chosen, along with the period to use. An important point is that to realistically evaluate the model, the period should be derived directly from a period search method and not from an existing catalogue such as OGLE. The choice of the correct period is a fundamental part of human classification efforts.

The periodogram itself can also be used as an input \citep{pantoja2022semisupervised}. Applications have included astroseismology \citep{hon2017astroseismology,hon2018astroseismology}, exoplanet detection in simulated radial velocity data  \citep{nieto2023exoplannetrvcnn}, and anomaly detection \citep{martinez2021anomalydetectiondmdt} .

\citet{mahabal2017dmdt} introduced the $dmdt$ representation. Similar to a structure function, this approach represents a light curve as a histogram of changes in magnitude and changes in time between pairs of measurements. It is primarily being used by ZTF for source classification \citep{vanroestel2021ztfmethods,healy2024ztfvariables} and has also been explored for anomaly detection \citep{soraisam2020novelty,martinez2021anomalydetectiondmdt} and in other unsupervised contexts \citep{huijse2025gaiaautoencoders}. The choice of bins and normalisation is again important.

Sequential representations are becoming increasingly popular, being well suited for newer model architectures such as recurrent neural networks and transformers. Various approaches have been taken, particularly to deal with irregular sampling, which is a particular feature of astronomical data. Measurements can be put onto a fixed grid using linear interpolation \citep[more appropriate for transients;][]{muthukrishna2019rapid} or Gaussian Process modelling with a quasi-periodic component \citep{jamal2020neuralarchitectures}. Others represent light curves as sequences of time or phase deltas between observations \citep{naul2018rnnsvariablestars,aguirre2019deepmultisurvey}, with \citet{becker2020rnnvariablestars} also using a windowing approach to keep their sequences short. In transformers, time stamps can also be represented as vectors in a manner similar to positional encoding \citep{cabreravives2024alercetransformers}.

An alternative application of deep learning models is in representation learning. That is, the models learn a compressed, dense representation of the data that can serve as more easily generalisable features for other models. The advantage of such an approach, compared to deep learning on its own, is that the representation can be learnt on a (typically much larger) set of \emph{unlabelled} data (in which case it falls under unsupervised learning: Sect \ref{sect:unsupervised}). \citet{huijse2025gaiaautoencoders} trained a variational autoencoder (VAE) to represent phase-folded \gaia{} time series, $dmdt$, and spectra in low dimensional latent space, and showed that this space was effective for simple classification models. \citet{rizhko2025contrastivelearning} used a Contrastive Language-Image Pretraining (CLIP) model to combine light curve data from ASAS-SN with spectra and metadata.

\subsubsection{Selection of features}

The inclusion of additional features in a classification model is not always beneficial. Uninformative features serve as noise and reduce the significance of truly useful features, thus hurting generalisation. Moreover, some features can be informative for the model but introduce undesired biases. For example, the location of an object on the sky may be useful, indicative of its distance, stellar population if applicable, and its likelihood of being extragalactic in origin. However, it may also reveal the information about the label of the source, for example if parts of the training catalogue are derived from previous surveys with limited sky coverage. The model may be able to leverage this information to improve its performance on the training and test sets, but generalisation across the sky could be poor. These sorts of unintentional leaks of information can be more subtle. The nature of \gaia's scanning law, for example, means that the number of times a source is observed and the exact duration of its time series are associated with its sky position. While these features are useful in their own rights, for example for transients, a flexible model can use them as a proxy for sky location in order to improve performance on a training class coming from a limited region of the sky.

We do not always know which features will be useful, and with any reasonable number of features it becomes impossible to check all possible subsets. Thus there are many possible feature selection methods. \citet{rimoldini2023gaiadr3} employed a forward selection procedure: features were added sequentially, with a feature selected at each stage that provided the greatest improvement in performance on a test set. This was done until performance no longer improved. It is computationally cheaper because it starts from models with a small number of features, which are typically faster to train. There are also backwards selection procedures, which eliminate the least helpful features one by one until performance decreases. These are more computationally expensive but possibly more robust when certain features are only selective in the presence of other features (as in the exclusive OR function).

That said, depending on the scenario, it can be debated whether feature selection is actually necessary \citep[see for example the experiments of][]{verhoeven2021featureselectionversustuning}. In particular, certain tree-based models perform selection as part of model construction, with the most useful feature being chosen at each split in the tree.

Given a single model trained with some set of features, there are various methods to characterise the importance of these features to the output of the model. Permutation feature importance \citep{breiman2001random} is a straightforward method. Given a labelled test set (preferably disjoint from the training set), the values of each feature are randomly permuted, and the performance of the model on the compromised data is evaluated. Features whose shuffling has a more negative performance impact can be regarded as more important. Some caution and modification to the method may be needed in the case of highly correlated or redundant features. Permutation feature importance was demonstrated by \citet{richards2011variablestarsrf}, who also found that eliminating the lowest ranked features did not hurt model performance. It was also explored by \citet{masci2014wiseclassification} but they found that all of their features were useful. Another technique is SHAP values \citep{lundberg2017shap}, which attempts to assign responsibility for  a model's output in a game theoretically motivated manner. \citet{kim2021deeptransferlearning} evaluated the feature importance in their neural network model using this technique. These feature importance methods are often used in aggregate, to measure the importance across an entire validation set, but can also be applied to individual examples in order to understand the model output.

\subsection{Training sets}

A training set is a set of data that associates labels to features (at least in the context of supervised machine learning). It is used to train and evaluate a model, and its definition is critical in any machine learning effort. Because the training set is relied upon to optimise the performance of the model, its selection must reflect the objective of the classification effort. Otherwise the performance will be suboptimal, and the evaluation of the performance will be inaccurate.

There are various ways to create such a training set, which we discuss in this section. One must be aware of the biases that these selections can introduce, and the limitations of lack of knowledge, both about true labels and of the true underlying class distribution.

\subsubsection{Sources of training data}

There is first the question of what data (features) to train on. Even with the same mathematical definition in terms of the time series of fluxes, many features strongly depend on the properties of the survey data \citep[the filter passband, cadence, sensitivity and noise properties, etc.;][]{long2012transferlearning}. Thus it is best if the features used in training reflect the target survey. It is possible to use a model trained on data from one survey to classify another survey \citep[e.g. UPSILoN;][]{kim2016upsilon}, possibly with a transformation of features \citep{long2012transferlearning,benavente2017domainadaptation} but performance can always be improved by training on data from the target survey, for example via self-training \citep[retraining a model with the inclusion of its own confident labels from a previously unlabelled set][]{debosscher2009corot} or adjusting a pre-trained model \citep[transfer learning; e.g.,][]{kim2021deeptransferlearning}


The second part, at least for supervised classification, is the labels. These can be derived from human annotation of the survey data themselves, such as visual inspection of light curves. It is also possible to consider information external to the survey, such as spectroscopy or additional time series data. In the context of variability classification, the labels often come from previous surveys whose targets are also present in the survey to be classified, which themselves have been labelled in a human or automated manner. This requires compatibility in magnitude and sky coverage (and time range, in the context of transient events). With this approach, the classification of the entire variable sky can be bootstrapped from a smaller set of labelled data, without requiring human inspection of tens of millions of potential variable sources. This is the case within \gaia{}, using a large, automated cross match with literature \citep{gavras2023xm}.

Labelled data can also be produced in simulation. Approximating real data well through simulation requires an understanding of both the underlying physics (the process generating the signal) and of the data collection and reduction processes themselves. However, for rare or not-yet-observed phenomena, simulation is often the best or only option. Moreover, in transient detection, where classification capabilities are desired from the advent of the survey, simulation is particularly valuable \citep{kessler2019plasticcsims}. Simulated data does not necessarily have to be from first principles; simple functional models of light curves and measurement noise can also be useful.

There also exist hybrid approaches which combine real and simulated data: for example, resampling, interpolating, and otherwise modifying data from a reference survey to better match expected observations from a new survey \citep{long2012transferlearning}. This works best when the reference survey is deeper and has similar wavelength coverage (the LSST is a challenge in this regard, being both deeper and observing in more photometric passbands than typical surveys). When limited data are available from the target survey, it is also possible to augment them directly \citep[e.g.][]{boone2019avocadoSNe, hosenie2020dataaugmentation, szklenar2022multiinputcnnogle}.

Finally, the classification process itself can be used to produce labelled data. See Sect. \ref{sect:activelearning} below on semi-supervised and active learning.

\subsubsection{Biases}

Catalogues of sources derived from other surveys have advantages and disadvantages. They can benefit from more data (higher cadence, greater depth) and different types of data (spectroscopy, different colours). Some signals may not be detectable in the catalogue being classified, but on the other hand we are less subject to certain biases or spurious signals in the training set (in the later case, it is less likely that spurious signals are shared across surveys). For example, a small, highly sensitive high-cadence survey provides a deep training set that can be used to classify a much larger (but potentially lower cadence) shallower survey.

But, we must be careful not to bias our training set, that is to introduce dependencies on things we are not interested in. For example Kepler and TESS data cover bright sources in certain regions of the sky. \gaia is somewhat unique in that it covers the whole sky, but it isn't as deep as some ground-based surveys, including LSST.

\subsubsection{Label uncertainty}

It is tempting to consider labels as a ground truth but often there is uncertainty. As discussed earlier, observations typically only cover a subset of what is possible, and as such even the human classifications derived from those observations may have mistakes. Automatically classified sources often contain errors, perhaps more often than expert humans given the same data. Labels coming from literature can also be incomplete (only covering an intermediate level of a classification hierarchy, such as a generic long period variable versus a Mira). Some classes are themselves poorly defined or arbitrary, perhaps derived from obsolete historical understandings.

Machine learned models are typically robust to some amount of mislabelled training data. There is usually a trade-off between the quality of data and the amount available, and it can be more important to have more data than to have extremely clean labels.
For example, \citet{brink2013realbogus} consider the effect of a label uncertainty through an artificial contamination experiment, which shows that their classifier is robust to up to 10\% of its training labels being flipped.
Even if the models are robust, however, mislabelling will make it difficult to characterise the performance of the model because the validation data will not necessarily be labelled correctly.

\citet{richards2012activelearning} reflect on this in a comparison of their results with the ASAS catalogue of variable stars. They note the limitations of the internal consistency of the ASAS catalogue, at least from the perspective of their classifier, which explains some of the discrepancy in the results. We must consider with labels whether they represent a learnable concept (whether they are self-consistent, in that a classifier trained on them will have good cross validation results) and whether they are correct (whether they correspond to the correct definition of that concept, typically whether a classification scheme based on reliable labels will agree). If the labels come from human evaluation of the same survey, we expect them to represent a learnable concept but we do not have an external confirmation of correctness.

\subsubsection{Class balance}

The problem of class balance is frequently discussed \citep{baron2019mlinastro}, usually with a focus on imbalance \citep{calleja2011imbalance}: when class sizes in a training set are dramatically different. The usual example is the case in which a class makes up the vast majority of the training set, and thus a classifier can achieve high accuracy by always choosing that class. Many techniques have been proposed to address such problems, such as weighting, sampling \citep[][]{chawla2002smote}, and model architecture \citep{hosenie2019crtsmulticlasshierarchical}, though these can obscure the actual challenges associated with such data sets \citep{vandengoorbergh2022harmimbalance}. Many types of models, especially those that produce probabilities rather than a binary result, are able to handle such situations provided that they are suitably configured, including in the choice of objective (Sect.~\ref{sect:metrics}). The challenges come from classes that have insufficiently many examples (in which case the model is unable to learn and generalise) and from the mismatch between the training class distribution and that in reality.

A machine learning model requires a sufficiently large set of training data in order to learn and generalise well. If there are not enough examples of a class in a training set, additional examples can be added through simulation, augmentation \citep[e.g.,][]{boone2019avocadoSNe,hosenie2020dataaugmentation}, or semi-supervised approaches (if there is unlabelled data that is likely to contain new instances). The majority class can also be downsampled, particularly if its size becomes infeasible or impractical for training.

While increasing the representation of minority classes may improve training performance, we need to consider the true underlying distribution (the prior) when evaluating and applying the model. Otherwise the performance estimates and the results will be skewed. For example, RR Lyrae and Cepheids can have similar light curves and periods; in classifying such a source in the absence of reliable information about its absolute magnitude, we should not consider the two types to be equally likely, since RR Lyrae are far more common. In this way a sample of Cepheids will also be more contaminated than estimated from a balanced training set.

The prior is effectively encoded in the class distribution of the training set. While it may be effective to adjust the training set composition for training, it must be accounted for in the evaluation. \citet{bailerjones2008dsc} addresses the problem for a highly imbalanced dataset but outside the scope of variable star classification, suggesting a method for adjusting the posterior probabilities based on the learned prior. \citet{richards2012calibratedasas} suggests a similar approach though they claim that the applicability of the adjustment is limited. 

Not every class may be represented in the training set. This leads to the out-of-distribution problem and unpredictable and unrealistic classifier performance. This can be addressed with semi-supervised and active learning approaches \citep[e.g.,][]{richards2012activelearning} to identify such examples and possibly introduce them into the training set.

\subsection{Metrics and evaluation} \label{sect:metrics}

Training and evaluating the performance of a model require a choice of metric. This metric should be aligned with the scientific objective; otherwise the resulting model will be suboptimal for its application and the performance estimate will be misleading. The metric of interest is not necessarily the simplest (having the classifier give the ``right'' answer most of the time on some test set); instead it can be choosing candidates of a rare class for further exploration (maybe with a number limited by available observing time), or selecting the largest, most complete set of objects of some type while maintaining an acceptable level of contamination. That said, much has been made of the different ways to evaluate model performance in a general way.

Metrics can be separated into those that consider the discrete classification result and those that depend on the scores or probabilities. The former typically involves applying thresholds to the latter.

Accuracy in a classification context is the proportion of examples that are classified correctly. For models that return a score or probability, it depends on the threshold that is chosen (often defaulting to 0.5). It is a poor metric when classes are imbalanced, because, as mentioned, a classifier can have high accuracy without actually separating the class of interest. Accuracy is often summarised using confusion matrices, which capture mis-classifications and confusions between classes \citep[maybe normalised;][]{perezortiz2017oglebe}.

Precision (also called purity) is the proportion of examples classified as positive that are actually positive at a chosen threshold. Sometimes contamination, the proportion of those examples that are actually negative, is used instead. Recall (also called completeness, or the true positive rate) is the proportion of known positive examples recovered at that threshold. $F_1$ is the harmonic mean of these two quantities. There also exist weighted variants that adjust the relative influence of the two metrics. Here the ``positive'' class is typically the class of interest in a binary setting (e.g. a rare type of astronomical object); these metrics are generally not symmetric in the choice of that class.

The Matthews correlation coefficient \citep[MCC;][]{matthews1975mcc} measures how well the classification predictions are correlated with the observations (or true labels). It relies on a choice of threshold (though the original reference suggests a means of using the scores directly), but is symmetric in the labelling of positive and negatives, independent of class balance, and considers the entire confusion matrix (true and false positives and negatives). \citet{chicco2020mccadvantages} argue that is superior to $F_1$. It was used by \citet{kim2021deeptransferlearning}.

To capture the model performance across thresholds we can look at how these metrics vary with threshold, for example the true positive rate versus false positive rate, called the receiver operating characteristic (ROC) curve, or precision versus recall. These curves can be sumarised by the area under the curve (AUC), yielding threshold-independent metrics, namely the ROC AUC and Area Under the Precision-Recall Curve (AUPRC, or PR AUC), which consider ranking performance \citep[e.g.][]{johnstonoluseyi2017linearclassification}. The ROC AUC is invariant to changes of positive and negative labelling, as well as to the relative proportions of the positive and negative class, but it can be misleadingly high because it rewards performance on a class (true negatives) that is typically irrelevant or uninteresting. Precision depends on the proportion of the negative class in the evaluation set; it is more relevant especially in imbalanced scenarios but it is important the relative proportions are realistic to have an accurate estimate.

For models that return scores that can be interpreted as probabilities, a common training metric is the cross-entropy loss (commonly called log-loss), which penalises highly confident incorrect predictions. In this way it captures both the ranking performance of the model and its calibration. The numerical value is less easy to interpret but it is easier to optimise directly by models such as XGBoost and neural networks.

In multiclass setting there are various ways to combine metrics. They can be computed globally giving all examples equal weight (micro averaging), or computed per class and combined by taking either the average (macro averaging) or the weighted average using the size of the class as weight. Macro averaging is often preferred when all classes are important \citep[e.g.][]{sanchezsaez2021alercelightcurve}.

Not all mistakes have the same severity. This can be captured particularly well in a hierarchical context, in which mistakes closer to the root of the tree are penalised more severely. Examples include catastrophic error rate \citep[related to the accuracy at the top level of the hierarchy][]{richards2011variablestarsrf}, and hierarchical loss functions \citep{cesabianchi2004hctheory,bertinetto2020bettermistakes,villar2023hierarchicalloss}, which can be optimised by the choice of model architecture or training objectives.

To estimate these metrics, it is necessary to have a set of unseen data. This can be a test or validation set that is separate from the training set, or the training set itself can be used via cross-validation; this is, training multiple models on different subsets of the data and evaluating their performance on unseen data from the training set. In this case the performance from these different cross-validation folds is used to estimate the performance of the final model, which is trained on the entire training set. In either case the metric can be strongly affected by the composition of the unseen data; for it to be scientifically relevant the data must match that expected to be seen by the model in the real world as closely as possible (or the metrics transformed in such a way that the estimate is valid).

\subsection{Classification strategies}

A single class of interest is naturally handled by a binary classifier which separates that one class from all other classes (one-versus-all or one-versus-rest). The approach to classification of multiple classes simultaneously depends on the type of the model. Some types of models support multi-class classification natively, such as deep learning models (via the softmax function) and certain implementations of tree-based models. Such models can benefit from relations between the classes or higher-level features learned during training.

It is also possible to construct a multi-class output from a combination of binary classifiers. Various schemes exist, for example taking the class of the one-versus-all classifier that gives with the highest score \citep{rifkin2004defenseonevsall}, or using voting between many one-versus-one classifiers, the latter being historically associated with SVMs, which do not typically output probabilities \citep{hsu2002svmcomparison}. If probabilities or scores are desired, the scores from the classifiers can be combined and normalised to produce the distribution over classes (most naturally in the margins or log-odds space).

Given that the underlying classification taxonomy is often hierarchical, a natural extension of multi-class classification is to employ a similarly hierarchical classifier. Independently of the strategy, multiple models can also be combined together in ensembles, or even stacked via a ``metalearner''.

Hierarchical classification \citep[see][for a review]{silla2011surveyhierarchical} is a natural approach when faced with a class taxonomy; that is, when the classes of interest can be described in a tree structure \citep[such as the previously mentioned variability tree of][]{eyer2019camd}. It typically seeks to do two things: to leverage the known structure to simplify the classification problem, and to prioritise correct classification at higher levels in the hierarchy rather than treating all mis-classifications equally (Sect.~\ref{sect:metrics}). The definition of the hierarchy can be physically motivated \citep[the astrophysical cause of the variability, such as pulsations or eclipses; e.g.][]{richards2011variablestarsrf}, based on observed properties \citep[phenomenologically, grouping together similar light curves such as periodic variables or transients; e.g.][]{sanchezsaez2023ztfclassification}, or learned by the classification scheme directly via the ease of separation \citep{blomme2011tresmultistage,dubath2011hipparcosperiodicvariables}.

Hierarchical classification schemes often take a divide and conquer (or top down) approach, considering separately the smaller classification problem at each node of the tree, with the output of those classifications determining which further sub-classifications will be considered, until a leaf is reached (the so-called local classifier per parent node). The \gaia{} DR2 variability classification used a tree with three levels \citep{rimoldini2019gaiadr2}. The first stage was a split between constants, low amplitude variables, and high amplitude variables. High amplitude variables were further split into different types of pulsators, and in the third and final stage, RR Lyrae and Cepheids were divided into their subtypes.

There is some ambiguity in how to report the final class. \citet{hernandez2013hybridhierarchical} suggest several different approaches to combining local classifier to make global predictions. In a typical top-down, local classifier per parent node classification scheme, the probabilities at each parent node are conditioned on the assumptions of the layers above (for example, the RR Lyrae subtype classifier probabilities assume that the classifier is only shown RR Lyrae). In such a scheme the final class probabilities would be the product of the node probabilities on the path from the root to the leaves. This approach is called hierarchical single-label classification by \citet[][]{vens2008decision}, and was employed for variable star classification by \citet{richards2011variablestarsrf} and in the light curve classifier of the ALeRCE ZTF Broker \citep{sanchezsaez2021alercelightcurve}. \citet{rimoldini2019gaiadr2} noted that such an approach can result in inconsistencies at different levels of the tree, and thus instead takes a greedy approach, selecting the highest probability at each parent when passing from the roots to the leaves.

Typical classification applications are hierarchical with at least two stages: a separation into variable and non-variable sources, and a classification of the variable sources into variability types \citep[e.g.~the VVV and \gaia DR3 classifications of][respectively]{molnar2022vistavariables, rimoldini2023gaiadr3}. Thus the useful distinction between methods is in the approach to dividing variables sources into variability types. These stages may themselves be binary or multi-class classifiers; the most often used approach is a local classifier per parent node, in which a classifier is assigned to each non-leaf node of the tree. Example applications not already mentioned have included datasets from \textit{Kepler} \citep{blomme2010keplerhierarchical}, CRTS \citep{hosenie2019crtsmulticlasshierarchical}, and ZTF \citep{sanchezsaez2023ztfclassification}.


Hierarchical classification is related in machine learning literature to ensemble learning \citep[mixture of experts;][]{jordan1994hierarchical}. Another approach is meta classifiers, introduced by \citet{wolpert1992stacked}, also known as stacked regression \citep{breiman1996stacked} or super learning \citep{van2007superlearner}. The idea is to obtain improved results by combining the outputs of several classifiers. See references in \citet{pichara2016metaclassification}. \citet{bennett2009refinedexperts} also propose an approach combining hierarchical and meta classification.

\citet{pichara2016metaclassification} used a learned but human-interpretable decision tree as a meta classifier with the aim of efficiently computing and combining the outputs from heterogeneous, previously learned models. \citet{suveges2017metaclassificationregression} demonstrated classification of Hipparcos periodic variables using a Random Forest meta learner to combine the outputs from several classification methods. \citet{rimoldini2023gaiadr3} used machine-learnt meta-classifiers to combine and weight the outputs of several multi-class and binary classifiers, though due to the similarity between the classifier architectures and features the benefit of the scheme was limited.

We should note that, in the training of a meta-classifier, it is important to use either a training set disjoint from that used for the child classifiers, or to take the child classifier probabilities from cross-validation. For most types of models, the performance on the training set will be unrealistic, and its use would bias the meta-classifier.

\subsection{Supervised models} \label{sect:ml:supervised}

The many types of supervised machine learning models have been thoroughly covered elsewhere in the literature. Accordingly, we shall not attempt an extensive or in-depth coverage and instead refer the reader to e.g. \citet{ballbrunner2010review}, \citet{baron2019mlinastro}, or \citet{audenaert2025reviewtess} for more detailed discussions.

K-Nearest-Neighbours (kNN) is a very simple method, selecting the nearest n training examples in the feature space to classify unknown examples. Though it has nice theoretical guarantees, it relies on the relative scales of the features to be comparable and loses effectiveness in higher dimensions \citep[so feature selection beforehand is needed, e.g.][]{richards2011variablestarsrf}. It can serve as a competitive baseline, especially relative to its simplicity, or as a proof of concept \citep[][]{huijse2025gaiaautoencoders}, but is typically outperformed by other more advanced models \citep[e.g.,][]{masci2014wiseclassification, perezortiz2017oglebe}. \edit{Despite the simplicity of the algorithm, models can be both very large and slow at inference because of the requirement to compute distances to the entire training set (which in turn must be stored with the model)}.

The idea of Support Vector Machines \citep[SVM;][]{cortesvapnik1995svm} is to perform classification by finding a separating hyperplane in the feature space. Features can be projected into higher dimensions via so-called kernels in order to represent more complex \edit(non-linear) decision boundaries. For inseparable problems a soft margin can be used that admits mistaken classifications. \citet{baron2019mlinastro} offers an overview of the method; \citet{bishop2006machinelearning} contains an in-depth discussion including the mathematics. It is an convex optimisation problem with constraints that has a unique solution and admits typical methods. It does not natively return likelihoods or probabilities, and is usually used as a binary classifier, with extensions to multi-class applications relying on a one-versus-all or all-versus-all approach. The relative scales of the features matter as well.

Decision trees involve the construction of a tree. At each node a feature and value is chosen that reduces the impurity (in the case of classification) or other measure of loss (in the case of regression). Such approaches are simple and human-understandable (for small numbers of shallow trees). An advantage is that they are independent of any scaling or monotonic transformation of the data. They are particularly well suited to tabular data.

A random forest \citep[RF; ][]{breiman2001random} is a set of decision trees constructed in a semi-random manner. For each split, a random subset of features is considered. Trees may also only consider a random subset of the training data. Tree depth is typically limited to avoid overfitting. The trees are independent; increasing the number of trees reduces the variance of the model but increases the size and training time (if not parallelised). Because features are selected as part of the model construction, such models are resistant to irrelevant features if configured correctly.


Gradient boosted trees (GBTs) are another approach where trees are trained sequentially, with each step targetting instances on which the current model's predictions are most far off. Frameworks include XGBoost \citep{chen2016xgboost} and LightGBM \citep{guolin2017lightgbm}. They typically outperform random forest though they can be more prone to overfitting. XGBoost has been used by ZTF \citep{vanroestel2021ztfmethods} and \gaia{} \citep{rimoldini2023gaiadr3}. LightGBM has similar performance but appears less commonly used \citep[e.g.][]{boone2019avocadoSNe,malik2022exoplanetslightgbm,sahakyan2023blazarslightgbm,qiao2024lamostlightgbm}

Tree-based models are typically the best performing compared to other methods targeting tabular data \citep{richards2011variablestarsrf, perezortiz2017oglebe, hosenie2019crtsmulticlasshierarchical}. All model types are sensitive to choice of configuration or hyperparameters \citep[e.g. the mtry parameter of random forests;][]{masci2014wiseclassification}; it is important to consider tuning as part of model comparison and evaluation \citep{grinsztajn2022tree}.





An artificial neural network (ANN or simply NN) is a model inspired by the structure of a brain. They consist of interconnected nodes, typically arranged in layers, which form a weighted combination of their inputs and apply a non-linear activation function to produce their outputs, enabling the model to represent complex functions. The weights are learned from the training data, commonly via a technique called backpropagation. \edit{The} training of increasingly complex models with many layers and large amounts of training data is referred to as deep learning. Deep learning techniques are suited to high-dimensional, unstructured data such as images and sequences. The idea is that the model learns features, or useful representations of the data, as part of the training process (rather than having the features hand-engineered beforehand). Various architectures have been developed,
\edit{of which we will highlight a few.

A multilayer perceptron (MLP) is a simple architecture in which the nodes at each layer are connected to all nodes in the previous layer (``fully connected''). The sizes of the input and output layers match the desired inputs and outputs, while the number and dimension of internal (``hidden'') layers can be chosen by the user depending on the application. Because each element of the input data is treated uniquely, the complexity of these models scales with the dimensions of the input data. They can often be used as building blocks for more complex network architectures.

Convolutional neural networks (CNNs) exploit spatial invariance to effectively handle large inputs. They learn filters (akin to those used in computer vision or signal processing) which are convolved over certain dimensions of the data to produce feature maps, and can be layered and combined in various ways. A filter typically considers only a small region of the input data a time, so it is defined by few parameters, keeping the number of learned parameters relatively small. Astronomical time series data can be convolved along the time dimension \citep[e.g.,][]{aguirre2019deepmultisurvey} or treated as an image, such as a phase-magnitude diagram, and convolved in both directions \citep[e.g.,][]{szklenar2020ogleimagebasedclassif},

Recurrent neural networks (RNNs) are designed to process sequential data. They process their input data step by step, sequentially, maintaining an internal state, or memory, which is both an output of the network from the previous step and an input to the following step alongside the next item in the sequence. In astronomy RNNs have seen the most use in real-time transient classification, where the light curve data arrive incrementally and classification is required at each step in order to prioritise follow-up \citep[e.g.,][]{charnockmoss2017rnnsne,carrascodavis2019rcnn,muthukrishna2019rapid,hlozek2023plasticcresults}. 

CNNs consider each data point in the context of its neighbours, while RNNs consider all of the points that came before a given point in the sequence, via memory. In many applications, such as large language models, these architectures are being eclipsed by transformers \citep{vaswani2017attention}, which use a so-called attention mechanism to consider each piece of input data in the context of the entire input while focussing only on those parts of the input that are relevant. In astronomical light curve classification, this architecture is only just starting to see adoption \citep[e.g.,][]{cabreravives2024alercetransformers}.
}

Neural networks can \edit{also} be used for tabular features, as was done by \citet{kim2021deeptransferlearning}. \edit{In this} case the model may learn useful combinations of features that can be transferred between datasets, and models can be trained for a combination of unstructured and tabular data \citep{szklenar2022multiinputcnnogle,healy2024ztfvariables}.

\edit{
A high-level comparison of the methods discussed in this section is shown in Table~\ref{table:ml_summary}. While all of the numerical inputs to these models can be considered as vectors, by vector inputs we specifically refer to the fact that the scaling of the different dimensions of inputs to kNNs and SVMs matter, while for tree-based models they do not. CNNs are primarily associated with images but can take any kind of spatial data, and also (typically fixed length) sequences. The model complexity reflects the complexity of the relationships or functions that the model can represent, which typically tracks with the number of trainable parameters and the training and inference time required (though not strictly).
}

\begin{table*}[ht]
\caption{\edit{Summary of main supervised machine learning models discussed in Sect. \ref{sect:ml:supervised}.}}\label{table:ml_summary}%
\begin{tabular}{@{}lllllll@{}}
\toprule
Method & Input & Input & Training data & Model \\
 & types & dimensionality & requirement & complexity \\
\midrule
kNN & vectors & low & low & low \\
SVM & vectors & low - medium & low - medium & medium \\
RF & tabular & low - medium & low - medium & medium \\
GBT & tabular & low - medium & medium & medium - high \\
MLP & vector & low - medium & medium & medium \\
CNN & images & high & medium - high & high \\
RNN & sequences & medium - high & high - very high & high \\
Transformer & sequences & very high & very high & very high \\
\botrule
\end{tabular}
\end{table*}


\subsection{Semi-supervised and active learning} \label{sect:activelearning}

It is often the case, notably in the context of astronomical survey data, that there is far more unlabelled data available than labelled data. Various techniques have been developed to leverage this data, generally falling under the umbrella of semi-supervised learning.

Self-training (adding high-confidence examples to the training set) and co-training \citep[a similar idea, but using multiple classifiers operating on different conditionally independent ``views'';][]{blum1998cotraining} are both methods for expanding a training set but only expand the class boundaries slightly, because they only work on examples for which the classifier is already reasonably confident \citep{richards2012activelearning}. \citet{rimoldini2019gaiadr2} applied self-training on a subset of features to fill in known gaps in other features, similar to co-training.

A subcategory of semi-supervised learning is positive unlabelled (PU) learning \citep{liu2003building,li2005pulearning,bekker2020learning}. Such situations occur when there is only labelled data for the positive class, for example, email spam or medical diagnoses, and a large set of unknown data which can contain both positive and negative examples. Under certain assumptions usual supervised algorithms can be used \citep{elkan2008learning}, but lack of negative labels makes estimation of metrics such as purity difficult. Despite its potential, this approach has rarely been applied in the context of variable stars; \citet{kliapets2025tesshybridpu} used it to identify hybrid pulsators in TESS data.

Active learning \citep{cohn1996active} is an approach to acquiring labels for previously unlabelled objects, typically those that are uncertain or lie in poorly sampled regions of the parameter space, where models tend to perform worse \citep{masci2014wiseclassification}. In astronomy these labels can come from human judgement (e.g. visual inspection of a light curve) or the acquisition of additional data \citep[such as spectroscopy of transients][]{ishida2019spectroscopicactivelearning}. Objects should be chosen in a way to provide the greatest expected benefit relative to the cost of procuring the label. There are many ways to do this: for example, \citet{ishida2019spectroscopicactivelearning} selected the most uncertain objects, while \citet{richards2012activelearning} used random forest proximity to find unlabelled sources in regions of the feature space that had relatively much more unlabelled data compared to labelled, also considering an approach that assigned higher weight to uncertain objects.

\citet{richards2012activelearning} found active learning this to be the most beneficial among semi-supervised techniques, exploiting the structure of the random forest model to choose maximally relevant examples for human review. \citet{healy2024ztfvariables} also employed active learning to expand their training set of ZTF data, relying on human review and selecting objects already highly scored by the classifier, rather than optimising for expected effect on test set probabilities.

\subsection{Unsupervised learning} \label{sect:unsupervised}

Unsupervised learning involves finding patterns in unlabelled data. Common applications include clustering (identifying groups of objects that are similar to each other), dimensionality reduction (summarising high-dimensional data in fewer dimensions) and anomaly detection (finding objects that are most dissimilar to others). Dimensionality reduction is related to representation learning, which we discuss in Sect. \ref{sect:unstructured}.


One of the first studies of unsupervised classification of a photometric survey was the application of the AutoClass algorithm to light curve features from the ASAS survey \citep{eyerblake2002asas, eyerblake2005asas}. AutoClass is a Bayesian unsupervised classification system that performs soft (probabilistic) clustering using mixture models \citep{cheeseman1996autoclass}.

$K$-means is a simple clustering approach. It is iterative: starting from randomly located cluster centroids, at each step, the algorithm assigns points to the nearest cluster, and then updates the cluster centroid to that of the points belonging to it. This repeats until convergence. Disadvantages of $k$-means include a fixed number of groups which must be chosen by the user, the hard assignments (a point belongs to a single cluster) and that it does not allow for differently sized or shaped clusters (and thus depends strongly on the relative scaling of features). \citet{rebbapragada2009anomalousperiodickmeans} used a modified version of $k$-means to identify anomalous folded light curves. Following the approach of time warp edit distance of subsequences proposed by \citet{mackenzie2016clusteringfeaturelearning}, \citet{valenzuela2018unsupervised} used hierarchical clustering with $k$-medoids, which is similar to $k$-means but uses an actual example as the centre of each cluster rather than the mean value.

Gaussian mixture models (GMMs) are another clustering method that address some of the limitations of $k$-means, representing clusters as Gaussian distributions, typically in higher dimensions and with non-trivial covariances. Fitting is done via the expectation maximisation algorithm. \citet{chattopadhyay2017gmmsgrbs} used GMMs to cluster gamma-ray bursts and discuss the comparisons with $k$-means, while \citet{ranaivomanana2025unsupervisedwdvalley} used it on (already dimensionality-reduced) features of variable stars. Note that GMMs can also be used in a supervised context, by fitting the distributions for different classes separately and comparing likelihoods.

Density-Based Spatial Clustering of Applications with Noise \citep[DBSCAN;][]{ester1996dbscan} is another unsupervised clustering algorithm, which is based on a notion of reachability and allows for flexible cluster shapes and a number of clusters defined by the data. A hierarchical version \citep[HDBSCAN;][]{campello2013hdbscan} was used by \citet{webb2020unsupervisedtransients} and \citet{pantoja2022semisupervised}.


Principal component analysis (PCA) is a classic technique to reduce the dimensionality of data. The data are linearly transformed into a new coordinate system in which the greatest variance is present in the lowest order components. The idea is that these contain most of the true signal, while higher order components can be dropped, thereby reducing the dimensionality. It can be a starting point for visualisation and feature exploration \citep[e.g.][]{johnstonoluseyi2017linearclassification}.

t-distributed stochastic neighbour embedding \citep[t-SNE;][]{vandermaaten2008tsne} and Uniform manifold approximation and projection \citep[UMAP;][]{mcinnes2018umap} are non-linear dimensionality reduction techniques, which seek to reduce dimensionality by preserving proximity (and in the case of UMAP, pushing distant points away from each other). These techniques are primarily used for data visualisation \citep[e.g.,][]{perezortiz2017oglebe}, though they (especially UMAP) can be used as pre-processing steps for clustering \citep[e.g.,][]{pantoja2022semisupervised,ranaivomanana2025unsupervisedwdvalley} or to find analogues \citep[e.g.,][]{martinez2021anomalydetectiondmdt}, but with caution.

Autoencoders are a type of deep learning model that learns a compressed representation of data, called latent variables, by minimising the error between input data and the reconstruction. This latent space can be used for clustering, to search for outliers \citep[e.g.][]{chan2022ztfanomalyvae}, and for simpler supervised models when labels are available \citep{huijse2025gaiaautoencoders}.


Isolation forest \citep{liu2008isolationforest} is similar to random forest, except with random splits. Anomalies are objects which consistently end up at low depths in said trees, implying that they are easily separated from the rest of the data. It was used in the context of transients by \citet{webb2020unsupervisedtransients}, \citet{malanchev2021ztfanomaly}, and \citet{chan2022ztfanomalyvae}. 

Unsupervised random forest instead explicitly trains a binary classifier on the original data versus a shuffled version (which removes all of the correlations). Running the classifier on the original data yields a proximity score between observations - measuring how often they reach the same leaf node - which can be used to find isolated points (or even for clustering). \citet{martinez2021anomalydetectiondmdt} used the approach on Kepler data. 

DBSCAN and its variants can also be used for anomaly detection as the algorithm marks points as outliers or noise if they are too far away from sufficiently dense clusters, an application which was explored by \citet{giles2019dbscanomaly} and \citet{webb2020unsupervisedtransients}.

The probability density or likelihood can also be modelled directly, in which case outliers are points lying in low-probability \citep{malanchev2021ztfanomaly} or low-likelihood \citep{soraisam2020novelty} regions. There are other methods which we do not discuss here for brevity, including local outlier factor \citep{breunig2000lof} and one-class SVM, both used by \citet{malanchev2021ztfanomaly}.

%% file: sections/sect06_gaiahighlights.tex

\section{Gaia science highlights} \label{Section:highlights}

Early experiments were conducted before the launch of the \gaia spacecraft on the use of machine learning for astronomical time series to prepare the \gaia variability processing and analysis. These included the analysis of ground-based data \citep{eyerblake2005asas} and tests on data from \gaia's predecessor, \textit{Hipparcos} \citep{dubath2011hipparcosperiodicvariables,rimoldini2012hipparcosunsolved}, with the latter employing tree-based models that were emerging at the time as an effective classification tool and were ultimately used in the \gaia classification.

As already mentioned, the \gaia mission is quite unique among time-domain surveys for three main reasons. First, it provides observations of more than 2 billion celestial sources in a full-sky survey. Second, there is unparalleled data diversity from one observing platform, including multi-epoch nearly simultaneous time series data of astrometry, photometry, spectrophotometry and spectroscopy. Third, its approach to the classification of variable sources is distinct from many other variability classification efforts, as it provides a machine learning global classification step, which provides variability groups that are then validated and refined by expert astronomers with procedural approaches tailored to particular variability types and subtypes (named Specific Object Studies).

In addition, apart from its use in the construction of training sets, the consortium generally limits analyses to purely \gaia data to maintain uniformity and consistency, although it is acknowledged that, for example, the use of infrared photometry would certainly be useful. Many other surveys require the information of the parallax or the colour to achieve good performance on the classification of the sources they observe.
It is also worth noting that special efforts in our analysis were developed to have general base rules to treat overlaps in the classification when a given source has several variability types assigned to it.

\subsection{Variability classification of the Gaia mission }

The \gaia{} variability classification efforts have grown with each data release. A few thousand RR Lyrae and Cepheids were published in DR1 \citep{eyer2017gaiadr1summary}, derived from several types of classifiers. A hierarchical classification approach in DR2 results in hundreds of thousands of high-amplitude pulsators \citep{rimoldini2019gaiadr2}. In DR3, the total was over ten million \citep{rimoldini2023gaiadr3}.

The DR3 variable catalogue was at the time of its publication in 2022 the largest such catalogue ever derived, covering the entire celestial sphere \citep{eyer2023dr3summary}. In addition to this summary article, twelve other published articles describe the work done for this data release on variable sources, together marking a clear milestone in the domain of variable star classification.

The iterative nature of the \gaia data releases also helps to correct for problems. For example, during the 2018 \gaia Sprint meeting in New York City\footnote{\url{https://gaia.lol/2018NYC.html}}, shortly after the second \gaia Data Release (DR2), it was unexpectedly discovered that some galaxies had been misclassified as RR\,Lyrae candidates \citep{mateu2020rrcompleteness}. How could such a mix-up occur between a variable star with a half-day period and an extended object like a galaxy? The explanation lies in the way \gaia collects its data: extended objects can produce spurious, artifact-driven variability when scanned from different angles, as explained in \cite{holl2023spurious}.

What initially seemed like an embarrassing issue in DR2 was transformed into a valuable outcome in DR3. In \gaia DR3, a specific training set of galaxies was introduced to prevent RR\,Lyrae contamination, resulting in the release of a catalogue containing 2.5 million galaxies \citep{rimoldini2023gaiadr3}.

Within these efforts, the development of the cross-match catalogue underlying the training set evolved considerably, simplifying from an initial machine learning approach \citep{rimoldini2017crossmatch} to a more scalable approach based on a multi-dimensional distance \citep{gavras2023xm}. Label uncertainty is reduced by careful cross-matching and by selecting reliable catalogues of training sources. In DR2, semi-supervised approaches were used to fill gaps in magnitude range and sky location.

In a later stage, the project GaiaVari\footnote{coordinated by Sednai S\`arl} \citep{eyer2024} engaged citizen scientists to classify variable sources using light curves, folded curves, colour-magnitude behaviour, positions in the Hertzsprung--Russell diagram, and their locations within the Milky Way.  This work acts as a validation of the DR3 classification of the detected variable sources. The results have been compared to the DR3 catalogues, with the aim of improving the trainings sets and making discoveries. Furthermore, the GaiaWeirdest\footnote{also coordinated by Sednai S\`arl} project whose goal is to identify sources displaying unusual variability properties is focusing on outlier and anomaly detection.

In addition to the articles published from the \gaia DR2 and DR3 variable source classification, we see that there has been an effort to validate, exploit, study the work, from different angles, different methods. Some are global like the GaiaVari citizen science project, some others are on specific groups such as the SOS activities inside the consortium, or GaiaWeirdest outside it. The work of the machine learning classification of sources is surrounded by multiple activities.

In the following subsections, we will present three direct applications, among many others, that a global classification enables researchers to accomplish.

\subsection{Variability across the Hertzsprung--Russell diagram}

Thanks to the \gaia data, a global description of the variable stars across the Hertzsprung--Russell diagram can be achieved \citep[see][]{eyer2019camd}. This study was mostly based on the data and classification of the second data release of \gaia and also thanks to identified types in the literature crossmatched to \gaia source IDs. It is well known that this fundamental diagram of stellar physics naturally separates, based on temperature (colour) and absolute magnitude, stars of different nature, i.e. mass and age. Although, obviously, reddening and extinction, metallicity, binarity, and rotation complicate a precise interpretation. Also in the giant branch or asymptotic giant branch, stars of different masses and different ages may be present in similar locations.
We produced in Fig.~\ref{fig:variabeinhrdiagram}, such similar diagram from the classification of DR4 (as a preview), with some other constrains and limitations. Even with these caveats, the description is impressive. The location of sources belonging to certain variability types can be pinpointed and the delineation of the instability zone can be compared with the theoretical predictions of pulsation theories \citep[see][]{deridder2023mspulsators}. This approach helps determine whether a specific pulsation mechanism is active, such as the kappa mechanism due to the opacity properties of the second helium ionization zone for Cepheids and RR\,Lyrae stars, or the iron opacity bump for Slowly Pulsating Stars. Also, the fraction of variable stars (within the precision of \gaia) can also be determined throughout the Hertzsprung--Russell diagram. Finally, for the first time, thanks to \gaia, it is possible to trace the motions of a large number of variable stars, spanning different variability types, within the Hertzsprung--Russell diagram — effectively creating an animated Hertzsprung--Russell diagram.

\subsection{Period--luminosity relations}

From the beginning of the \gaia project proposal, the period-luminosity relations were expected to benefit greatly from \gaia \citep{perryman2001gaia}. These relations are improved in two key ways. First, \gaia's unparalleled astrometric precision, for so many stars, reduces the parallax uncertainties, so improving the determination of absolute magnitudes. Second, \gaia enlarges the number of discovered or correctly classified sources of specific types for which the period-luminosity relation applies.

The first result of the period-luminosity relation for Cepheids with \gaia data has been published for the \gaia Data Release 1, \citep{clementini2017dr1plrelation}; later studies improved the results significantly using the subsequent releases. For example in DR3, \citet{riess2022cepheidplr} and \citet{cruzreyes2023cepheidplr} used Cepheids in clusters to circumvent the problem caused by the brightness of Galactic Cepheids and used \gaia data to determine the membership of Cepheid to clusters and the cluster distances.

The same spectacular improvements applies also to RR\,Lyrae stars, long period variables, and $\delta$\,Scuti stars. We focus here briefly on the latter. Among the first to detect a period luminosity relation in $\delta$\,Scuti stars were \citet{frolov1969deltascutipl} who used 6 stars as reported by \citet{dworak1975deltascutipl} who used 28 stars, and \citet{breger1975deltascutipl} who used 59 stars.
The $\delta$\,Scuti period luminosity relations with \gaia only data can be found in \cite{deridder2023mspulsators}, and it was made public at the data release date of July 2022. It has been a milestone in the topic. There are 8,760 stars in this relation! The Wesenheit magnitudes were chosen in order to have less sensitivity to interstellar matter.
Other studies using the \gaia parallax and the photometric data of other surveys from the literature, Kepler or TESS, have constrained the period luminosity relation of $\delta$\,Scuti \citep{ziaali2019deltascutipl, Barac2022deltascutipl, Poro2024deltascutipl}.
The $\delta$\,Scuti period luminosity was also studied by the OGLE team in the Magellanic Cloud, with 15,000 sources \citep{soszynski2023deltascutipl}. The period luminosity is well described by a simple linear relation, while the latest for the Milky Way and \gaia astrometry seems to require a broken law or a quadratic term.

\subsection{Transiting exoplanets}
Several methods can be used to detect exoplanets, including astrometry, radial velocities, microlensing, direct imaging, timing variations, and photometric transits. Deep Learning methods for identifying exoplanetary transits in densely sampled photometric surveys have grown rapidly in the literature, with applications to Kepler \citep{shallue2018deeplexoplkepler}, TESS \citep{cui2022tessexoptransit}, and preparations for PLATO \citep{zucker2018deepl4exopltransit,dvash2022deepl4exoptransit}; see also \citet{wang2024deeplgpu4exoptransit}.

Although it was clear from the beginning of the \gaia mission that astrometry would lead to many new exoplanet discoveries, \gaia was not optimized for detecting exoplanetary transits because of its relatively sparse sampling, which makes the unambiguous detection of short-duration transits particularly challenging. Nevertheless, some studies predicted that \gaia could identify a significant number of exoplanets via the transit method, ranging from a few hundred to a few thousand Jovian exoplanets using data from the 5-year nominal mission \citep{dzigan2012jovianexplanets}.

The approach used to detect exoplanetary transits with \gaia was specifically tailored to the characteristics of the mission. Because the classical Box Least Squares (BLS) algorithm is computationally expensive, the procedure was divided into two steps: first, a preselection of sources, and second, the application of an adapted BLS method to the selected subset. More details about these two steps are given below:

\begin{enumerate}
\item For the source preselection, two approaches were implemented. The first was based on selecting sources according to their astrophysical properties and some mission-related constraints, such as the limited relevance of searching for exoplanets near the faint limit of \gaia, given its photometric precision. 

The second approach was based on Machine Learning. A dedicated training set for exoplanets was created using stars with known exoplanetary transits, and a tree-based classification method identified through our classification framework was applied. This Machine Learning approach proved to be much more efficient. Consequently, for \gaia DR3, Machine Learning within \gaia was used for the initial screening of exoplanetary transit candidates, after which a BLS-type method was applied.

\item For the transit detection stage, the classical Box Least Squares (BLS) method \citep{kovacs2002bls} was adapted by \citet{panahi2021sbls}, and named Sparse BLS. In addition, all photometric bands ($G$, $G_{BP}$, $G_{RP}$) were merged into a single time series for the analysis, under the assumption that the transit is achromatic. Combining these bands is expected to enhance the sensitivity for exoplanet detection \citep[an approach also used for CoRoT data by][]{aigrain2008corotwhitelight}.
\end{enumerate}

This approach was implemented on 3.3 years of data from DR3, and the results were published as part of the third \gaia data release. Two exoplanets, \gaia-1b and \gaia-2b, were detected by the transit method and confirmed by radial velocity measurements \citep{panahi2022gaia2exoplanets}. The DR3 exoplanet transit table includes 214 sources: 173 known systems and 41 new candidates (including the two confirmed exoplanets mentioned above). The list of these 41 candidates is available in \citet{eyer2023dr3summary}.

Additional work on transiting exoplanets with \gaia data has been achieved. A specific collaboration with the TESS mission \citep{ricker2015tess} was established to verify TESS candidates using \gaia data. With just 34 months of \gaia data, \citet{panahi2022gaiatess} showed that approximately 5\% of TESS candidates are background eclipsing binaries and confirmed about 5\% of the transits detected. Based on the longer \gaia time span available in later releases, the fraction of TESS candidates for which Gaia can provide useful diagnostic information is expected to increase substantially.

%% file: sections/sect07_conclusion.tex
\section{Conclusions}

Time-domain astronomy is one of the imperial routes to understanding our Universe and its constituents. Multi-epoch surveys have been flourishing at a remarkable pace in the previous decades and are expected to continue to do so. As we have explained, among these, the \gaia mission stands as a landmark, with its results likely to remain a reference for decades.

The methods for handling such vast and diverse datasets have also burgeoned enormously. We reviewed some of the major approaches and focused on those applied to \gaia. What is clear is that we are in a rapidly evolving environment, particularly with advancements in AI and machine learning.

\edit{In light of the explosion in data size and the complexity of the analysis,} an additional key aspect is the processing time \edit{and resources required}. From the beginning this was seen as a major challenge for the success of the \gaia mission. \edit{Here} too advances are impressive; for example the development of GPU (Graphical Processing Unit) is \edit{enabling exploration of avenues} that were \edit{computationally} prohibitive in the past.

To summarise the lessons we can learn from having contributed for several decades to the domain and analysed \gaia data, we make a (non-exhaustive) list entitled the ``importance of'':
\begin{itemize}
\item analysing big and small numbers. Indeed, impactful scientific results can be achieved when many sources are put together, but a single source can be impactful in astronomy. So that is not because we have many sources that we should neglect the individual source or tiny samples. This item relates to the processing and visualisation of the data: a global processing and tailored analysis of individual sources. 
\item interacting with the data. The use of visualisation, summary plots of many sources, the exploration of a single source should be done.
\item balancing ``method'' and ``results''. We can put different weight on attention in doing research, we can take care of the methods that every small steps is optimized and checked, and we can analyse in details the results that a certain method is producing. This is a goal dilemma. Obviously impactful results emerge often when there is the right balance between the two approaches. 
\item using old and new methods. As mentioned, the comparison of results of methods is essential in order to be certain to contribute in a positive manner. But here we want to underline that the data is scrutinized under different angles, and we should not neglect traditional approaches. 
\item teaming astronomers and machine learning experts (here emphasizing the human component of these developments). Both to benefit from the combined expertise, and to ensure that the results are scientifically sensible and the data are maximally exploited.
\item being iterative. It is important to exercise the process end-to-end and not get lost in the optimisation of a single step. Unexpected results often appear at the conclusion of the analysis or even after the feedback from the community.
\item considering carefully the scientific objective at every step of the process, especially in the choice of training sets and evaluation metrics.
\end{itemize}

The \gaia mission in general and its time domain aspects in particular is of astounding success. The success relies on Gaia instrument performances, the different technological challenges were met\footnote{except the stability of the basic angle}, but also, and very importantly, on the ground-based processing and analysis of its data. As we see the scientific success, the growth of knowledge in science is achieved when multifaceted approach is used. There is no magic formula, no one-size-fits-all in science; its methods reveal their value when the science is done and has meaningful results.

\edit{

Looking to the future, we anticipate a growth in time-domain astronomy in many directions, driven by the continuation of existing surveys, the introduction of new data modalities at a large scale, and huge increases in the numbers of objects observed. These will necessitate further development and adaptation of existing analysis methods.

Perhaps the most anticipated upcoming time-domain survey is the Legacy Survey of Space and Time (LSST) being undertaken at the Vera C. Rubin Observatory in Chile since June of 2026. Over its planned ten years of operation, it will regularly observe a large fraction of the sky, generating millions of transient and variable-source alerts per night, and reaching tens of terabytes of data each night (tens of petabytes over the entire survey), by far the largest time-domain stream ever produced.

The LSST has already motivated advances in both machine learning applications in the context of the alert brokers and developments in analysis methods e.g. in the context of non-simultaneous multi-band observations of periodic variable stars. The forthcoming arrival of real survey data will put all of these methods to the test, and certainly drive further developments.

Of course the LSST is not the only new survey. At the time of writing this review, the Nancy Grace Roman Space Telescope has just been launched, which will observe in the near infrared. Joining it at L2 will be the ESA PLATO mission, to be launched in 2027 and study exoplanets and astroseismology.

As the number of objects observed increases and new wavelength and brightness regimes are probed, we also expect to observe new phenomena, so novelty detection methods will become crucial to realising the scientific potential of these efforts.

We can expect a growth in spectroscopic data as well. \gaia DR4 will see the first public release of the time series of low-resolution epoch spectroscopy from the blue and red photometers, and high-resolution spectroscopy from the Radial Velocity Spectrometer, offering exciting new avenues for analysis.
On the ground, new multi-object spectroscopic surveys such as 4MOST will vastly increase the amount of spectroscopic data available, benefiting techniques that can leverage multiple modalities.
In the more distant future, worth noting is also the Wide-field Spectroscopic Telescope (WST), a possible ESO facility for the post-ELT era, with a multi-object spectrograph, which could provide spectra time series.

Deep learning methods continue to offer promise and have seen less use in survey classification than in the identification of transients. Unsupervised techniques such as representation learning appear to us to be particularly promising, as they can effectively exploit large amounts of unlabelled data to generate a feature space that simplifies classification problems and thereby makes it easier to reduce problems of bias and overfitting.

The fifth and final \gaia data release, named the Legacy archive, is foreseen in 2030. As the \gaia results for variable sources have set many new milestones in the domain, we can imagine that \gaia will continue to be an important benchmark and testbed for the development of new methods and models long into the future. 
}

%% file: sn-bibliography.bib
@ARTICLE{hodgkin2021gaiasciencealert,
       author = {{Hodgkin}, S.~T. and {Harrison}, D.~L. and {Breedt}, E. and {Wevers}, T. and {Rixon}, G. and {Delgado}, A. and {Yoldas}, A. and {Kostrzewa-Rutkowska}, Z. and {Wyrzykowski}, {\L}. and {van Leeuwen}, M. and {Blagorodnova}, N. and {Campbell}, H. and {Eappachen}, D. and {Fraser}, M. and {Ihanec}, N. and {Koposov}, S.~E. and {Kruszy{\'n}ska}, K. and {Marton}, G. and {Rybicki}, K.~A. and {Brown}, A.~G.~A. and {Burgess}, P.~W. and {Busso}, G. and {Cowell}, S. and {De Angeli}, F. and {Diener}, C. and {Evans}, D.~W. and {Gilmore}, G. and {Holland}, G. and {Jonker}, P.~G. and {van Leeuwen}, F. and {Mignard}, F. and {Osborne}, P.~J. and {Portell}, J. and {Prusti}, T. and {Richards}, P.~J. and {Riello}, M. and {Seabroke}, G.~M. and {Walton}, N.~A. and {{\'A}brah{\'a}m}, P. and {Altavilla}, G. and {Baker}, S.~G. and {Bastian}, U. and {O'Brien}, P. and {de Bruijne}, J. and {Butterley}, T. and {Carrasco}, J.~M. and {Casta{\~n}eda}, J. and {Clark}, J.~S. and {Clementini}, G. and {Copperwheat}, C.~M. and {Cropper}, M. and {Damljanovic}, G. and {Davidson}, M. and {Davis}, C.~J. and {Dennefeld}, M. and {Dhillon}, V.~S. and {Dolding}, C. and {Dominik}, M. and {Esquej}, P. and {Eyer}, L. and {Fabricius}, C. and {Fridman}, M. and {Froebrich}, D. and {Garralda}, N. and {Gomboc}, A. and {Gonz{\'a}lez-Vidal}, J.~J. and {Guerra}, R. and {Hambly}, N.~C. and {Hardy}, L.~K. and {Holl}, B. and {Hourihane}, A. and {Japelj}, J. and {Kann}, D.~A. and {Kiss}, C. and {Knigge}, C. and {Kolb}, U. and {Komossa}, S. and {K{\'o}sp{\'a}l}, {\'A}. and {Kov{\'a}cs}, G. and {Kun}, M. and {Leto}, G. and {Lewis}, F. and {Littlefair}, S.~P. and {Mahabal}, A.~A. and {Mundell}, C.~G. and {Nagy}, Z. and {Padeletti}, D. and {Palaversa}, L. and {Pigulski}, A. and {Pretorius}, M.~L. and {van Reeven}, W. and {Ribeiro}, V.~A.~R.~M. and {Roelens}, M. and {Rowell}, N. and {Schartel}, N. and {Scholz}, A. and {Schwope}, A. and {Sip{\H{o}}cz}, B.~M. and {Smartt}, S.~J. and {Smith}, M.~D. and {Serraller}, I. and {Steeghs}, D. and {Sullivan}, M. and {Szabados}, L. and {Szegedi-Elek}, E. and {Tisserand}, P. and {Tomasella}, L. and {van Velzen}, S. and {Whitelock}, P.~A. and {Wilson}, R.~W. and {Young}, D.~R.},
        title = "{Gaia Early Data Release 3. Gaia photometric science alerts}",
      journal = {\aap},
         year = 2021,
        month = aug,
       volume = {652},
          eid = {A76},
        pages = {A76},
          doi = {10.1051/0004-6361/202140735},
archivePrefix = {arXiv},
       eprint = {2106.01394},
 primaryClass = {astro-ph.IM},
       adsurl = {https://ui.adsabs.harvard.edu/abs/2021A&A...652A..76H}
}

@ARTICLE{pont2006transitdetectprobability,
       author = {{Pont}, Fr{\'e}d{\'e}ric and {Zucker}, Shay and {Queloz}, Didier},
        title = "{The effect of red noise on planetary transit detection}",
      journal = {\mnras},
         year = 2006,
        month = nov,
       volume = {373},
       number = {1},
        pages = {231-242},
          doi = {10.1111/j.1365-2966.2006.11012.x},
archivePrefix = {arXiv},
       eprint = {astro-ph/0608597},
 primaryClass = {astro-ph},
       adsurl = {https://ui.adsabs.harvard.edu/abs/2006MNRAS.373..231P}
}

@ARTICLE{anderson2019periodredshifteffect,
       author = {{Anderson}, Richard I.},
        title = "{Towards a 1\% measurement of the Hubble constant: accounting for time dilation in variable-star light curves}",
      journal = {\aap},
         year = 2019,
        month = nov,
       volume = {631},
          eid = {A165},
        pages = {A165},
          doi = {10.1051/0004-6361/201936585},
archivePrefix = {arXiv},
       eprint = {1909.10847},
 primaryClass = {astro-ph.CO},
       adsurl = {https://ui.adsabs.harvard.edu/abs/2019A&A...631A.165A}
}

@ARTICLE{wang2024deeplgpu4exoptransit,
       author = {{Wang}, Kaitlyn and {Ge}, Jian and {Willis}, Kevin and {Wang}, Kevin and {Zhao}, Yinan},
        title = "{The GPU phase folding and deep learning method for detecting exoplanet transits}",
      journal = {\mnras},
         year = 2024,
        month = mar,
       volume = {528},
       number = {3},
        pages = {4053-4067},
          doi = {10.1093/mnras/stae245},
archivePrefix = {arXiv},
       eprint = {2312.02063},
 primaryClass = {astro-ph.EP},
       adsurl = {https://ui.adsabs.harvard.edu/abs/2024MNRAS.528.4053W}
}

@ARTICLE{cui2022tessexoptransit,
       author = {{Cui}, Kaiming and {Liu}, Junjie and {Feng}, Fabo and {Liu}, Jifeng},
        title = "{Identify Light-curve Signals with Deep Learning Based Object Detection Algorithm. I. Transit Detection}",
      journal = {\aj},
         year = 2022,
        month = jan,
       volume = {163},
       number = {1},
          eid = {23},
        pages = {23},
          doi = {10.3847/1538-3881/ac3482},
archivePrefix = {arXiv},
       eprint = {2108.00670},
 primaryClass = {astro-ph.EP},
       adsurl = {https://ui.adsabs.harvard.edu/abs/2022AJ....163...23C}
}

@ARTICLE{shallue2018deeplexoplkepler,
       author = {{Shallue}, Christopher J. and {Vanderburg}, Andrew},
        title = "{Identifying Exoplanets with Deep Learning: A Five-planet Resonant Chain around Kepler-80 and an Eighth Planet around Kepler-90}",
      journal = {\aj},
         year = 2018,
        month = feb,
       volume = {155},
       number = {2},
          eid = {94},
        pages = {94},
          doi = {10.3847/1538-3881/aa9e09},
archivePrefix = {arXiv},
       eprint = {1712.05044},
 primaryClass = {astro-ph.EP},
       adsurl = {https://ui.adsabs.harvard.edu/abs/2018AJ....155...94S}
}

@ARTICLE{dvash2022deepl4exoptransit,
       author = {{Dvash}, Elad and {Peleg}, Yam and {Zucker}, Shay and {Giryes}, Raja},
        title = "{Shallow Transits-Deep Learning. II. Identify Individual Exoplanetary Transits in Red Noise using Deep Learning}",
      journal = {\aj},
         year = 2022,
        month = may,
       volume = {163},
       number = {5},
          eid = {237},
        pages = {237},
          doi = {10.3847/1538-3881/ac5ea2},
archivePrefix = {arXiv},
       eprint = {2203.08017},
 primaryClass = {astro-ph.IM},
       adsurl = {https://ui.adsabs.harvard.edu/abs/2022AJ....163..237D}
}

@ARTICLE{zucker2018deepl4exopltransit,
       author = {{Zucker}, Shay and {Giryes}, Raja},
        title = "{Shallow Transits{\textemdash}Deep Learning. I. Feasibility Study of Deep Learning to Detect Periodic Transits of Exoplanets}",
      journal = {\aj},
         year = 2018,
        month = apr,
       volume = {155},
       number = {4},
          eid = {147},
        pages = {147},
          doi = {10.3847/1538-3881/aaae05},
archivePrefix = {arXiv},
       eprint = {1711.03163},
 primaryClass = {astro-ph.IM},
       adsurl = {https://ui.adsabs.harvard.edu/abs/2018AJ....155..147Z}
}

@ARTICLE{ripepi2023dr3cepheids,
       author = {{Ripepi}, V. and {Clementini}, G. and {Molinaro}, R. and {Leccia}, S. and {Plachy}, E. and {Moln{\'a}r}, L. and {Rimoldini}, L. and {Musella}, I. and {Marconi}, M. and {Garofalo}, A. and {Audard}, M. and {Holl}, B. and {Evans}, D.~W. and {Jevardat de Fombelle}, G. and {Lecoeur-Taibi}, I. and {Marchal}, O. and {Mowlavi}, N. and {Muraveva}, T. and {Nienartowicz}, K. and {Sartoretti}, P. and {Szabados}, L. and {Eyer}, L.},
        title = "{Gaia Data Release 3. Specific processing and validation of all sky RR Lyrae and Cepheid stars: The Cepheid sample}",
      journal = {\aap},
         year = 2023,
        month = jun,
       volume = {674},
          eid = {A17},
        pages = {A17},
          doi = {10.1051/0004-6361/202243990},
archivePrefix = {arXiv},
       eprint = {2206.06212},
 primaryClass = {astro-ph.SR},
       adsurl = {https://ui.adsabs.harvard.edu/abs/2023A&A...674A..17R}
}

@ARTICLE{leavitt1912periodlum,
       author = {{Leavitt}, Henrietta S. and {Pickering}, Edward C.},
        title = "{Periods of 25 Variable Stars in the Small Magellanic Cloud.}",
      journal = {Harvard College Obs. Circ.},
         year = 1912,
        month = mar,
       volume = {173},
        pages = {1-3},
       adsurl = {https://ui.adsabs.harvard.edu/abs/1912HarCi.173....1L}
}

@ARTICLE{holl2023spurious,
       author = {{Holl}, B. and {Fabricius}, C. and {Portell}, J. and {Lindegren}, L. and {Panuzzo}, P. and {Bernet}, M. and {Casta{\~n}eda}, J. and {Jevardat de Fombelle}, G. and {Audard}, M. and {Ducourant}, C. and {Harrison}, D.~L. and {Evans}, D.~W. and {Busso}, G. and {Sozzetti}, A. and {Gosset}, E. and {Arenou}, F. and {De Angeli}, F. and {Riello}, M. and {Eyer}, L. and {Rimoldini}, L. and {Gavras}, P. and {Mowlavi}, N. and {Nienartowicz}, K. and {Lecoeur-Ta{\"\i}bi}, I. and {Garc{\'\i}a-Lario}, P. and {Pourbaix}, D.},
        title = "{Gaia Data Release 3. Gaia scan-angle-dependent signals and spurious periods}",
      journal = {\aap},
         year = 2023,
        month = jun,
       volume = {674},
          eid = {A25},
        pages = {A25},
          doi = {10.1051/0004-6361/202245353},
archivePrefix = {arXiv},
       eprint = {2212.11971},
 primaryClass = {astro-ph.IM},
       adsurl = {https://ui.adsabs.harvard.edu/abs/2023A&A...674A..25H}
}

@ARTICLE{mateu2020rrcompleteness,
       author = {{Mateu}, Cecilia and {Holl}, Berry and {De Ridder}, Joris and {Rimoldini}, Lorenzo},
        title = "{Empirical completeness assessment of the Gaia DR2, Pan-STARRS 1, and ASAS-SN-II RR Lyrae catalogues}",
      journal = {\mnras},
         year = 2020,
        month = aug,
       volume = {496},
       number = {3},
        pages = {3291-3307},
          doi = {10.1093/mnras/staa1676},
archivePrefix = {arXiv},
       eprint = {2006.09416},
 primaryClass = {astro-ph.GA},
       adsurl = {https://ui.adsabs.harvard.edu/abs/2020MNRAS.496.3291M}
}

@ARTICLE{frolov1969deltascutipl,
       author = {{Frolov}, M.~S.},
        title = "{Period-luminosity and period-radius relations for delta Scuti stars.}",
      journal = {Astronomicheskij Tsirkulyar},
         year = 1969,
        month = jan,
       volume = {505},
        pages = {1-3},
       adsurl = {https://ui.adsabs.harvard.edu/abs/1969ATsir.505....1F}
}

@ARTICLE{dworak1975deltascutipl,
       author = {{Dworak}, T.~Z. and {Zieba}, S.},
        title = "{On the Period-Luminosity Relation of the delta Scuti Stars}",
      journal = {Information Bulletin on Variable Stars},
         year = 1975,
        month = jun,
       volume = {1005},
        pages = {1},
       adsurl = {https://ui.adsabs.harvard.edu/abs/1975IBVS.1005....1D}
}

@ARTICLE{breger1975deltascutipl,
       author = {{Breger}, M. and {Bregman}, J.~N.},
        title = "{Period-luminosity-color relations and pulsation modes of pulsating variable stars.}",
      journal = {\apj},
         year = 1975,
        month = sep,
       volume = {200},
        pages = {343-353},
          doi = {10.1086/153794},
       adsurl = {https://ui.adsabs.harvard.edu/abs/1975ApJ...200..343B}
}

@ARTICLE{Poro2024deltascutipl,
       author = {{Poro}, Atila and {Jafarzadeh}, S. Javad and {Harzandjadidi}, Roghaye and {Madani}, Mohammad and {Bozorgzadeh}, Elnaz and {Jahangiri}, Esfandiar and {Sarostad}, Ahmad and {Alizadehsabegh}, Ailar and {Hadizadeh}, Maryam and {EsmaeiliVakilabadi}, Mohammad},
        title = "{Period{\textendash}Luminosity Relationship for {\ensuremath{\delta}} Scuti Stars Revisited}",
      journal = {Res. Astron. Astrophys.},
         year = 2024,
        month = feb,
       volume = {24},
       number = {2},
          eid = {025011},
        pages = {025011},
          doi = {10.1088/1674-4527/ad1b0f},
archivePrefix = {arXiv},
       eprint = {2401.01091},
 primaryClass = {astro-ph.SR},
       adsurl = {https://ui.adsabs.harvard.edu/abs/2024RAA....24b5011P}
}

@ARTICLE{Barac2022deltascutipl,
       author = {{Barac}, Natascha and {Bedding}, Timothy R. and {Murphy}, Simon J. and {Hey}, Daniel R.},
        title = "{Revisiting bright {\ensuremath{\delta}} Scuti stars and their period-luminosity relation with TESS and Gaia DR3}",
      journal = {\mnras},
         year = 2022,
        month = oct,
       volume = {516},
       number = {2},
        pages = {2080-2094},
          doi = {10.1093/mnras/stac2132},
archivePrefix = {arXiv},
       eprint = {2207.00343},
 primaryClass = {astro-ph.SR},
       adsurl = {https://ui.adsabs.harvard.edu/abs/2022MNRAS.516.2080B}
}

@ARTICLE{ziaali2019deltascutipl,
       author = {{Ziaali}, Elham and {Bedding}, Timothy R. and {Murphy}, Simon J. and {Van Reeth}, Timothy and {Hey}, Daniel R.},
        title = "{The period-luminosity relation for {\ensuremath{\delta}} Scuti stars using Gaia DR2 parallaxes}",
      journal = {\mnras},
         year = 2019,
        month = jul,
       volume = {486},
       number = {3},
        pages = {4348-4353},
          doi = {10.1093/mnras/stz1110},
archivePrefix = {arXiv},
       eprint = {1904.08101},
 primaryClass = {astro-ph.SR},
       adsurl = {https://ui.adsabs.harvard.edu/abs/2019MNRAS.486.4348Z}
}

@ARTICLE{soszynski2023deltascutipl,
       author = {{Soszy{\'n}ski}, I. and {Pietrukowicz}, P. and {Udalski}, A. and {Skowron}, J. and {Szyma{\'n}ski}, M.~K. and {Poleski}, R. and {Skowron}, D.~M. and {Koz{\l}owski}, S. and {Mr{\'o}z}, P. and {Iwanek}, P. and {Wrona}, M. and {Ulaczyk}, K. and {Rybicki}, K. and {Gromadzki}, M. and {Mr{\'o}z}, M.},
        title = "{The OGLE Collection of Variable Stars. Over 15 000 {\ensuremath{\delta}} Scuti Stars in the Large Magellanic Cloud}",
      journal = {\actaa},
         year = 2023,
        month = nov,
       volume = {73},
       number = {2},
        pages = {105-126},
          doi = {10.32023/0001-5237/73.2.1},
archivePrefix = {arXiv},
       eprint = {2309.15147},
 primaryClass = {astro-ph.SR},
       adsurl = {https://ui.adsabs.harvard.edu/abs/2023AcA....73..105S}
}

@ARTICLE{panahi2022gaia2exoplanets,
       author = {{Panahi}, Aviad and {Zucker}, Shay and {Clementini}, Gisella and {Audard}, Marc and {Binnenfeld}, Avraham and {Cusano}, Felice and {Evans}, Dafydd Wyn and {Gomel}, Roy and {Holl}, Berry and {Ilyin}, Ilya and {de Fombelle}, Gr{\'e}gory Jevardat and {Mazeh}, Tsevi and {Mowlavi}, Nami and {Nienartowicz}, Krzysztof and {Rimoldini}, Lorenzo and {Shahaf}, Sahar and {Eyer}, Laurent},
        title = "{The detection of transiting exoplanets by Gaia}",
      journal = {\aap},
         year = 2022,
        month = jul,
       volume = {663},
          eid = {A101},
        pages = {A101},
          doi = {10.1051/0004-6361/202243497},
archivePrefix = {arXiv},
       eprint = {2205.10197},
 primaryClass = {astro-ph.EP},
       adsurl = {https://ui.adsabs.harvard.edu/abs/2022A&A...663A.101P}
}

@ARTICLE{alcock1998At2ceprvtau,
       author = {{Alcock}, C. and {Allsman}, R.~A. and {Alves}, D.~R. and {Axelrod}, T.~S. and {Becker}, A. and {Bennett}, D.~P. and {Cook}, K.~H. and {Freeman}, K.~C. and {Griest}, K. and {Lawson}, W.~A. and {Lehner}, M.~J. and {Marshall}, S.~L. and {Minniti}, D. and {Peterson}, B.~A. and {Pollard}, Karen R. and {Pratt}, M.~R. and {Quinn}, P.~J. and {Rodgers}, A.~W. and {Sutherland}, W. and {Tomaney}, A. and {Welch}, D.~L.},
        title = "{The MACHO Project LMC Variable Star Inventory. VII. The Discovery of RV Tauri Stars and New Type II Cepheids in the Large Magellanic Cloud}",
      journal = {\aj},
         year = 1998,
        month = may,
       volume = {115},
       number = {5},
        pages = {1921-1933},
          doi = {10.1086/300317},
archivePrefix = {arXiv},
       eprint = {astro-ph/9708039},
 primaryClass = {astro-ph},
       adsurl = {https://ui.adsabs.harvard.edu/abs/1998AJ....115.1921A}
}

@ARTICLE{beaulieu1995eroscepheids,
       author = {{Beaulieu}, J.~P. and {Grison}, P. and {Tobin}, W. and {Pritchard}, J.~D. and {Ferlet}, R. and {Lepeintre}, F. and {Vidal-Madjar}, A. and {Maurice}, E. and {Prevot}, L. and {Gry}, C. and {Guibert}, J. and {Moreau}, O. and {Tajhamady}, F. and {Aubourg}, E. and {Bareyre}, P. and {Coutures}, C. and {Gros}, M. and {Laurent}, B. and {Lachieze-Rey}, M. and {Lesquoy}, E. and {Magneville}, C. and {Milsztajn}, A. and {Moscoso}, L. and {Queinnec}, F. and {Renault}, C. and {Rich}, J. and {Spiro}, M. and {Vigroux}, L. and {Zylberajch}, S. and {Ansari}, R. and {Cavalier}, F. and {Moniez}, M.},
        title = "{EROS variable stars: fundamental-mode and first-overtone Cepheids in the bar of the Large Magellanic Cloud.}",
      journal = {\aap},
         year = 1995,
        month = nov,
       volume = {303},
        pages = {137},
          doi = {10.48550/arXiv.astro-ph/9505063},
archivePrefix = {arXiv},
       eprint = {astro-ph/9505063},
 primaryClass = {astro-ph},
       adsurl = {https://ui.adsabs.harvard.edu/abs/1995A&A...303..137B}
}

@ARTICLE{udalski1999lmccepheids,
       author = {{Udalski}, A. and {Soszynski}, I. and {Szymanski}, M. and {Kubiak}, M. and {Pietrzynski}, G. and {Wozniak}, P. and {Zebrun}, K.},
        title = "{The Optical Gravitational Lensing Experiment. Cepheids in the Magellanic Clouds. IV. Catalog of Cepheids from the Large Magellanic Cloud}",
      journal = {\actaa},
         year = 1999,
        month = sep,
       volume = {49},
        pages = {223-317},
          doi = {10.48550/arXiv.astro-ph/9908317},
archivePrefix = {arXiv},
       eprint = {astro-ph/9908317},
 primaryClass = {astro-ph},
       adsurl = {https://ui.adsabs.harvard.edu/abs/1999AcA....49..223U}
}

@ARTICLE{panahi2022gaiatess,
       author = {{Panahi}, Aviad and {Mazeh}, Tsevi and {Zucker}, Shay and {Latham}, David W. and {Collins}, Karen A. and {Rimoldini}, Lorenzo and {Evans}, Dafydd Wyn and {Eyer}, Laurent},
        title = "{Gaia-TESS synergy: improving the identification of transit candidates}",
      journal = {\aap},
         year = 2022,
        month = nov,
       volume = {667},
          eid = {A14},
        pages = {A14},
          doi = {10.1051/0004-6361/202244207},
archivePrefix = {arXiv},
       eprint = {2209.05845},
 primaryClass = {astro-ph.EP},
       adsurl = {https://ui.adsabs.harvard.edu/abs/2022A&A...667A..14P}
}

@ARTICLE{ricker2015tess,
       author = {{Ricker}, George R. and {Winn}, Joshua N. and {Vanderspek}, Roland and {Latham}, David W. and {Bakos}, G{\'a}sp{\'a}r {\'A}. and {Bean}, Jacob L. and {Berta-Thompson}, Zachory K. and {Brown}, Timothy M. and {Buchhave}, Lars and {Butler}, Nathaniel R. and {Butler}, R. Paul and {Chaplin}, William J. and {Charbonneau}, David and {Christensen-Dalsgaard}, J{\o}rgen and {Clampin}, Mark and {Deming}, Drake and {Doty}, John and {De Lee}, Nathan and {Dressing}, Courtney and {Dunham}, Edward W. and {Endl}, Michael and {Fressin}, Francois and {Ge}, Jian and {Henning}, Thomas and {Holman}, Matthew J. and {Howard}, Andrew W. and {Ida}, Shigeru and {Jenkins}, Jon M. and {Jernigan}, Garrett and {Johnson}, John Asher and {Kaltenegger}, Lisa and {Kawai}, Nobuyuki and {Kjeldsen}, Hans and {Laughlin}, Gregory and {Levine}, Alan M. and {Lin}, Douglas and {Lissauer}, Jack J. and {MacQueen}, Phillip and {Marcy}, Geoffrey and {McCullough}, Peter R. and {Morton}, Timothy D. and {Narita}, Norio and {Paegert}, Martin and {Palle}, Enric and {Pepe}, Francesco and {Pepper}, Joshua and {Quirrenbach}, Andreas and {Rinehart}, Stephen A. and {Sasselov}, Dimitar and {Sato}, Bun'ei and {Seager}, Sara and {Sozzetti}, Alessandro and {Stassun}, Keivan G. and {Sullivan}, Peter and {Szentgyorgyi}, Andrew and {Torres}, Guillermo and {Udry}, Stephane and {Villasenor}, Joel},
        title = "{Transiting Exoplanet Survey Satellite (TESS)}",
      journal = {J. Astron. Telesc. Instrum. Syst.},
         year = 2015,
        month = jan,
       volume = {1},
          eid = {014003},
        pages = {014003},
          doi = {10.1117/1.JATIS.1.1.014003},
       adsurl = {https://ui.adsabs.harvard.edu/abs/2015JATIS...1a4003R}
}

@ARTICLE{kovacs2002bls,
       author = {{Kov{\'a}cs}, G. and {Zucker}, S. and {Mazeh}, T.},
        title = "{A box-fitting algorithm in the search for periodic transits}",
      journal = {\aap},
         year = 2002,
        month = aug,
       volume = {391},
        pages = {369-377},
          doi = {10.1051/0004-6361:20020802},
archivePrefix = {arXiv},
       eprint = {astro-ph/0206099},
 primaryClass = {astro-ph},
       adsurl = {https://ui.adsabs.harvard.edu/abs/2002A&A...391..369K}
}

@ARTICLE{dzigan2012jovianexplanets,
       author = {{Dzigan}, Yifat and {Zucker}, Shay},
        title = "{Detection of Transiting Jovian Exoplanets by Gaia Photometry{\textemdash}Expected Yield}",
      journal = {\apjl},
         year = 2012,
        month = jul,
       volume = {753},
       number = {1},
          eid = {L1},
        pages = {L1},
          doi = {10.1088/2041-8205/753/1/L1},
archivePrefix = {arXiv},
       eprint = {1205.4725},
 primaryClass = {astro-ph.EP},
       adsurl = {https://ui.adsabs.harvard.edu/abs/2012ApJ...753L...1D}
}

@ARTICLE{panahi2021sbls,
       author = {{Panahi}, Aviad and {Zucker}, Shay},
        title = "{Sparse Box-fitting Least Squares}",
      journal = {\pasp},
         year = 2021,
        month = feb,
       volume = {133},
       number = {1020},
          eid = {024502},
        pages = {024502},
          doi = {10.1088/1538-3873/abd9ab},
archivePrefix = {arXiv},
       eprint = {2103.06193},
 primaryClass = {astro-ph.IM},
       adsurl = {https://ui.adsabs.harvard.edu/abs/2021PASP..133b4502P}
}

@ARTICLE{riess2022cepheidplr,
       author = {{Riess}, Adam G. and {Breuval}, Louise and {Yuan}, Wenlong and {Casertano}, Stefano and {Macri}, Lucas M. and {Bowers}, J. Bradley and {Scolnic}, Dan and {Cantat-Gaudin}, Tristan and {Anderson}, Richard I. and {Cruz Reyes}, Mauricio},
        title = "{Cluster Cepheids with High Precision Gaia Parallaxes, Low Zero-point Uncertainties, and Hubble Space Telescope Photometry}",
      journal = {\apj},
         year = 2022,
        month = oct,
       volume = {938},
       number = {1},
          eid = {36},
        pages = {36},
          doi = {10.3847/1538-4357/ac8f24},
archivePrefix = {arXiv},
       eprint = {2208.01045},
 primaryClass = {astro-ph.CO},
       adsurl = {https://ui.adsabs.harvard.edu/abs/2022ApJ...938...36R}
}

@ARTICLE{cruzreyes2023cepheidplr,
       author = {{Cruz Reyes}, Mauricio and {Anderson}, Richard I.},
        title = "{A 0.9\% calibration of the Galactic Cepheid luminosity scale based on Gaia DR3 data of open clusters and Cepheids}",
      journal = {\aap},
         year = 2023,
        month = apr,
       volume = {672},
          eid = {A85},
        pages = {A85},
          doi = {10.1051/0004-6361/202244775},
archivePrefix = {arXiv},
       eprint = {2208.09403},
 primaryClass = {astro-ph.GA},
       adsurl = {https://ui.adsabs.harvard.edu/abs/2023A&A...672A..85C}
}

@ARTICLE{perryman2001gaia,
       author = {{Perryman}, M.~A.~C. and {de Boer}, K.~S. and {Gilmore}, G. and {H{\o}g}, E. and {Lattanzi}, M.~G. and {Lindegren}, L. and {Luri}, X. and {Mignard}, F. and {Pace}, O. and {de Zeeuw}, P.~T.},
        title = "{GAIA: Composition, formation and evolution of the Galaxy}",
      journal = {\aap},
         year = 2001,
        month = apr,
       volume = {369},
        pages = {339-363},
          doi = {10.1051/0004-6361:20010085},
archivePrefix = {arXiv},
       eprint = {astro-ph/0101235},
 primaryClass = {astro-ph},
       adsurl = {https://ui.adsabs.harvard.edu/abs/2001A&A...369..339P}
}

@ARTICLE{clementini2017dr1plrelation,
       author = {{Gaia Collaboration} and {Clementini}, G. and {Eyer}, L. and {Ripepi}, V. and {Marconi}, M. and {Muraveva}, T. and {Garofalo}, A. and {Sarro}, L.~M. and {Palmer}, M. and {Luri}, X. and {Molinaro}, R. and {Rimoldini}, L. and {Szabados}, L. and {Musella}, I. and {Anderson}, R.~I. and {Prusti}, T. and {de Bruijne}, J.~H.~J. and {Brown}, A.~G.~A. and {Vallenari}, A. and {Babusiaux}, C. and {Bailer-Jones}, C.~A.~L. and {Bastian}, U. and {Biermann}, M. and {Evans}, D.~W. and {Jansen}, F. and {Jordi}, C. and {Klioner}, S.~A. and {Lammers}, U. and {Lindegren}, L. and {Mignard}, F. and {Panem}, C. and {Pourbaix}, D. and {Randich}, S. and {Sartoretti}, P. and {Siddiqui}, H.~I. and {Soubiran}, C. and {Valette}, V. and {van Leeuwen}, F. and {Walton}, N.~A. and {Aerts}, C. and {Arenou}, F. and {Cropper}, M. and {Drimmel}, R. and {H{\o}g}, E. and {Katz}, D. and {Lattanzi}, M.~G. and {O'Mullane}, W. and {Grebel}, E.~K. and {Holland}, A.~D. and {Huc}, C. and {Passot}, X. and {Perryman}, M. and {Bramante}, L. and {Cacciari}, C. and {Casta{\~n}eda}, J. and {Chaoul}, L. and {Cheek}, N. and {De Angeli}, F. and {Fabricius}, C. and {Guerra}, R. and {Hern{\'a}ndez}, J. and {Jean-Antoine-Piccolo}, A. and {Masana}, E. and {Messineo}, R. and {Mowlavi}, N. and {Nienartowicz}, K. and {Ord{\'o}{\~n}ez-Blanco}, D. and {Panuzzo}, P. and {Portell}, J. and {Richards}, P.~J. and {Riello}, M. and {Seabroke}, G.~M. and {Tanga}, P. and {Th{\'e}venin}, F. and {Torra}, J. and {Els}, S.~G. and {Gracia-Abril}, G. and {Comoretto}, G. and {Garcia-Reinaldos}, M. and {Lock}, T. and {Mercier}, E. and {Altmann}, M. and {Andrae}, R. and {Astraatmadja}, T.~L. and {Bellas-Velidis}, I. and {Benson}, K. and {Berthier}, J. and {Blomme}, R. and {Busso}, G. and {Carry}, B. and {Cellino}, A. and {Cowell}, S. and {Creevey}, O. and {Cuypers}, J. and {Davidson}, M. and {De Ridder}, J. and {de Torres}, A. and {Delchambre}, L. and {Dell'Oro}, A. and {Ducourant}, C. and {Fr{\'e}mat}, Y. and {Garc{\'\i}a-Torres}, M. and {Gosset}, E. and {Halbwachs}, J. -L. and {Hambly}, N.~C. and {Harrison}, D.~L. and {Hauser}, M. and {Hestroffer}, D. and {Hodgkin}, S.~T. and {Huckle}, H.~E. and {Hutton}, A. and {Jasniewicz}, G. and {Jordan}, S. and {Kontizas}, M. and {Korn}, A.~J. and {Lanzafame}, A.~C. and {Manteiga}, M. and {Moitinho}, A. and {Muinonen}, K. and {Osinde}, J. and {Pancino}, E. and {Pauwels}, T. and {Petit}, J. -M. and {Recio-Blanco}, A. and {Robin}, A.~C. and {Siopis}, C. and {Smith}, M. and {Smith}, K.~W. and {Sozzetti}, A. and {Thuillot}, W. and {van Reeven}, W. and {Viala}, Y. and {Abbas}, U. and {Abreu Aramburu}, A. and {Accart}, S. and {Aguado}, J.~J. and {Allan}, P.~M. and {Allasia}, W. and {Altavilla}, G. and {{\'A}lvarez}, M.~A. and {Alves}, J. and {Andrei}, A.~H. and {Anglada Varela}, E. and {Antiche}, E. and {Antoja}, T. and {Ant{\'o}n}, S. and {Arcay}, B. and {Bach}, N. and {Baker}, S.~G. and {Balaguer-N{\'u}{\~n}ez}, L. and {Barache}, C. and {Barata}, C. and {Barbier}, A. and {Barblan}, F. and {Barrado y Navascu{\'e}s}, D. and {Barros}, M. and {Barstow}, M.~A. and {Becciani}, U. and {Bellazzini}, M. and {Bello Garc{\'\i}a}, A. and {Belokurov}, V. and {Bendjoya}, P. and {Berihuete}, A. and {Bianchi}, L. and {Bienaym{\'e}}, O. and {Billebaud}, F. and {Blagorodnova}, N. and {Blanco-Cuaresma}, S. and {Boch}, T. and {Bombrun}, A. and {Borrachero}, R. and {Bouquillon}, S. and {Bourda}, G. and {Bragaglia}, A. and {Breddels}, M.~A. and {Brouillet}, N. and {Br{\"u}semeister}, T. and {Bucciarelli}, B. and {Burgess}, P. and {Burgon}, R. and {Burlacu}, A. and {Busonero}, D. and {Buzzi}, R. and {Caffau}, E. and {Cambras}, J. and {Campbell}, H. and {Cancelliere}, R. and {Cantat-Gaudin}, T. and {Carlucci}, T. and {Carrasco}, J.~M. and {Castellani}, M. and {Charlot}, P. and {Charnas}, J. and {Chiavassa}, A. and {Clotet}, M. and {Cocozza}, G. and {Collins}, R.~S. and {Costigan}, G. and {Crifo}, F. and {Cross}, N.~J.~G. and {Crosta}, M. and {Crowley}, C. and {Dafonte}, C. and {Damerdji}, Y. and {Dapergolas}, A. and {David}, P. and {David}, M. and {De Cat}, P. and {de Felice}, F. and {de Laverny}, P. and {De Luise}, F. and {De March}, R. and {de Souza}, R. and {Debosscher}, J. and {del Pozo}, E. and {Delbo}, M. and {Delgado}, A. and {Delgado}, H.~E. and {Di Matteo}, P. and {Diakite}, S. and {Distefano}, E. and {Dolding}, C. and {Dos Anjos}, S. and {Drazinos}, P. and {Dur{\'a}n}, J. and {Dzigan}, Y. and {Edvardsson}, B. and {Enke}, H. and {Evans}, N.~W. and {Eynard Bontemps}, G. and {Fabre}, C. and {Fabrizio}, M. and {Falc{\~a}o}, A.~J. and {Farr{\`a}s Casas}, M. and {Federici}, L. and {Fedorets}, G. and {Fern{\'a}ndez-Hern{\'a}ndez}, J. and {Fernique}, P. and {Fienga}, A. and {Figueras}, F. and {Filippi}, F. and {Findeisen}, K. and {Fonti}, A. and {Fouesneau}, M. and {Fraile}, E. and {Fraser}, M. and {Fuchs}, J. and {Gai}, M. and {Galleti}, S. and {Galluccio}, L. and {Garabato}, D. and {Garc{\'\i}a-Sedano}, F. and {Garralda}, N. and {Gavras}, P. and {Gerssen}, J. and {Geyer}, R. and {Gilmore}, G. and {Girona}, S. and {Giuffrida}, G. and {Gomes}, M. and {Gonz{\'a}lez-Marcos}, A. and {Gonz{\'a}lez-N{\'u}{\~n}ez}, J. and {Gonz{\'a}lez-Vidal}, J.~J. and {Granvik}, M. and {Guerrier}, A. and {Guillout}, P. and {Guiraud}, J. and {G{\'u}rpide}, A. and {Guti{\'e}rrez-S{\'a}nchez}, R. and {Guy}, L.~P. and {Haigron}, R. and {Hatzidimitriou}, D. and {Haywood}, M. and {Heiter}, U. and {Helmi}, A. and {Hobbs}, D. and {Hofmann}, W. and {Holl}, B. and {Holland}, G. and {Hunt}, J.~A.~S. and {Hypki}, A. and {Icardi}, V. and {Irwin}, M. and {Jevardat de Fombelle}, G. and {Jofr{\'e}}, P. and {Jonker}, P.~G. and {Jorissen}, A. and {Julbe}, F. and {Karampelas}, A. and {Kochoska}, A. and {Kohley}, R. and {Kolenberg}, K. and {Kontizas}, E. and {Koposov}, S.~E. and {Kordopatis}, G. and {Koubsky}, P. and {Krone-Martins}, A. and {Kudryashova}, M. and {Bachchan}, R.~K. and {Lacoste-Seris}, F. and {Lanza}, A.~F. and {Lavigne}, J. -B. and {Le Poncin-Lafitte}, C. and {Lebreton}, Y. and {Lebzelter}, T. and {Leccia}, S. and {Leclerc}, N. and {Lecoeur-Taibi}, I. and {Lemaitre}, V. and {Lenhardt}, H. and {Leroux}, F. and {Liao}, S. and {Licata}, E. and {Lindstr{\o}m}, H.~E.~P. and {Lister}, T.~A. and {Livanou}, E. and {Lobel}, A. and {L{\"o}ffler}, W. and {L{\'o}pez}, M. and {Lorenz}, D. and {MacDonald}, I. and {Magalh{\~a}es Fernandes}, T. and {Managau}, S. and {Mann}, R.~G. and {Mantelet}, G. and {Marchal}, O. and {Marchant}, J.~M. and {Marinoni}, S. and {Marrese}, P.~M. and {Marschalk{\'o}}, G. and {Marshall}, D.~J. and {Mart{\'\i}n-Fleitas}, J.~M. and {Martino}, M. and {Mary}, N. and {Matijevi{\v{c}}}, G. and {McMillan}, P.~J. and {Messina}, S. and {Michalik}, D. and {Millar}, N.~R. and {Miranda}, B.~M.~H. and {Molina}, D. and {Molinaro}, M. and {Moln{\'a}r}, L. and {Moniez}, M. and {Montegriffo}, P. and {Mor}, R. and {Mora}, A. and {Morbidelli}, R. and {Morel}, T. and {Morgenthaler}, S. and {Morris}, D. and {Mulone}, A.~F. and {Narbonne}, J. and {Nelemans}, G. and {Nicastro}, L. and {Noval}, L. and {Ord{\'e}novic}, C. and {Ordieres-Mer{\'e}}, J. and {Osborne}, P. and {Pagani}, C. and {Pagano}, I. and {Pailler}, F. and {Palacin}, H. and {Palaversa}, L. and {Parsons}, P. and {Pecoraro}, M. and {Pedrosa}, R. and {Pentik{\"a}inen}, H. and {Pichon}, B. and {Piersimoni}, A.~M. and {Pineau}, F. -X. and {Plachy}, E. and {Plum}, G. and {Poujoulet}, E. and {Pr{\v{s}}a}, A. and {Pulone}, L. and {Ragaini}, S. and {Rago}, S. and {Rambaux}, N. and {Ramos-Lerate}, M. and {Ranalli}, P. and {Rauw}, G. and {Read}, A. and {Regibo}, S. and {Reyl{\'e}}, C. and {Ribeiro}, R.~A. and {Riva}, A. and {Rixon}, G. and {Roelens}, M. and {Romero-G{\'o}mez}, M. and {Rowell}, N. and {Royer}, F. and {Ruiz-Dern}, L. and {Sadowski}, G. and {Sagrist{\`a} Sell{\'e}s}, T. and {Sahlmann}, J. and {Salgado}, J. and {Salguero}, E. and {Sarasso}, M. and {Savietto}, H. and {Schultheis}, M. and {Sciacca}, E. and {Segol}, M. and {Segovia}, J.~C. and {Segransan}, D. and {Shih}, I. -C. and {Smareglia}, R. and {Smart}, R.~L. and {Solano}, E. and {Solitro}, F. and {Sordo}, R. and {Soria Nieto}, S. and {Souchay}, J. and {Spagna}, A. and {Spoto}, F. and {Stampa}, U. and {Steele}, I.~A. and {Steidelm{\"u}ller}, H. and {Stephenson}, C.~A. and {Stoev}, H. and {Suess}, F.~F. and {S{\"u}veges}, M. and {Surdej}, J. and {Szegedi-Elek}, E. and {Tapiador}, D. and {Taris}, F. and {Tauran}, G. and {Taylor}, M.~B. and {Teixeira}, R. and {Terrett}, D. and {Tingley}, B. and {Trager}, S.~C. and {Turon}, C. and {Ulla}, A. and {Utrilla}, E. and {Valentini}, G. and {van Elteren}, A. and {Van Hemelryck}, E. and {van Leeuwen}, M. and {Varadi}, M. and {Vecchiato}, A. and {Veljanoski}, J. and {Via}, T. and {Vicente}, D. and {Vogt}, S. and {Voss}, H. and {Votruba}, V. and {Voutsinas}, S. and {Walmsley}, G. and {Weiler}, M. and {Weingrill}, K. and {Wevers}, T. and {Wyrzykowski}, {\L}. and {Yoldas}, A. and {{\v{Z}}erjal}, M. and {Zucker}, S. and {Zurbach}, C. and {Zwitter}, T. and {Alecu}, A. and {Allen}, M. and {Allende Prieto}, C. and {Amorim}, A. and {Anglada-Escud{\'e}}, G. and {Arsenijevic}, V. and {Azaz}, S. and {Balm}, P. and {Beck}, M. and {Bernstein}, H. -H. and {Bigot}, L. and {Bijaoui}, A. and {Blasco}, C. and {Bonfigli}, M. and {Bono}, G. and {Boudreault}, S. and {Bressan}, A. and {Brown}, S. and {Brunet}, P. -M. and {Bunclark}, P. and {Buonanno}, R. and {Butkevich}, A.~G. and {Carret}, C. and {Carrion}, C. and {Chemin}, L. and {Ch{\'e}reau}, F. and {Corcione}, L. and {Darmigny}, E. and {de Boer}, K.~S. and {de Teodoro}, P. and {de Zeeuw}, P.~T. and {Delle Luche}, C. and {Domingues}, C.~D. and {Dubath}, P. and {Fodor}, F. and {Fr{\'e}zouls}, B. and {Fries}, A. and {Fustes}, D. and {Fyfe}, D. and {Gallardo}, E. and {Gallegos}, J. and {Gardiol}, D. and {Gebran}, M. and {Gomboc}, A. and {G{\'o}mez}, A. and {Grux}, E. and {Gueguen}, A. and {Heyrovsky}, A. and {Hoar}, J. and {Iannicola}, G. and {Isasi Parache}, Y. and {Janotto}, A. -M. and {Joliet}, E. and {Jonckheere}, A. and {Keil}, R. and {Kim}, D. -W. and {Klagyivik}, P. and {Klar}, J. and {Knude}, J. and {Kochukhov}, O. and {Kolka}, I. and {Kos}, J. and {Kutka}, A. and {Lainey}, V. and {LeBouquin}, D. and {Liu}, C. and {Loreggia}, D. and {Makarov}, V.~V. and {Marseille}, M.~G. and {Martayan}, C. and {Martinez-Rubi}, O. and {Massart}, B. and {Meynadier}, F. and {Mignot}, S. and {Munari}, U. and {Nguyen}, A. -T. and {Nordlander}, T. and {O'Flaherty}, K.~S. and {Ocvirk}, P. and {Olias Sanz}, A. and {Ortiz}, P. and {Osorio}, J. and {Oszkiewicz}, D. and {Ouzounis}, A. and {Park}, P. and {Pasquato}, E. and {Peltzer}, C. and {Peralta}, J. and {P{\'e}turaud}, F. and {Pieniluoma}, T. and {Pigozzi}, E. and {Poels}, J. and {Prat}, G. and {Prod'homme}, T. and {Raison}, F. and {Rebordao}, J.~M. and {Risquez}, D. and {Rocca-Volmerange}, B. and {Rosen}, S. and {Ruiz-Fuertes}, M.~I. and {Russo}, F. and {Serraller Vizcaino}, I. and {Short}, A. and {Siebert}, A. and {Silva}, H. and {Sinachopoulos}, D. and {Slezak}, E. and {Soffel}, M. and {Sosnowska}, D. and {Strai{\v{z}}ys}, V. and {ter Linden}, M. and {Terrell}, D. and {Theil}, S. and {Tiede}, C. and {Troisi}, L. and {Tsalmantza}, P. and {Tur}, D. and {Vaccari}, M. and {Vachier}, F. and {Valles}, P. and {Van Hamme}, W. and {Veltz}, L. and {Virtanen}, J. and {Wallut}, J. -M. and {Wichmann}, R. and {Wilkinson}, M.~I. and {Ziaeepour}, H. and {Zschocke}, S.},
        title = "{Gaia Data Release 1. Testing parallaxes with local Cepheids and RR Lyrae stars}",
      journal = {\aap},
         year = 2017,
        month = sep,
       volume = {605},
          eid = {A79},
        pages = {A79},
          doi = {10.1051/0004-6361/201629925},
archivePrefix = {arXiv},
       eprint = {1705.00688},
 primaryClass = {astro-ph.SR},
       adsurl = {https://ui.adsabs.harvard.edu/abs/2017A&A...605A..79G}
}

@ARTICLE{deridder2023mspulsators,
       author = {{Gaia Collaboration} and {De Ridder}, J. and {Ripepi}, V. and {Aerts}, C. and {Palaversa}, L. and {Eyer}, L. and {Holl}, B. and {Audard}, M. and {Rimoldini}, L. and {Brown}, A.~G.~A. and {Vallenari}, A. and {Prusti}, T. and {de Bruijne}, J.~H.~J. and {Arenou}, F. and {Babusiaux}, C. and {Biermann}, M. and {Creevey}, O.~L. and {Ducourant}, C. and {Evans}, D.~W. and {Guerra}, R. and {Hutton}, A. and {Jordi}, C. and {Klioner}, S.~A. and {Lammers}, U.~L. and {Lindegren}, L. and {Luri}, X. and {Mignard}, F. and {Panem}, C. and {Pourbaix}, D. and {Randich}, S. and {Sartoretti}, P. and {Soubiran}, C. and {Tanga}, P. and {Walton}, N.~A. and {Bailer-Jones}, C.~A.~L. and {Bastian}, U. and {Drimmel}, R. and {Jansen}, F. and {Katz}, D. and {Lattanzi}, M.~G. and {van Leeuwen}, F. and {Bakker}, J. and {Cacciari}, C. and {Casta{\~n}eda}, J. and {De Angeli}, F. and {Fabricius}, C. and {Fouesneau}, M. and {Fr{\'e}mat}, Y. and {Galluccio}, L. and {Guerrier}, A. and {Heiter}, U. and {Masana}, E. and {Messineo}, R. and {Mowlavi}, N. and {Nicolas}, C. and {Nienartowicz}, K. and {Pailler}, F. and {Panuzzo}, P. and {Riclet}, F. and {Roux}, W. and {Seabroke}, G.~M. and {Sordo}, R. and {Th{\'e}venin}, F. and {Gracia-Abril}, G. and {Portell}, J. and {Teyssier}, D. and {Altmann}, M. and {Andrae}, R. and {Bellas-Velidis}, I. and {Benson}, K. and {Berthier}, J. and {Blomme}, R. and {Burgess}, P.~W. and {Busonero}, D. and {Busso}, G. and {C{\'a}novas}, H. and {Carry}, B. and {Cellino}, A. and {Cheek}, N. and {Clementini}, G. and {Damerdji}, Y. and {Davidson}, M. and {de Teodoro}, P. and {Nu{\~n}ez Campos}, M. and {Delchambre}, L. and {Dell'Oro}, A. and {Esquej}, P. and {Fern{\'a}ndez-Hern{\'a}ndez}, J. and {Fraile}, E. and {Garabato}, D. and {Garc{\'\i}a-Lario}, P. and {Gosset}, E. and {Haigron}, R. and {Halbwachs}, J. -L. and {Hambly}, N.~C. and {Harrison}, D.~L. and {Hern{\'a}ndez}, J. and {Hestroffer}, D. and {Hilger}, T. and {Hodgkin}, S.~T. and {Jan{\ss}en}, K. and {Jevardat de Fombelle}, G. and {Jordan}, S. and {Krone-Martins}, A. and {Lanzafame}, A.~C. and {L{\"o}ffler}, W. and {Marchal}, O. and {Marrese}, P.~M. and {Moitinho}, A. and {Muinonen}, K. and {Osborne}, P. and {Pancino}, E. and {Pauwels}, T. and {Recio-Blanco}, A. and {Reyl{\'e}}, C. and {Riello}, M. and {Roegiers}, T. and {Rybizki}, J. and {Sarro}, L.~M. and {Siopis}, C. and {Smith}, M. and {Sozzetti}, A. and {Utrilla}, E. and {van Leeuwen}, M. and {Abbas}, U. and {{\'A}brah{\'a}m}, P. and {Abreu Aramburu}, A. and {Aguado}, J.~J. and {Ajaj}, M. and {Aldea-Montero}, F. and {Altavilla}, G. and {{\'A}lvarez}, M.~A. and {Alves}, J. and {Anders}, F. and {Anderson}, R.~I. and {Anglada Varela}, E. and {Antoja}, T. and {Baines}, D. and {Baker}, S.~G. and {Balaguer-N{\'u}{\~n}ez}, L. and {Balbinot}, E. and {Balog}, Z. and {Barache}, C. and {Barbato}, D. and {Barros}, M. and {Barstow}, M.~A. and {Bartolom{\'e}}, S. and {Bassilana}, J. -L. and {Bauchet}, N. and {Becciani}, U. and {Bellazzini}, M. and {Berihuete}, A. and {Bernet}, M. and {Bertone}, S. and {Bianchi}, L. and {Binnenfeld}, A. and {Blanco-Cuaresma}, S. and {Boch}, T. and {Bombrun}, A. and {Bossini}, D. and {Bouquillon}, S. and {Bragaglia}, A. and {Bramante}, L. and {Breedt}, E. and {Bressan}, A. and {Brouillet}, N. and {Brugaletta}, E. and {Bucciarelli}, B. and {Burlacu}, A. and {Butkevich}, A.~G. and {Buzzi}, R. and {Caffau}, E. and {Cancelliere}, R. and {Cantat-Gaudin}, T. and {Carballo}, R. and {Carlucci}, T. and {Carnerero}, M.~I. and {Carrasco}, J.~M. and {Casamiquela}, L. and {Castellani}, M. and {Castro-Ginard}, A. and {Chaoul}, L. and {Charlot}, P. and {Chemin}, L. and {Chiaramida}, V. and {Chiavassa}, A. and {Chornay}, N. and {Comoretto}, G. and {Contursi}, G. and {Cooper}, W.~J. and {Cornez}, T. and {Cowell}, S. and {Crifo}, F. and {Cropper}, M. and {Crosta}, M. and {Crowley}, C. and {Dafonte}, C. and {Dapergolas}, A. and {David}, P. and {de Laverny}, P. and {De Luise}, F. and {De March}, R. and {de Souza}, R. and {de Torres}, A. and {del Peloso}, E.~F. and {del Pozo}, E. and {Delbo}, M. and {Delgado}, A. and {Delisle}, J. -B. and {Demouchy}, C. and {Dharmawardena}, T.~E. and {Diakite}, S. and {Diener}, C. and {Distefano}, E. and {Dolding}, C. and {Enke}, H. and {Fabre}, C. and {Fabrizio}, M. and {Faigler}, S. and {Fedorets}, G. and {Fernique}, P. and {Figueras}, F. and {Fournier}, Y. and {Fouron}, C. and {Fragkoudi}, F. and {Gai}, M. and {Garcia-Gutierrez}, A. and {Garcia-Reinaldos}, M. and {Garc{\'\i}a-Torres}, M. and {Garofalo}, A. and {Gavel}, A. and {Gavras}, P. and {Gerlach}, E. and {Geyer}, R. and {Giacobbe}, P. and {Gilmore}, G. and {Girona}, S. and {Giuffrida}, G. and {Gomel}, R. and {Gomez}, A. and {Gonz{\'a}lez-N{\'u}{\~n}ez}, J. and {Gonz{\'a}lez-Santamar{\'\i}a}, I. and {Gonz{\'a}lez-Vidal}, J.~J. and {Granvik}, M. and {Guillout}, P. and {Guiraud}, J. and {Guti{\'e}rrez-S{\'a}nchez}, R. and {Guy}, L.~P. and {Hatzidimitriou}, D. and {Hauser}, M. and {Haywood}, M. and {Helmer}, A. and {Helmi}, A. and {Sarmiento}, M.~H. and {Hidalgo}, S.~L. and {H{\l}adczuk}, N. and {Hobbs}, D. and {Holland}, G. and {Huckle}, H.~E. and {Jardine}, K. and {Jasniewicz}, G. and {Jean-Antoine Piccolo}, A. and {Jim{\'e}nez-Arranz}, {\'O}. and {Juaristi Campillo}, J. and {Julbe}, F. and {Karbevska}, L. and {Kervella}, P. and {Khanna}, S. and {Kordopatis}, G. and {Korn}, A.~J. and {K{\'o}sp{\'a}l}, {\'A}. and {Kostrzewa-Rutkowska}, Z. and {Kruszy{\'n}ska}, K. and {Kun}, M. and {Laizeau}, P. and {Lambert}, S. and {Lanza}, A.~F. and {Lasne}, Y. and {Le Campion}, J. -F. and {Lebreton}, Y. and {Lebzelter}, T. and {Leccia}, S. and {Leclerc}, N. and {Lecoeur-Taibi}, I. and {Liao}, S. and {Licata}, E.~L. and {Lindstr{\o}m}, H.~E.~P. and {Lister}, T.~A. and {Livanou}, E. and {Lobel}, A. and {Lorca}, A. and {Loup}, C. and {Madrero Pardo}, P. and {Magdaleno Romeo}, A. and {Managau}, S. and {Mann}, R.~G. and {Manteiga}, M. and {Marchant}, J.~M. and {Marconi}, M. and {Marcos}, J. and {Marcos Santos}, M.~M.~S. and {Mar{\'\i}n Pina}, D. and {Marinoni}, S. and {Marocco}, F. and {Marshall}, D.~J. and {Martin Polo}, L. and {Mart{\'\i}n-Fleitas}, J.~M. and {Marton}, G. and {Mary}, N. and {Masip}, A. and {Massari}, D. and {Mastrobuono-Battisti}, A. and {Mazeh}, T. and {McMillan}, P.~J. and {Messina}, S. and {Michalik}, D. and {Millar}, N.~R. and {Mints}, A. and {Molina}, D. and {Molinaro}, R. and {Moln{\'a}r}, L. and {Monari}, G. and {Mongui{\'o}}, M. and {Montegriffo}, P. and {Montero}, A. and {Mor}, R. and {Mora}, A. and {Morbidelli}, R. and {Morel}, T. and {Morris}, D. and {Muraveva}, T. and {Murphy}, C.~P. and {Musella}, I. and {Nagy}, Z. and {Noval}, L. and {Oca{\~n}a}, F. and {Ogden}, A. and {Ordenovic}, C. and {Osinde}, J.~O. and {Pagani}, C. and {Pagano}, I. and {Palicio}, P.~A. and {Pallas-Quintela}, L. and {Panahi}, A. and {Payne-Wardenaar}, S. and {Pe{\~n}alosa Esteller}, X. and {Penttil{\"a}}, A. and {Pichon}, B. and {Piersimoni}, A.~M. and {Pineau}, F. -X. and {Plachy}, E. and {Plum}, G. and {Poggio}, E. and {Pr{\v{s}}a}, A. and {Pulone}, L. and {Racero}, E. and {Ragaini}, S. and {Rainer}, M. and {Raiteri}, C.~M. and {Ramos}, P. and {Ramos-Lerate}, M. and {Re Fiorentin}, P. and {Regibo}, S. and {Richards}, P.~J. and {Rios Diaz}, C. and {Riva}, A. and {Rix}, H. -W. and {Rixon}, G. and {Robichon}, N. and {Robin}, A.~C. and {Robin}, C. and {Roelens}, M. and {Rogues}, H.~R.~O. and {Rohrbasser}, L. and {Romero-G{\'o}mez}, M. and {Rowell}, N. and {Royer}, F. and {Ruz Mieres}, D. and {Rybicki}, K.~A. and {Sadowski}, G. and {S{\'a}ez N{\'u}{\~n}ez}, A. and {Sagrist{\`a} Sell{\'e}s}, A. and {Sahlmann}, J. and {Salguero}, E. and {Samaras}, N. and {Sanchez Gimenez}, V. and {Sanna}, N. and {Santove{\~n}a}, R. and {Sarasso}, M. and {Schultheis}, M. and {Sciacca}, E. and {Segol}, M. and {Segovia}, J.~C. and {S{\'e}gransan}, D. and {Semeux}, D. and {Shahaf}, S. and {Siddiqui}, H.~I. and {Siebert}, A. and {Siltala}, L. and {Silvelo}, A. and {Slezak}, E. and {Slezak}, I. and {Smart}, R.~L. and {Snaith}, O.~N. and {Solano}, E. and {Solitro}, F. and {Souami}, D. and {Souchay}, J. and {Spagna}, A. and {Spina}, L. and {Spoto}, F. and {Steele}, I.~A. and {Steidelm{\"u}ller}, H. and {Stephenson}, C.~A. and {S{\"u}veges}, M. and {Surdej}, J. and {Szabados}, L. and {Szegedi-Elek}, E. and {Taris}, F. and {Taylor}, M.~B. and {Teixeira}, R. and {Tolomei}, L. and {Tonello}, N. and {Torra}, F. and {Torra}, J. and {Torralba Elipe}, G. and {Trabucchi}, M. and {Tsounis}, A.~T. and {Turon}, C. and {Ulla}, A. and {Unger}, N. and {Vaillant}, M.~V. and {vanDillen}, E. and {van Reeven}, W. and {Vanel}, O. and {Vecchiato}, A. and {Viala}, Y. and {Vicente}, D. and {Voutsinas}, S. and {Weiler}, M. and {Wevers}, T. and {Wyrzykowski}, {\L}. and {Yoldas}, A. and {Yvard}, P. and {Zhao}, H. and {Zorec}, J. and {Zucker}, S. and {Zwitter}, T.},
        title = "{Gaia Data Release 3. Pulsations in main sequence OBAF-type stars}",
      journal = {\aap},
         year = 2023,
        month = jun,
       volume = {674},
          eid = {A36},
        pages = {A36},
          doi = {10.1051/0004-6361/202243767},
archivePrefix = {arXiv},
       eprint = {2206.06075},
 primaryClass = {astro-ph.SR},
       adsurl = {https://ui.adsabs.harvard.edu/abs/2023A&A...674A..36G}
}

@INPROCEEDINGS{eyer2024,
       author = {{Eyer}, L.},
        title = "{The Variable Sources in the Gaia archive}",
    booktitle = {EES2023: Proceedings of the Evry Schatzman School},
         year = 2024,
       editor = {{Babusiaux}, C. and {Reyl{\'e}}, C.},
        month = aug,
        pages = {27},
       adsurl = {https://ui.adsabs.harvard.edu/abs/2024ees..conf...27E}
}

@ARTICLE{evans2018,
       author = {{Evans}, D.~W. and {Riello}, M. and {De Angeli}, F. and {Carrasco}, J.~M. and {Montegriffo}, P. and {Fabricius}, C. and {Jordi}, C. and {Palaversa}, L. and {Diener}, C. and {Busso}, G. and {Cacciari}, C. and {van Leeuwen}, F. and {Burgess}, P.~W. and {Davidson}, M. and {Harrison}, D.~L. and {Hodgkin}, S.~T. and {Pancino}, E. and {Richards}, P.~J. and {Altavilla}, G. and {Balaguer-N{\'u}{\~n}ez}, L. and {Barstow}, M.~A. and {Bellazzini}, M. and {Brown}, A.~G.~A. and {Castellani}, M. and {Cocozza}, G. and {De Luise}, F. and {Delgado}, A. and {Ducourant}, C. and {Galleti}, S. and {Gilmore}, G. and {Giuffrida}, G. and {Holl}, B. and {Kewley}, A. and {Koposov}, S.~E. and {Marinoni}, S. and {Marrese}, P.~M. and {Osborne}, P.~J. and {Piersimoni}, A. and {Portell}, J. and {Pulone}, L. and {Ragaini}, S. and {Sanna}, N. and {Terrett}, D. and {Walton}, N.~A. and {Wevers}, T. and {Wyrzykowski}, {\L}.},
        title = "{Gaia Data Release 2. Photometric content and validation}",
      journal = {\aap},
         year = 2018,
        month = aug,
       volume = {616},
          eid = {A4},
        pages = {A4},
          doi = {10.1051/0004-6361/201832756},
archivePrefix = {arXiv},
       eprint = {1804.09368},
 primaryClass = {astro-ph.IM},
       adsurl = {https://ui.adsabs.harvard.edu/abs/2018A&A...616A...4E}
}

@ARTICLE{sartoretti1999,
       author = {{Sartoretti}, P. and {Schneider}, J.},
        title = "{On the detection of satellites of extrasolar planets with the method of transits}",
      journal = {\aaps},
         year = 1999,
        month = feb,
       volume = {134},
        pages = {553-560},
          doi = {10.1051/aas:1999148},
       adsurl = {https://ui.adsabs.harvard.edu/abs/1999A&AS..134..553S}
}

@ARTICLE{blazko1907,
       author = {{Bla{\v{z}}ko}, S.},
        title = "{Mitteilung {\"u}ber ver{\"a}nderliche Sterne}",
      journal = {Astron. Nachr.},
         year = 1907,
        month = aug,
       volume = {175},
        pages = {325},
          doi = {10.1002/asna.19071752002},
       adsurl = {https://ui.adsabs.harvard.edu/abs/1907AN....175..325B}
}

@ARTICLE{jurcsik2009,
       author = {{Jurcsik}, J. and {S{\'o}dor}, {\'A}. and {Szeidl}, B. and {Hurta}, Zs. and {V{\'a}radi}, M. and {Posztob{\'a}nyi}, K. and {Vida}, K. and {Hajdu}, G. and {K{\H{o}}v{\'a}ri}, Zs. and {Nagy}, I. and {Moln{\'a}r}, L. and {Belucz}, B.},
        title = "{The Konkoly Blazhko Survey: is light-curve modulation a common property of RRab stars?}",
      journal = {\mnras},
         year = 2009,
        month = dec,
       volume = {400},
       number = {2},
        pages = {1006-1018},
          doi = {10.1111/j.1365-2966.2009.15515.x},
archivePrefix = {arXiv},
       eprint = {0908.1015},
 primaryClass = {astro-ph.SR},
       adsurl = {https://ui.adsabs.harvard.edu/abs/2009MNRAS.400.1006J}
}

@ARTICLE{buchler2011,
       author = {{Buchler}, J. Robert and {Koll{\'a}th}, Zolt{\'a}n},
        title = "{On the Blazhko Effect in RR Lyrae Stars}",
      journal = {\apj},
         year = 2011,
        month = apr,
       volume = {731},
       number = {1},
          eid = {24},
        pages = {24},
          doi = {10.1088/0004-637X/731/1/24},
archivePrefix = {arXiv},
       eprint = {1101.1502},
 primaryClass = {astro-ph.SR},
       adsurl = {https://ui.adsabs.harvard.edu/abs/2011ApJ...731...24B}
}

@ARTICLE{binnenfeld2022,
       author = {{Binnenfeld}, A. and {Shahaf}, S. and {Anderson}, R.~I. and {Zucker}, S.},
        title = "{New periodograms separating orbital radial velocities and spectral shape variation}",
      journal = {\aap},
         year = 2022,
        month = mar,
       volume = {659},
          eid = {A189},
        pages = {A189},
          doi = {10.1051/0004-6361/202141406},
archivePrefix = {arXiv},
       eprint = {2111.02383},
 primaryClass = {astro-ph.IM},
       adsurl = {https://ui.adsabs.harvard.edu/abs/2022A&A...659A.189B}
}

@ARTICLE{bowman2022,
       author = {{Bowman}, D.~M. and {Vandenbussche}, B. and {Sana}, H. and {Tkachenko}, A. and {Raskin}, G. and {Delabie}, T. and {Vandoren}, B. and {Royer}, P. and {Garcia}, S. and {Van Reeth}, T. and {CubeSpec Collaboration}},
        title = "{The CubeSpec space mission. I. Asteroseismology of massive stars from time-series optical spectroscopy: Science requirements and target list prioritisation}",
      journal = {\aap},
         year = 2022,
        month = feb,
       volume = {658},
          eid = {A96},
        pages = {A96},
          doi = {10.1051/0004-6361/202142375},
archivePrefix = {arXiv},
       eprint = {2111.09814},
 primaryClass = {astro-ph.SR},
       adsurl = {https://ui.adsabs.harvard.edu/abs/2022A&A...658A..96B}
}

@ARTICLE{mainieri2024,
       author = {{Mainieri}, Vincenzo and {Anderson}, Richard I. and {Brinchmann}, Jarle and {Cimatti}, Andrea and {Ellis}, Richard S. and {Hill}, Vanessa and {Kneib}, Jean-Paul and {McLeod}, Anna F. and {Opitom}, Cyrielle and {Roth}, Martin M. and {Sanchez-Saez}, Paula and {Smiljanic}, Rodolfo and {Tolstoy}, Eline and {Bacon}, Roland and {Randich}, Sofia and {Adamo}, Angela and {Annibali}, Francesca and {Arevalo}, Patricia and {Audard}, Marc and {Barsanti}, Stefania and {Battaglia}, Giuseppina and {Bayo Aran}, Amelia M. and {Belfiore}, Francesco and {Bellazzini}, Michele and {Bellini}, Emilio and {Beltran}, Maria Teresa and {Berni}, Leda and {Bianchi}, Simone and {Biazzo}, Katia and {Bisero}, Sofia and {Bisogni}, Susanna and {Bland-Hawthorn}, Joss and {Blondin}, Stephane and {Bodensteiner}, Julia and {Boffin}, Henri M.~J. and {Bonito}, Rosaria and {Bono}, Giuseppe and {Bouche}, Nicolas F. and {Bowman}, Dominic and {Braga}, Vittorio F. and {Bragaglia}, Angela and {Branchesi}, Marica and {Brucalassi}, Anna and {Bryant}, Julia J. and {Bryson}, Ian and {Busa}, Innocenza and {Camera}, Stefano and {Carbone}, Carmelita and {Casali}, Giada and {Casali}, Mark and {Casasola}, Viviana and {Castro}, Norberto and {Catelan}, Marcio and {Cavallo}, Lorenzo and {Chiappini}, Cristina and {Cioni}, Maria-Rosa and {Colless}, Matthew and {Colzi}, Laura and {Contarini}, Sofia and {Couch}, Warrick and {D'Ammando}, Filippo and {d'Assignies D.}, William and {D'Orazi}, Valentina and {da Silva}, Ronaldo and {Dainotti}, Maria Giovanna and {Damiani}, Francesco and {Danielski}, Camilla and {De Cia}, Annalisa and {de Jong}, Roelof S. and {Dhawan}, Suhail and {Dierickx}, Philippe and {Driver}, Simon P. and {Dupletsa}, Ulyana and {Escoffier}, Stephanie and {Escorza}, Ana and {Fabrizio}, Michele and {Fiorentino}, Giuliana and {Fontana}, Adriano and {Fontani}, Francesco and {Forero Sanchez}, Daniel and {Franois}, Patrick and {Galindo-Guil}, Francisco Jose and {Gallazzi}, Anna Rita and {Galli}, Daniele and {Garcia}, Miriam and {Garcia-Rojas}, Jorge and {Garilli}, Bianca and {Grand}, Robert and {Guarcello}, Mario Giuseppe and {Hazra}, Nandini and {Helmi}, Amina and {Herrero}, Artemio and {Iglesias}, Daniela and {Ilic}, Dragana and {Irsic}, Vid and {Ivanov}, Valentin D. and {Izzo}, Luca and {Jablonka}, Pascale and {Joachimi}, Benjamin and {Kakkad}, Darshan and {Kamann}, Sebastian and {Koposov}, Sergey and {Kordopatis}, Georges and {Kovacevic}, Andjelka B. and {Kraljic}, Katarina and {Kuncarayakti}, Hanindyo and {Kwon}, Yuna and {La Forgia}, Fiorangela and {Lahav}, Ofer and {Laigle}, Clotilde and {Lazzarin}, Monica and {Leaman}, Ryan and {Leclercq}, Floriane and {Lee}, Khee-Gan and {Lee}, David and {Lehnert}, Matt D. and {Lira}, Paulina and {Loffredo}, Eleonora and {Lucatello}, Sara and {Magrini}, Laura and {Maguire}, Kate and {Mahler}, Guillaume and {Zahra Majidi}, Fatemeh and {Malavasi}, Nicola and {Mannucci}, Filippo and {Marconi}, Marcella and {Martin}, Nicolas and {Marulli}, Federico and {Massari}, Davide and {Matsuno}, Tadafumi and {Mattheee}, Jorryt and {McGee}, Sean and {Merc}, Jaroslav and {Merle}, Thibault and {Miglio}, Andrea and {Migliorini}, Alessandra and {Minchev}, Ivan and {Minniti}, Dante and {Miret-Roig}, Nuria and {Monreal Ibero}, Ana and {Montano}, Federico and {Montet}, Ben T. and {Moresco}, Michele and {Moretti}, Chiara and {Moscardini}, Lauro and {Moya}, Andres and {Mueller}, Oliver and {Nanayakkara}, Themiya and {Nicholl}, Matt and {Nordlander}, Thomas and {Onori}, Francesca and {Padovani}, Marco and {Pala}, Anna Francesca and {Panda}, Swayamtrupta and {Pandey-Pommier}, Mamta and {Pasquini}, Luca and {Pawlak}, Michal and {Pessi}, Priscila J. and {Pisani}, Alice and {Popovic}, Lukav C. and {Prisinzano}, Loredana and {Raddi}, Roberto and {Rainer}, Monica and {Rebassa-Mansergas}, Alberto and {Richard}, Johan and {Rigault}, Mickael and {Rocher}, Antoine and {Romano}, Donatella and {Rosati}, Piero and {Sacco}, Germano and {Sanchez-Janssen}, Ruben and {Sander}, Andreas A.~C. and {Sanders}, Jason L. and {Sargent}, Mark and {Sarpa}, Elena and {Schimd}, Carlo and {Schipani}, Pietro and {Sefusatti}, Emiliano and {Smith}, Graham P. and {Spina}, Lorenzo and {Steinmetz}, Matthias and {Tacchella}, Sandro and {Tautvaisiene}, Grazina and {Theissen}, Christopher and {Thomas}, Guillaume and {Ting}, Yuan-Sen and {Travouillon}, Tony and {Tresse}, Laurence and {Trivedi}, Oem and {Tsantaki}, Maria and {Tsedrik}, Maria and {Urrutia}, Tanya and {Valenti}, Elena and {Van der Swaelmen}, Mathieu and {Van Eck}, Sophie and {Verdiani}, Francesco and {Verdier}, Aurelien and {Vergani}, Susanna Diana and {Verhamme}, Anne and {Vernet}, Joel and {Verza}, Giovanni and {Viel}, Matteo and {Vielzeuf}, Pauline and {Vietri}, Giustina and {Vink}, Jorick S. and {Viscasillas Vazquez}, Carlos and {Wang}, Hai-Feng and {Weilbacher}, Peter M. and {Wendt}, Martin and {Wright}, Nicholas and {Ye}, Quanzhi and {Yeche}, Christophe and {Yu}, Jiaxi and {Zafar}, Tayyaba and {Zibetti}, Stefano and {Ziegler}, Bodo and {Zinchenko}, Igor},
        title = "{The Wide-field Spectroscopic Telescope (WST) Science White Paper}",
      journal = {arXiv e-prints},
         year = 2024,
        month = mar,
          eid = {arXiv:2403.05398},
        pages = {arXiv:2403.05398},
          doi = {10.48550/arXiv.2403.05398},
archivePrefix = {arXiv},
       eprint = {2403.05398},
 primaryClass = {astro-ph.IM},
       adsurl = {https://ui.adsabs.harvard.edu/abs/2024arXiv240305398M}
}

@ARTICLE{graham2015,
       author = {{Graham}, Matthew J. and {Djorgovski}, S.~G. and {Stern}, Daniel and {Glikman}, Eilat and {Drake}, Andrew J. and {Mahabal}, Ashish A. and {Donalek}, Ciro and {Larson}, Steve and {Christensen}, Eric},
        title = "{A possible close supermassive black-hole binary in a quasar with optical periodicity}",
      journal = {\nat},
         year = 2015,
        month = feb,
       volume = {518},
       number = {7537},
        pages = {74-76},
          doi = {10.1038/nature14143},
archivePrefix = {arXiv},
       eprint = {1501.01375},
 primaryClass = {astro-ph.GA},
       adsurl = {https://ui.adsabs.harvard.edu/abs/2015Natur.518...74G}
}

@ARTICLE{Kelly2009,
       author = {{Kelly}, Brandon C. and {Bechtold}, Jill and {Siemiginowska}, Aneta},
        title = "{Are the Variations in Quasar Optical Flux Driven by Thermal Fluctuations?}",
      journal = {\apj},
         year = 2009,
        month = jun,
       volume = {698},
       number = {1},
        pages = {895-910},
          doi = {10.1088/0004-637X/698/1/895},
archivePrefix = {arXiv},
       eprint = {0903.5315},
 primaryClass = {astro-ph.CO},
       adsurl = {https://ui.adsabs.harvard.edu/abs/2009ApJ...698..895K}
}

@ARTICLE{MacLeod2010,
       author = {{MacLeod}, C.~L. and {Ivezi{\'c}}, {\v{Z}}. and {Kochanek}, C.~S. and {Koz{\l}owski}, S. and {Kelly}, B. and {Bullock}, E. and {Kimball}, A. and {Sesar}, B. and {Westman}, D. and {Brooks}, K. and {Gibson}, R. and {Becker}, A.~C. and {de Vries}, W.~H.},
        title = "{Modeling the Time Variability of SDSS Stripe 82 Quasars as a Damped Random Walk}",
      journal = {\apj},
         year = 2010,
        month = oct,
       volume = {721},
       number = {2},
        pages = {1014-1033},
          doi = {10.1088/0004-637X/721/2/1014},
archivePrefix = {arXiv},
       eprint = {1004.0276},
 primaryClass = {astro-ph.CO},
       adsurl = {https://ui.adsabs.harvard.edu/abs/2010ApJ...721.1014M}
}

@BOOK{bowman2017,
       author = {{Bowman}, Dominic M.},
        title = "{Amplitude Modulation of Pulsation Modes in Delta Scuti Stars}",
    publisher = {Springer},
      address = {Cham},
         year = 2017,
          doi = {10.1007/978-3-319-66649-5},
       adsurl = {https://ui.adsabs.harvard.edu/abs/2017ampm.book.....B}
}

@ARTICLE{Anderson2016,
       author = {{Anderson}, Richard I.},
        title = "{Discovery of Cycle-to-cycle Modulated Spectral Line Variability and Velocity Gradients in Long-period Cepheids}",
      journal = {\mnras},
         year = 2016,
        month = dec,
       volume = {463},
       number = {2},
        pages = {1707-1723},
          doi = {10.1093/mnras/stw2093},
archivePrefix = {arXiv},
       eprint = {1608.05403},
 primaryClass = {astro-ph.SR},
       adsurl = {https://ui.adsabs.harvard.edu/abs/2016MNRAS.463.1707A}
}

@ARTICLE{Pietrukowicz2001,
       author = {{Pietrukowicz}, Pawel},
        title = "{Period Changes of the LMC Cepheids Determined from the Harvard, OGLE and ASAS Data}",
      journal = {\actaa},
         year = 2001,
        month = sep,
       volume = {51},
        pages = {247-257},
          doi = {10.48550/arXiv.astro-ph/0108407},
archivePrefix = {arXiv},
       eprint = {astro-ph/0108407},
 primaryClass = {astro-ph},
       adsurl = {https://ui.adsabs.harvard.edu/abs/2001AcA....51..247P}
}

@ARTICLE{Rodrguez-Segovia2022,
       author = {{Rodr{\'\i}guez-Segovia}, N. and {Hajdu}, G. and {Catelan}, M. and {Espinoza-Arancibia}, F. and {Boggiano}, G. and {Cenzano}, C. and {Garc{\'e}s}, E.~H. and {Joachimi}, K. and {Mu{\~n}oz-L{\'o}pez}, C. and {Ordenes-Huanca}, C. and {Orquera-Rojas}, C. and {Torres}, P. and {Valenzuela-Navarro}, {\'A}.},
        title = "{Period-change rates in Large Magellanic Cloud Cepheids revisited}",
      journal = {\mnras},
         year = 2022,
        month = jan,
       volume = {509},
       number = {2},
        pages = {2885-2895},
          doi = {10.1093/mnras/stab3246},
archivePrefix = {arXiv},
       eprint = {2111.03503},
 primaryClass = {astro-ph.SR},
       adsurl = {https://ui.adsabs.harvard.edu/abs/2022MNRAS.509.2885R}
}

@ARTICLE{lorimer2008,
       author = {{Lorimer}, Duncan R.},
        title = "{Binary and Millisecond Pulsars}",
      journal = {Living Rev. Relativ.},
         year = 2008,
        month = nov,
       volume = {11},
          eid = {8},
        pages = {8},
          doi = {10.12942/lrr-2008-8},
archivePrefix = {arXiv},
       eprint = {0811.0762},
 primaryClass = {astro-ph},
       adsurl = {https://ui.adsabs.harvard.edu/abs/2008LRR....11....8L}
}

@ARTICLE{stigler1981,
       author = {{Stigler}, Stephen},
        title = "{Gauss and the invention of least squares}",
      journal = {Ann. Statist.},
         year = 1981,
       volume = {9},
       number = {3},
        pages = {465},
        doi= {10.1214/aos/1176345451}
}

@ARTICLE{muthukrishna2019rapid,
       author = {{Muthukrishna}, Daniel and {Narayan}, Gautham and {Mandel}, Kaisey S. and {Biswas}, Rahul and {Hlo{\v{z}}ek}, Ren{\'e}e},
        title = "{RAPID: Early Classification of Explosive Transients Using Deep Learning}",
      journal = {PASP},
         year = 2019,
        month = nov,
       volume = {131},
       number = {1005},
        pages = {118002},
          doi = {10.1088/1538-3873/ab1609},
archivePrefix = {arXiv},
       eprint = {1904.00014},
 primaryClass = {astro-ph.IM},
       adsurl = {https://ui.adsabs.harvard.edu/abs/2019PASP..131k8002M}
}

@ARTICLE{dieleman2015galaxymorphology,
       author = {{Dieleman}, Sander and {Willett}, Kyle W. and {Dambre}, Joni},
        title = "{Rotation-invariant convolutional neural networks for galaxy morphology prediction}",
      journal = {MNRAS},
         year = 2015,
        month = jun,
       volume = {450},
       number = {2},
        pages = {1441-1459},
          doi = {10.1093/mnras/stv632},
archivePrefix = {arXiv},
       eprint = {1503.07077},
 primaryClass = {astro-ph.IM},
       adsurl = {https://ui.adsabs.harvard.edu/abs/2015MNRAS.450.1441D}
}

@ARTICLE{huertas-company2022galaxysurveysdeeplearning,
       author = {{Huertas-Company}, M. and {Lanusse}, F.},
        title = "{The Dawes Review 10: The impact of deep learning for the analysis of galaxy surveys}",
      journal = {\pasa},
         year = 2023,
        month = jan,
       volume = {40},
          eid = {e001},
        pages = {e001},
          doi = {10.1017/pasa.2022.55},
archivePrefix = {arXiv},
       eprint = {2210.01813},
 primaryClass = {astro-ph.IM},
       adsurl = {https://ui.adsabs.harvard.edu/abs/2023PASA...40....1H}
}

@ARTICLE{huertas-company2015galaxymorphologies,
       author = {{Huertas-Company}, M. and {Gravet}, R. and {Cabrera-Vives}, G. and {P{\'e}rez-Gonz{\'a}lez}, P.~G. and {Kartaltepe}, J.~S. and {Barro}, G. and {Bernardi}, M. and {Mei}, S. and {Shankar}, F. and {Dimauro}, P. and {Bell}, E.~F. and {Kocevski}, D. and {Koo}, D.~C. and {Faber}, S.~M. and {Mcintosh}, D.~H.},
        title = "{A Catalog of Visual-like Morphologies in the 5 CANDELS Fields Using Deep Learning}",
      journal = {ApJS},
         year = 2015,
        month = nov,
       volume = {221},
       number = {1},
          eid = {8},
        pages = {8},
          doi = {10.1088/0067-0049/221/1/8},
archivePrefix = {arXiv},
       eprint = {1509.05429},
 primaryClass = {astro-ph.GA},
       adsurl = {https://ui.adsabs.harvard.edu/abs/2015ApJS..221....8H}
}

@ARTICLE{kim2021deeptransferlearning,
       author = {{Kim}, Dae-Won and {Yeo}, Doyeob and {Bailer-Jones}, Coryn A.~L. and {Lee}, Giyoung},
        title = "{Deep transfer learning for the classification of variable sources}",
      journal = {\aap},
         year = 2021,
        month = sep,
       volume = {653},
          eid = {A22},
        pages = {A22},
          doi = {10.1051/0004-6361/202140369},
archivePrefix = {arXiv},
       eprint = {2106.00187},
 primaryClass = {astro-ph.IM},
       adsurl = {https://ui.adsabs.harvard.edu/abs/2021A&A...653A..22K}
}

@ARTICLE{richards2012activelearning,
       author = {{Richards}, Joseph W. and {Starr}, Dan L. and {Brink}, Henrik and {Miller}, Adam A. and {Bloom}, Joshua S. and {Butler}, Nathaniel R. and {James}, J. Berian and {Long}, James P. and {Rice}, John},
        title = "{Active Learning to Overcome Sample Selection Bias: Application to Photometric Variable Star Classification}",
      journal = {ApJ},
         year = 2012,
        month = jan,
       volume = {744},
       number = {2},
          eid = {192},
        pages = {192},
          doi = {10.1088/0004-637X/744/2/192},
archivePrefix = {arXiv},
       eprint = {1106.2832},
 primaryClass = {astro-ph.IM},
       adsurl = {https://ui.adsabs.harvard.edu/abs/2012ApJ...744..192R}
}

@ARTICLE{boone2019avocadoSNe,
       author = {{Boone}, Kyle},
        title = "{Avocado: Photometric Classification of Astronomical Transients with Gaussian Process Augmentation}",
      journal = {\aj},
         year = 2019,
        month = dec,
       volume = {158},
       number = {6},
          eid = {257},
        pages = {257},
          doi = {10.3847/1538-3881/ab5182},
archivePrefix = {arXiv},
       eprint = {1907.04690},
 primaryClass = {astro-ph.IM},
       adsurl = {https://ui.adsabs.harvard.edu/abs/2019AJ....158..257B}
}

@ARTICLE{dubath2011hipparcosperiodicvariables,
       author = {{Dubath}, P. and {Rimoldini}, L. and {S{\"u}veges}, M. and {Blomme}, J. and {L{\'o}pez}, M. and {Sarro}, L.~M. and {De Ridder}, J. and {Cuypers}, J. and {Guy}, L. and {Lecoeur}, I. and {Nienartowicz}, K. and {Jan}, A. and {Beck}, M. and {Mowlavi}, N. and {De Cat}, P. and {Lebzelter}, T. and {Eyer}, L.},
        title = "{Random forest automated supervised classification of Hipparcos periodic variable stars}",
      journal = {MNRAS},
         year = 2011,
        month = jul,
       volume = {414},
       number = {3},
        pages = {2602-2617},
          doi = {10.1111/j.1365-2966.2011.18575.x},
archivePrefix = {arXiv},
       eprint = {1101.2406},
 primaryClass = {astro-ph.SR},
       adsurl = {https://ui.adsabs.harvard.edu/abs/2011MNRAS.414.2602D}
}

@ARTICLE{rimoldini2012hipparcosunsolved,
       author = {{Rimoldini}, L. and {Dubath}, P. and {S{\"u}veges}, M. and {L{\'o}pez}, M. and {Sarro}, L.~M. and {Blomme}, J. and {De Ridder}, J. and {Cuypers}, J. and {Guy}, L. and {Mowlavi}, N. and {Lecoeur-Ta{\"\i}bi}, I. and {Beck}, M. and {Jan}, A. and {Nienartowicz}, K. and {Ord{\'o}{\~n}ez-Blanco}, D. and {Lebzelter}, T. and {Eyer}, L.},
        title = "{Automated classification of Hipparcos unsolved variables}",
      journal = {MNRAS},
         year = 2012,
        month = dec,
       volume = {427},
       number = {4},
        pages = {2917-2937},
          doi = {10.1111/j.1365-2966.2012.21752.x},
archivePrefix = {arXiv},
       eprint = {1301.1545},
 primaryClass = {astro-ph.SR},
       adsurl = {https://ui.adsabs.harvard.edu/abs/2012MNRAS.427.2917R}
}

@ARTICLE{richards2011variablestarsrf,
       author = {{Richards}, Joseph W. and {Starr}, Dan L. and {Butler}, Nathaniel R. and {Bloom}, Joshua S. and {Brewer}, John M. and {Crellin-Quick}, Arien and {Higgins}, Justin and {Kennedy}, Rachel and {Rischard}, Maxime},
        title = "{On Machine-learned Classification of Variable Stars with Sparse and Noisy Time-series Data}",
      journal = {ApJ},
         year = 2011,
        month = may,
       volume = {733},
       number = {1},
          eid = {10},
        pages = {10},
          doi = {10.1088/0004-637X/733/1/10},
archivePrefix = {arXiv},
       eprint = {1101.1959},
 primaryClass = {astro-ph.IM},
       adsurl = {https://ui.adsabs.harvard.edu/abs/2011ApJ...733...10R}
}

@ARTICLE{long2012transferlearning,
       author = {{Long}, James P. and {El Karoui}, Noureddine and {Rice}, John A. and {Richards}, Joseph W. and {Bloom}, Joshua S.},
        title = "{Optimizing Automated Classification of Variable Stars in New Synoptic Surveys}",
      journal = {PASP},
         year = 2012,
        month = mar,
       volume = {124},
       number = {913},
        pages = {280},
          doi = {10.1086/664960},
archivePrefix = {arXiv},
       eprint = {1201.4863},
 primaryClass = {astro-ph.IM},
       adsurl = {https://ui.adsabs.harvard.edu/abs/2012PASP..124..280L}
}

@ARTICLE{mondrik2015multiband,
       author = {{Mondrik}, N. and {Long}, J.~P. and {Marshall}, J.~L.},
        title = "{A Multiband Generalization of the Multiharmonic Analysis of Variance Period Estimation Algorithm and the Effect of Inter-band Observing Cadence on Period Recovery Rate}",
      journal = {\apjl},
         year = 2015,
        month = oct,
       volume = {811},
       number = {2},
          eid = {L34},
        pages = {L34},
          doi = {10.1088/2041-8205/811/2/L34},
archivePrefix = {arXiv},
       eprint = {1508.04772},
 primaryClass = {astro-ph.SR},
       adsurl = {https://ui.adsabs.harvard.edu/abs/2015ApJ...811L..34M}
}

@ARTICLE{vanderplasivezic2015multibandperiodogram,
       author = {{VanderPlas}, Jacob T. and {Ivezi{\'c}}, {\v{Z}}eljko},
        title = "{Periodograms for Multiband Astronomical Time Series}",
      journal = {APJ},
         year = 2015,
        month = oct,
       volume = {812},
       number = {1},
          eid = {18},
        pages = {18},
          doi = {10.1088/0004-637X/812/1/18},
archivePrefix = {arXiv},
       eprint = {1502.01344},
 primaryClass = {astro-ph.IM},
       adsurl = {https://ui.adsabs.harvard.edu/abs/2015ApJ...812...18V}
}

@ARTICLE{sahavivas2017hybridperiodanalysis,
       author = {{Saha}, Abhijit and {Vivas}, A. Katherina},
        title = "{A Hybrid Algorithm for Period Analysis from Multiband Data with Sparse and Irregular Sampling for Arbitrary Light-curve Shapes}",
      journal = {\aj},
         year = 2017,
        month = dec,
       volume = {154},
       number = {6},
          eid = {231},
        pages = {231},
          doi = {10.3847/1538-3881/aa8fd3},
archivePrefix = {arXiv},
       eprint = {1709.10156},
 primaryClass = {astro-ph.IM},
       adsurl = {https://ui.adsabs.harvard.edu/abs/2017AJ....154..231S}
}

@ARTICLE{suveges2012multibandpca,
       author = {{S{\"u}veges}, M. and {Sesar}, B. and {V{\'a}radi}, M. and {Mowlavi}, N. and {Becker}, A.~C. and {Ivezi{\'c}}, {\v{Z}}. and {Beck}, M. and {Nienartowicz}, K. and {Rimoldini}, L. and {Dubath}, P. and {Bartholdi}, P. and {Eyer}, L.},
        title = "{Search for high-amplitude {\ensuremath{\delta}} Scuti and RR Lyrae stars in Sloan Digital Sky Survey Stripe 82 using principal component analysis}",
      journal = {\mnras},
         year = 2012,
        month = aug,
       volume = {424},
       number = {4},
        pages = {2528-2550},
          doi = {10.1111/j.1365-2966.2012.21229.x},
archivePrefix = {arXiv},
       eprint = {1203.6196},
 primaryClass = {astro-ph.IM},
       adsurl = {https://ui.adsabs.harvard.edu/abs/2012MNRAS.424.2528S}
}

@ARTICLE{clarke2002stringropelen,
       author = {{Clarke}, D.},
        title = "{String/Rope length methods using the Lafler-Kinman statistic}",
      journal = {\aap},
         year = 2002,
        month = may,
       volume = {386},
        pages = {763-774},
          doi = {10.1051/0004-6361:20020258},
       adsurl = {https://ui.adsabs.harvard.edu/abs/2002A&A...386..763C}
}

@ARTICLE{distefano2023gaiadr3rotmod,
       author = {{Distefano}, E. and {Lanzafame}, A.~C. and {Brugaletta}, E. and {Holl}, B. and {Lanza}, A.~F. and {Messina}, S. and {Pagano}, I. and {Audard}, M. and {Jevardat de Fombelle}, G. and {Lecoeur-Taibi}, I. and {Mowlavi}, N. and {Nienartowicz}, K. and {Rimoldini}, L. and {Evans}, D.~W. and {Riello}, M. and {Garc{\'\i}a-Lario}, P. and {Gavras}, P. and {Eyer}, L.},
        title = "{Gaia Data Release 3. Rotational modulation and patterns of colour variation in solar-like variables}",
      journal = {\aap},
         year = 2023,
        month = jun,
       volume = {674},
          eid = {A20},
        pages = {A20},
          doi = {10.1051/0004-6361/202244178},
archivePrefix = {arXiv},
       eprint = {2206.05500},
 primaryClass = {astro-ph.SR},
       adsurl = {https://ui.adsabs.harvard.edu/abs/2023A&A...674A..20D}
}

@ARTICLE{vanderplas2018understandinglombscargle,
       author = {{VanderPlas}, Jacob T.},
        title = "{Understanding the Lomb-Scargle Periodogram}",
      journal = {\apjs},
         year = 2018,
        month = may,
       volume = {236},
       number = {1},
          eid = {16},
        pages = {16},
          doi = {10.3847/1538-4365/aab766},
archivePrefix = {arXiv},
       eprint = {1703.09824},
 primaryClass = {astro-ph.IM},
       adsurl = {https://ui.adsabs.harvard.edu/abs/2018ApJS..236...16V}
}

@ARTICLE{schwarzenberg1999periodsearch,
       author = {{Schwarzenberg-Czerny}, A.},
        title = "{Optimum Period Search: Quantitative Analysis}",
      journal = {\apj},
         year = 1999,
        month = may,
       volume = {516},
       number = {1},
        pages = {315-323},
          doi = {10.1086/307081},
       adsurl = {https://ui.adsabs.harvard.edu/abs/1999ApJ...516..315S}
}

@ARTICLE{cincotta1995entropymin,
       author = {{Cincotta}, Pablo M. and {Mendez}, Mariano and {Nunez}, Josue A.},
        title = "{Astronomical Time Series Analysis. I. A Search for Periodicity Using Information Entropy}",
      journal = {\apj},
         year = 1995,
        month = aug,
       volume = {449},
        pages = {231},
          doi = {10.1086/176050},
       adsurl = {https://ui.adsabs.harvard.edu/abs/1995ApJ...449..231C}
}

@ARTICLE{graham2013conditionalentropy,
       author = {{Graham}, Matthew J. and {Drake}, Andrew J. and {Djorgovski}, S.~G. and {Mahabal}, Ashish A. and {Donalek}, Ciro},
        title = "{Using conditional entropy to identify periodicity}",
      journal = {\mnras},
         year = 2013,
        month = sep,
       volume = {434},
       number = {3},
        pages = {2629-2635},
          doi = {10.1093/mnras/stt1206},
archivePrefix = {arXiv},
       eprint = {1306.6664},
 primaryClass = {astro-ph.IM},
       adsurl = {https://ui.adsabs.harvard.edu/abs/2013MNRAS.434.2629G}
}

@ARTICLE{dawsonfabrycky2010dealiased,
       author = {{Dawson}, Rebekah I. and {Fabrycky}, Daniel C.},
        title = "{Radial Velocity Planets De-aliased: A New, Short Period for Super-Earth 55 Cnc e}",
      journal = {\apj},
         year = 2010,
        month = oct,
       volume = {722},
       number = {1},
        pages = {937-953},
          doi = {10.1088/0004-637X/722/1/937},
archivePrefix = {arXiv},
       eprint = {1005.4050},
 primaryClass = {astro-ph.EP},
       adsurl = {https://ui.adsabs.harvard.edu/abs/2010ApJ...722..937D}
}

@ARTICLE{graham2013periodfindingcomparison,
       author = {{Graham}, Matthew J. and {Drake}, Andrew J. and {Djorgovski}, S.~G. and {Mahabal}, Ashish A. and {Donalek}, Ciro and {Duan}, Victor and {Maker}, Allison},
        title = "{A comparison of period finding algorithms}",
      journal = {\mnras},
         year = 2013,
        month = oct,
       volume = {434},
       number = {4},
        pages = {3423-3444},
          doi = {10.1093/mnras/stt1264},
archivePrefix = {arXiv},
       eprint = {1307.2209},
 primaryClass = {astro-ph.IM},
       adsurl = {https://ui.adsabs.harvard.edu/abs/2013MNRAS.434.3423G}
}

@ARTICLE{eyer2005perioddetectiongaia,
       author = {{Eyer}, L. and {Mignard}, F.},
        title = "{Rate of correct detection of periodic signal with the Gaia satellite}",
      journal = {\mnras},
         year = 2005,
        month = aug,
       volume = {361},
       number = {4},
        pages = {1136-1144},
          doi = {10.1111/j.1365-2966.2005.09266.x},
       adsurl = {https://ui.adsabs.harvard.edu/abs/2005MNRAS.361.1136E}
}

@ARTICLE{distefano2012rotperiods,
       author = {{Distefano}, E. and {Lanzafame}, A.~C. and {Lanza}, A.~F. and {Messina}, S. and {Korn}, A.~J. and {Eriksson}, K. and {Cuypers}, J.},
        title = "{Determination of rotation periods in solar-like stars with irregular sampling: the Gaia case}",
      journal = {\mnras},
         year = 2012,
        month = apr,
       volume = {421},
       number = {4},
        pages = {2774-2785},
          doi = {10.1111/j.1365-2966.2012.20441.x},
archivePrefix = {arXiv},
       eprint = {1202.0759},
 primaryClass = {astro-ph.SR},
       adsurl = {https://ui.adsabs.harvard.edu/abs/2012MNRAS.421.2774D}
}

@ARTICLE{sesar2007variableskysdss,
       author = {{Sesar}, Branimir and {Ivezi{\'c}}, {\v{Z}}eljko and {Lupton}, Robert H. and {Juri{\'c}}, Mario and {Gunn}, James E. and {Knapp}, Gillian R. and {DeLee}, Nathan and {Smith}, J. Allyn and {Miknaitis}, Gajus and {Lin}, Huan and {Tucker}, Douglas and {Doi}, Mamoru and {Tanaka}, Masayuki and {Fukugita}, Masataka and {Holtzman}, Jon and {Kent}, Steve and {Yanny}, Brian and {Schlegel}, David and {Finkbeiner}, Douglas and {Padmanabhan}, Nikhil and {Rockosi}, Constance M. and {Bond}, Nicholas and {Lee}, Brian and {Stoughton}, Chris and {Jester}, Sebastian and {Harris}, Hugh and {Harding}, Paul and {Brinkmann}, Jon and {Schneider}, Donald P. and {York}, Donald and {Richmond}, Michael W. and {Vanden Berk}, Daniel},
        title = "{Exploring the Variable Sky with the Sloan Digital Sky Survey}",
      journal = {\aj},
         year = 2007,
        month = dec,
       volume = {134},
       number = {6},
        pages = {2236-2251},
          doi = {10.1086/521819},
archivePrefix = {arXiv},
       eprint = {0704.0655},
 primaryClass = {astro-ph},
       adsurl = {https://ui.adsabs.harvard.edu/abs/2007AJ....134.2236S}
}

@ARTICLE{martinez2021anomalydetectiondmdt,
       author = {{Mart{\'\i}nez-Galarza}, J. Rafael and {Bianco}, Federica B. and {Crake}, Dennis and {Tirumala}, Kushal and {Mahabal}, Ashish A. and {Graham}, Matthew J. and {Giles}, Daniel},
        title = "{A method for finding anomalous astronomical light curves and their analogues}",
      journal = {\mnras},
         year = 2021,
        month = dec,
       volume = {508},
       number = {4},
        pages = {5734-5756},
          doi = {10.1093/mnras/stab2588},
archivePrefix = {arXiv},
       eprint = {2009.06760},
 primaryClass = {astro-ph.SR},
       adsurl = {https://ui.adsabs.harvard.edu/abs/2021MNRAS.508.5734M}
}

@ARTICLE{kruszewski2003refractioncorrection,
       author = {{Kruszewski}, A. and {Semeniuk}, I.},
        title = "{A Simple Method of Correcting Magnitudes for the Errors Introduced by Atmospheric Refraction}",
      journal = {\actaa},
         year = 2003,
        month = sep,
       volume = {53},
        pages = {241-248},
          doi = {10.48550/arXiv.astro-ph/0311588},
archivePrefix = {arXiv},
       eprint = {astro-ph/0311588},
 primaryClass = {astro-ph},
       adsurl = {https://ui.adsabs.harvard.edu/abs/2003AcA....53..241K}
}

@ARTICLE{tamuz2005sysrem,
       author = {{Tamuz}, O. and {Mazeh}, T. and {Zucker}, S.},
        title = "{Correcting systematic effects in a large set of photometric light curves}",
      journal = {\mnras},
         year = 2005,
        month = feb,
       volume = {356},
       number = {4},
        pages = {1466-1470},
          doi = {10.1111/j.1365-2966.2004.08585.x},
archivePrefix = {arXiv},
       eprint = {astro-ph/0502056},
 primaryClass = {astro-ph},
       adsurl = {https://ui.adsabs.harvard.edu/abs/2005MNRAS.356.1466T}
}

@ARTICLE{mazeh2009corotsystematics,
       author = {{Mazeh}, T. and {Guterman}, P. and {Aigrain}, S. and {Zucker}, S. and {Grinberg}, N. and {Alapini}, A. and {Alonso}, R. and {Auvergne}, M. and {Barbieri}, M. and {Barge}, P. and {Bord{\'e}}, P. and {Bouchy}, F. and {Deeg}, H. and {de La Reza}, R. and {Deleuil}, M. and {Dvorak}, R. and {Erikson}, A. and {Fridlund}, M. and {Gondoin}, P. and {Jorda}, L. and {Lammer}, H. and {L{\'e}ger}, A. and {Llebaria}, A. and {Magain}, P. and {Moutou}, C. and {Ollivier}, M. and {P{\"a}tzold}, M. and {Pont}, F. and {Queloz}, D. and {Rauer}, H. and {Rouan}, D. and {Sabo}, R. and {Schneider}, J. and {Wuchterl}, G.},
        title = "{Removing systematics from the CoRoT light curves. I. Magnitude-dependent zero point}",
      journal = {\aap},
         year = 2009,
        month = oct,
       volume = {506},
       number = {1},
        pages = {431-434},
          doi = {10.1051/0004-6361/200912037},
archivePrefix = {arXiv},
       eprint = {0907.2237},
 primaryClass = {astro-ph.EP},
       adsurl = {https://ui.adsabs.harvard.edu/abs/2009A&A...506..431M}
}

@ARTICLE{aigrain2008corotwhitelight,
       author = {{Aigrain}, S. and {Collier Cameron}, A. and {Ollivier}, M. and {Pont}, F. and {Jorda}, L. and {Almenara}, J.~M. and {Alonso}, R. and {Barge}, P. and {Bord{\'e}}, P. and {Bouchy}, F. and {Deeg}, H. and {de La Reza}, R. and {Deleuil}, M. and {Dvorak}, R. and {Erikson}, A. and {Fridlund}, M. and {Gondoin}, P. and {Gillon}, M. and {Guillot}, T. and {Hatzes}, A. and {Lammer}, H. and {Lanza}, A.~F. and {L{\'e}ger}, A. and {Llebaria}, A. and {Magain}, P. and {Mazeh}, T. and {Moutou}, C. and {Paetzold}, M. and {Pinte}, C. and {Queloz}, D. and {Rauer}, H. and {Rouan}, D. and {Schneider}, J. and {Wuchter}, G. and {Zucker}, S.},
        title = "{Transiting exoplanets from the CoRoT space mission. IV. CoRoT-Exo-4b: a transiting planet in a 9.2 day synchronous orbit}",
      journal = {\aap},
         year = 2008,
        month = sep,
       volume = {488},
       number = {2},
        pages = {L43-L46},
          doi = {10.1051/0004-6361:200810246},
archivePrefix = {arXiv},
       eprint = {0807.3767},
 primaryClass = {astro-ph},
       adsurl = {https://ui.adsabs.harvard.edu/abs/2008A&A...488L..43A}
}

@ARTICLE{aigrain2015keplergp,
       author = {{Aigrain}, S. and {Hodgkin}, S.~T. and {Irwin}, M.~J. and {Lewis}, J.~R. and {Roberts}, S.~J.},
        title = "{Precise time series photometry for the Kepler-2.0 mission}",
      journal = {\mnras},
         year = 2015,
        month = mar,
       volume = {447},
       number = {3},
        pages = {2880-2893},
          doi = {10.1093/mnras/stu2638},
archivePrefix = {arXiv},
       eprint = {1412.6304},
 primaryClass = {astro-ph.IM},
       adsurl = {https://ui.adsabs.harvard.edu/abs/2015MNRAS.447.2880A}
}

@ARTICLE{paczynski1986microlensing,
       author = {{Paczynski}, B.},
        title = "{Gravitational Microlensing by the Galactic Halo}",
      journal = {\apj},
         year = 1986,
        month = may,
       volume = {304},
        pages = {1},
          doi = {10.1086/164140},
       adsurl = {https://ui.adsabs.harvard.edu/abs/1986ApJ...304....1P}
}

@ARTICLE{udalski1992ogle,
       author = {{Udalski}, A. and {Szymanski}, M. and {Kaluzny}, J. and {Kubiak}, M. and {Mateo}, Mario},
        title = "{The Optical Gravitational Lensing Experiment}",
      journal = {\actaa},
         year = 1992,
        month = oct,
       volume = {42},
        pages = {253-284},
       adsurl = {https://ui.adsabs.harvard.edu/abs/1992AcA....42..253U}
}

@ARTICLE{aubourg1993eros,
       author = {{Aubourg}, E. and {Bareyre}, P. and {Br{\'e}hin}, S. and {Gros}, M. and {Lachi{\`e}ze-Rey}, M. and {Laurent}, B. and {Lesquoy}, E. and {Magneville}, C. and {Milsztajn}, A. and {Moscoso}, L. and {Queinnec}, F. and {Rich}, J. and {Spiro}, M. and {Vigroux}, L. and {Zylberajch}, S. and {Ansari}, R. and {Cavalier}, F. and {Moniez}, M. and {Beaulieu}, J. -P. and {Ferlet}, R. and {Grison}, Ph. and {Vidal-Madjar}, A. and {Guibert}, J. and {Moreau}, O. and {Tajahmady}, F. and {Maurice}, E. and {Pr{\'e}v{\^o}t}, L. and {Gry}, C.},
        title = "{Evidence for gravitational microlensing by dark objects in the Galactic halo}",
      journal = {\nat},
         year = 1993,
        month = oct,
       volume = {365},
       number = {6447},
        pages = {623-625},
          doi = {10.1038/365623a0},
       adsurl = {https://ui.adsabs.harvard.edu/abs/1993Natur.365..623A}
}

@INPROCEEDINGS{alcock1992macho,
       author = {{Alcock}, C. and {Axelrod}, T.~S. and {Bennett}, D.~P. and {Cook}, K.~H. and {Park}, H. -S. and {Griest}, K. and {Perlmutter}, S. and {Stubbs}, C.~W. and {Freeman}, K.~C. and {Peterson}, B.~A. and {Quinn}, P.~J. and {Rodgers}, A.~W.},
        title = "{The search for massive compact halo objects with a (semi) robotic telescope}",
    booktitle = {Robotic Telescopes in the 1990s},
         year = 1992,
       editor = {{Filippenko}, Alexei V.},
       publisher = {Astronomical Society of the Pacific},
       series = {ASP Conference Series},
       volume = {34},
        month = jan,
        pages = {193-202},
       adsurl = {https://ui.adsabs.harvard.edu/abs/1992ASPC...34..193A}
}

@PHDTHESIS{eyer1998phd,
       author = {{Eyer}, Laurent},
        title = "{Les {\'e}toiles variables de la mission HIPPARCOS (The variable stars of the HIPPARCOS mission)}",
       school = {University of Geneva},
         year = 1998,
        month = jan,
       adsurl = {https://ui.adsabs.harvard.edu/abs/1998PhDT.........8E}
}

@ARTICLE{macho1997variablestars,
       author = {{The MACHO Collaboration: K.~H. Cook} and {Alcock}, C. and {Allsman}, R.~A. and {Alves}, D.~R. and {Axelrod}, T.~S. and {Becker}, A. and {Bennett}, D.~P. and {Freeman}, K.~C. and {Griest}, K. and {Guern}, J.~A. and {Lehner}, M.~J. and {Marshall}, S.~L. and {Minniti}, D. and {Peterson}, B.~A. and {Pratt}, M.~R. and {Quinn}, P.~J. and {Rodgers}, A.~W. and {Stubbs}, C.~W. and {Sutherland}, W. and {Welch}, D.~L.},
        title = "{The MACHO Project: Microlensing and Variable Stars}",
      journal = {arXiv e-prints},
         year = 1997,
        month = aug,
          eid = {astro-ph/9708017},
        pages = {astro-ph/9708017},
          doi = {10.48550/arXiv.astro-ph/9708017},
archivePrefix = {arXiv},
       eprint = {astro-ph/9708017},
 primaryClass = {astro-ph},
       adsurl = {https://ui.adsabs.harvard.edu/abs/1997astro.ph..8017T}
}

@INPROCEEDINGS{ogle2018millionstars,
       author = {{Soszy{\'n}ski}, Igor},
        title = "{One million variable stars from the {OGLE} survey}",
    booktitle = {XXXVIII Polish Astronomical Society Meeting},
         year = 2018,
       editor = {{R{\'o}{\.z}a{\'n}ska}, Agata},
       volume = {7},
        month = aug,
        pages = {168-174},
        url = {https://pta.edu.pl/proc/v7p168},
       adsurl = {https://ui.adsabs.harvard.edu/abs/2018pas7.conf..168S}
}

@ARTICLE{kim2014eroslmc,
       author = {{Kim}, Dae-Won and {Protopapas}, Pavlos and {Bailer-Jones}, Coryn A.~L. and {Byun}, Yong-Ik and {Chang}, Seo-Won and {Marquette}, Jean-Baptiste and {Shin}, Min-Su},
        title = "{The EPOCH Project. I. Periodic variable stars in the EROS-2 LMC database}",
      journal = {\aap},
         year = 2014,
        month = jun,
       volume = {566},
          eid = {A43},
        pages = {A43},
          doi = {10.1051/0004-6361/201323252},
archivePrefix = {arXiv},
       eprint = {1403.6131},
 primaryClass = {astro-ph.IM},
       adsurl = {https://ui.adsabs.harvard.edu/abs/2014A&A...566A..43K}
}

@ARTICLE{heinze2018atlasvariablestars,
       author = {{Heinze}, A.~N. and {Tonry}, J.~L. and {Denneau}, L. and {Flewelling}, H. and {Stalder}, B. and {Rest}, A. and {Smith}, K.~W. and {Smartt}, S.~J. and {Weiland}, H.},
        title = "{A First Catalog of Variable Stars Measured by the Asteroid Terrestrial-impact Last Alert System (ATLAS)}",
      journal = {\aj},
         year = 2018,
        month = nov,
       volume = {156},
       number = {5},
          eid = {241},
        pages = {241},
          doi = {10.3847/1538-3881/aae47f},
archivePrefix = {arXiv},
       eprint = {1804.02132},
 primaryClass = {astro-ph.SR},
       adsurl = {https://ui.adsabs.harvard.edu/abs/2018AJ....156..241H}
}

@ARTICLE{jayasinghe2018asassnvariablestars,
       author = {{Jayasinghe}, T. and {Kochanek}, C.~S. and {Stanek}, K.~Z. and {Shappee}, B.~J. and {Holoien}, T.~W. -S. and {Thompson}, Todd A. and {Prieto}, J.~L. and {Dong}, Subo and {Pawlak}, M. and {Shields}, J.~V. and {Pojmanski}, G. and {Otero}, S. and {Britt}, C.~A. and {Will}, D.},
        title = "{The ASAS-SN catalogue of variable stars I: The Serendipitous Survey}",
      journal = {\mnras},
         year = 2018,
        month = jul,
       volume = {477},
       number = {3},
        pages = {3145-3163},
          doi = {10.1093/mnras/sty838},
archivePrefix = {arXiv},
       eprint = {1803.01001},
 primaryClass = {astro-ph.SR},
       adsurl = {https://ui.adsabs.harvard.edu/abs/2018MNRAS.477.3145J}
}

@ARTICLE{drake2017catalina,
       author = {{Drake}, A.~J. and {Djorgovski}, S.~G. and {Catelan}, M. and {Graham}, M.~J. and {Mahabal}, A.~A. and {Larson}, S. and {Christensen}, E. and {Torrealba}, G. and {Beshore}, E. and {McNaught}, R.~H. and {Garradd}, G. and {Belokurov}, V. and {Koposov}, S.~E.},
        title = "{The Catalina Surveys Southern periodic variable star catalogue}",
      journal = {\mnras},
         year = 2017,
        month = aug,
       volume = {469},
       number = {3},
        pages = {3688-3712},
          doi = {10.1093/mnras/stx1085},
       adsurl = {https://ui.adsabs.harvard.edu/abs/2017MNRAS.469.3688D}
}

@ARTICLE{sanchezsaez2023ztfclassification,
       author = {{S{\'a}nchez-S{\'a}ez}, P. and {Arredondo}, J. and {Bayo}, A. and {Ar{\'e}valo}, P. and {Bauer}, F.~E. and {Cabrera-Vives}, G. and {Catelan}, M. and {Coppi}, P. and {Est{\'e}vez}, P.~A. and {F{\"o}rster}, F. and {Hern{\'a}ndez-Garc{\'\i}a}, L. and {Huijse}, P. and {Kurtev}, R. and {Lira}, P. and {Mu{\~n}oz Arancibia}, A.~M. and {Pignata}, G.},
        title = "{Persistent and occasional: Searching for the variable population of the ZTF/4MOST sky using ZTF Data Release 11}",
      journal = {\aap},
         year = 2023,
        month = jul,
       volume = {675},
          eid = {A195},
        pages = {A195},
          doi = {10.1051/0004-6361/202346077},
archivePrefix = {arXiv},
       eprint = {2304.08519},
 primaryClass = {astro-ph.IM},
       adsurl = {https://ui.adsabs.harvard.edu/abs/2023A&A...675A.195S}
}

@ARTICLE{briegal2022ngts,
       author = {{Briegal}, Joshua T. and {Gillen}, Edward and {Queloz}, Didier and {Hodgkin}, Simon and {Acton}, Jack S. and {Anderson}, David R. and {Armstrong}, David J. and {Battley}, Matthew P. and {Bayliss}, Daniel and {Burleigh}, Matthew R. and {Bryant}, Edward M. and {Casewell}, Sarah L. and {Costes}, Jean C. and {Eigm{\"u}ller}, Philipp and {Gill}, Samuel and {Goad}, Michael R. and {G{\"u}nther}, Maximilian N. and {Henderson}, Beth A. and {Jackman}, James A.~G. and {Jenkins}, James S. and {Kreutzer}, Lars T. and {Moyano}, Maximiliano and {Lendl}, Monika and {Smith}, Gareth D. and {Tilbrook}, Rosanna H. and {Watson}, Christopher A. and {West}, Richard G. and {Wheatley}, Peter J.},
        title = "{Periodic stellar variability from almost a million NGTS light curves}",
      journal = {\mnras},
         year = 2022,
        month = jun,
       volume = {513},
       number = {1},
        pages = {420-438},
          doi = {10.1093/mnras/stac898},
archivePrefix = {arXiv},
       eprint = {2203.15894},
 primaryClass = {astro-ph.SR},
       adsurl = {https://ui.adsabs.harvard.edu/abs/2022MNRAS.513..420B}
}

@ARTICLE{christy2023asassngband,
       author = {{Christy}, C.~T. and {Jayasinghe}, T. and {Stanek}, K.~Z. and {Kochanek}, C.~S. and {Thompson}, T.~A. and {Shappee}, B.~J. and {Holoien}, T.~W.-S. and {Prieto}, J.~L. and {Dong}, Subo and {Giles}, W.},
        title = "{The ASAS-SN catalogue of variable stars X: discovery of 116000 new variable stars using G-band photometry}",
      journal = {\mnras},
         year = 2023,
        month = mar,
       volume = {519},
       number = {4},
        pages = {5271-5287},
          doi = {10.1093/mnras/stac3801},
archivePrefix = {arXiv},
       eprint = {2205.02239},
 primaryClass = {astro-ph.SR},
       adsurl = {https://ui.adsabs.harvard.edu/abs/2023MNRAS.519.5271C}
}

@ARTICLE{hernitschek2016panstarrsqsorr,
       author = {{Hernitschek}, Nina and {Schlafly}, Edward F. and {Sesar}, Branimir and {Rix}, Hans-Walter and {Hogg}, David W. and {Ivezi{\'c}}, {\v{Z}}eljko and {Grebel}, Eva K. and {Bell}, Eric F. and {Martin}, Nicolas F. and {Burgett}, W.~S. and {Flewelling}, H. and {Hodapp}, K.~W. and {Kaiser}, N. and {Magnier}, E.~A. and {Metcalfe}, N. and {Wainscoat}, R.~J. and {Waters}, C.},
        title = "{Finding, Characterizing, and Classifying Variable Sources in Multi-epoch Sky Surveys: QSOs and RR Lyrae in PS1 3{\ensuremath{\pi}} data}",
      journal = {\apj},
         year = 2016,
        month = jan,
       volume = {817},
       number = {1},
          eid = {73},
        pages = {73},
          doi = {10.3847/0004-637X/817/1/73},
archivePrefix = {arXiv},
       eprint = {1511.05527},
 primaryClass = {astro-ph.GA},
       adsurl = {https://ui.adsabs.harvard.edu/abs/2016ApJ...817...73H}
}

@ARTICLE{wheatley2018ngts,
       author = {{Wheatley}, Peter J. and {West}, Richard G. and {Goad}, Michael R. and {Jenkins}, James S. and {Pollacco}, Don L. and {Queloz}, Didier and {Rauer}, Heike and {Udry}, St{\'e}phane and {Watson}, Christopher A. and {Chazelas}, Bruno and {Eigm{\"u}ller}, Philipp and {Lambert}, Gregory and {Genolet}, Ludovic and {McCormac}, James and {Walker}, Simon and {Armstrong}, David J. and {Bayliss}, Daniel and {Bento}, Joao and {Bouchy}, Fran{\c{c}}ois and {Burleigh}, Matthew R. and {Cabrera}, Juan and {Casewell}, Sarah L. and {Chaushev}, Alexander and {Chote}, Paul and {Csizmadia}, Szil{\'a}rd and {Erikson}, Anders and {Faedi}, Francesca and {Foxell}, Emma and {G{\"a}nsicke}, Boris T. and {Gillen}, Edward and {Grange}, Andrew and {G{\"u}nther}, Maximilian N. and {Hodgkin}, Simon T. and {Jackman}, James and {Jord{\'a}n}, Andr{\'e}s and {Louden}, Tom and {Metrailler}, Lionel and {Moyano}, Maximiliano and {Nielsen}, Louise D. and {Osborn}, Hugh P. and {Poppenhaeger}, Katja and {Raddi}, Roberto and {Raynard}, Liam and {Smith}, Alexis M.~S. and {Soto}, Maritza and {Titz-Weider}, Ruth},
        title = "{The Next Generation Transit Survey (NGTS)}",
      journal = {\mnras},
         year = 2018,
        month = apr,
       volume = {475},
       number = {4},
        pages = {4476-4493},
          doi = {10.1093/mnras/stx2836},
archivePrefix = {arXiv},
       eprint = {1710.11100},
 primaryClass = {astro-ph.EP},
       adsurl = {https://ui.adsabs.harvard.edu/abs/2018MNRAS.475.4476W}
}

@ARTICLE{eyer2023dr3summary,
       author = {{Eyer}, L. and {Audard}, M. and {Holl}, B. and {Rimoldini}, L. and {Carnerero}, M.~I. and {Clementini}, G. and {De Ridder}, J. and {Distefano}, E. and {Evans}, D.~W. and {Gavras}, P. and {Gomel}, R. and {Lebzelter}, T. and {Marton}, G. and {Mowlavi}, N. and {Panahi}, A. and {Ripepi}, V. and {Wyrzykowski}, {\L}. and {Nienartowicz}, K. and {Jevardat de Fombelle}, G. and {Lecoeur-Taibi}, I. and {Rohrbasser}, L. and {Riello}, M. and {Garc{\'\i}a-Lario}, P. and {Lanzafame}, A.~C. and {Mazeh}, T. and {Raiteri}, C.~M. and {Zucker}, S. and {{\'A}brah{\'a}m}, P. and {Aerts}, C. and {Aguado}, J.~J. and {Anderson}, R.~I. and {Bashi}, D. and {Binnenfeld}, A. and {Faigler}, S. and {Garofalo}, A. and {Karbevska}, L. and {K{\'o}sp{\'a}l}, {\'A}. and {Kruszy{\'n}ska}, K. and {Kun}, M. and {Lanza}, A.~F. and {Leccia}, S. and {Marconi}, M. and {Messina}, S. and {Molinaro}, R. and {Moln{\'a}r}, L. and {Muraveva}, T. and {Musella}, I. and {Nagy}, Z. and {Pagano}, I. and {Palaversa}, L. and {Plachy}, E. and {Pr{\v{s}}a}, A. and {Rybicki}, K.~A. and {Shahaf}, S. and {Szabados}, L. and {Szegedi-Elek}, E. and {Trabucchi}, M. and {Barblan}, F. and {Grenon}, M. and {Roelens}, M. and {S{\"u}veges}, M.},
        title = "{Gaia Data Release 3. Summary of the variability processing and analysis}",
      journal = {\aap},
         year = 2023,
        month = jun,
       volume = {674},
          eid = {A13},
        pages = {A13},
          doi = {10.1051/0004-6361/202244242},
archivePrefix = {arXiv},
       eprint = {2206.06416},
 primaryClass = {astro-ph.SR},
       adsurl = {https://ui.adsabs.harvard.edu/abs/2023A&A...674A..13E}
}

@ARTICLE{molnar2022vistavariables,
       author = {{Molnar}, Thomas A. and {Sanders}, Jason L. and {Smith}, Leigh C. and {Belokurov}, Vasily and {Lucas}, Philip and {Minniti}, Dante},
        title = "{Variable star classification across the Galactic bulge and disc with the VISTA Variables in the V{\'\i}a L{\'a}ctea survey}",
      journal = {\mnras},
         year = 2022,
        month = jan,
       volume = {509},
       number = {2},
        pages = {2566-2592},
          doi = {10.1093/mnras/stab3116},
archivePrefix = {arXiv},
       eprint = {2110.15371},
 primaryClass = {astro-ph.SR},
       adsurl = {https://ui.adsabs.harvard.edu/abs/2022MNRAS.509.2566M}
}

@ARTICLE{palaversa2013linearvariables,
       author = {{Palaversa}, Lovro and {Ivezi{\'c}}, {\v{Z}}eljko and {Eyer}, Laurent and {Ru{\v{z}}djak}, Domagoj and {Sudar}, Davor and {Galin}, Mario and {Kroflin}, Andrea and {Mesari{\'c}}, Martina and {Munk}, Petra and {Vrbanec}, Dijana and {Bo{\v{z}}i{\'c}}, Hrvoje and {Loebman}, Sarah and {Sesar}, Branimir and {Rimoldini}, Lorenzo and {Hunt-Walker}, Nicholas and {VanderPlas}, Jacob and {Westman}, David and {Stuart}, J. Scott and {Becker}, Andrew C. and {Srdo{\v{c}}}, Gregor and {Wozniak}, Przemyslaw and {Oluseyi}, Hakeem},
        title = "{Exploring the Variable Sky with LINEAR. III. Classification of Periodic Light Curves}",
      journal = {\aj},
         year = 2013,
        month = oct,
       volume = {146},
       number = {4},
          eid = {101},
        pages = {101},
          doi = {10.1088/0004-6256/146/4/101},
archivePrefix = {arXiv},
       eprint = {1308.0357},
 primaryClass = {astro-ph.GA},
       adsurl = {https://ui.adsabs.harvard.edu/abs/2013AJ....146..101P}
}

@PROCEEDINGS{esa1997hipparcos,
        title = "{The Hipparcos and Tycho Catalogues. Astrometric and photometric star catalogues derived from the ESA Hipparcos Space Astrometry Mission}",
         year = 1997,
       editor = {M.A.C. Perryman and others},
       publisher = {ESA Publications Division},
       address = {Noordwijk},
       series = {ESA Special Publication},
       volume = {1200},
        month = jan,
       adsurl = {https://ui.adsabs.harvard.edu/abs/1997ESASP1200.....E}
}

@ARTICLE{holl2018gaiadr2summary,
       author = {{Holl}, B. and {Audard}, M. and {Nienartowicz}, K. and {Jevardat de Fombelle}, G. and {Marchal}, O. and {Mowlavi}, N. and {Clementini}, G. and {De Ridder}, J. and {Evans}, D.~W. and {Guy}, L.~P. and {Lanzafame}, A.~C. and {Lebzelter}, T. and {Rimoldini}, L. and {Roelens}, M. and {Zucker}, S. and {Distefano}, E. and {Garofalo}, A. and {Lecoeur-Ta{\"\i}bi}, I. and {Lopez}, M. and {Molinaro}, R. and {Muraveva}, T. and {Panahi}, A. and {Regibo}, S. and {Ripepi}, V. and {Sarro}, L.~M. and {Aerts}, C. and {Anderson}, R.~I. and {Charnas}, J. and {Barblan}, F. and {Blanco-Cuaresma}, S. and {Busso}, G. and {Cuypers}, J. and {De Angeli}, F. and {Glass}, F. and {Grenon}, M. and {Juh{\'a}sz}, {\'A}. L. and {Kochoska}, A. and {Koubsky}, P. and {Lanza}, A.~F. and {Leccia}, S. and {Lorenz}, D. and {Marconi}, M. and {Marschalk{\'o}}, G. and {Mazeh}, T. and {Messina}, S. and {Mignard}, F. and {Moitinho}, A. and {Moln{\'a}r}, L. and {Morgenthaler}, S. and {Musella}, I. and {Ordenovic}, C. and {Ord{\'o}{\~n}ez}, D. and {Pagano}, I. and {Palaversa}, L. and {Pawlak}, M. and {Plachy}, E. and {Pr{\v{s}}a}, A. and {Riello}, M. and {S{\"u}veges}, M. and {Szabados}, L. and {Szegedi-Elek}, E. and {Votruba}, V. and {Eyer}, L.},
        title = "{Gaia Data Release 2. Summary of the variability processing and analysis results}",
      journal = {\aap},
         year = 2018,
        month = oct,
       volume = {618},
          eid = {A30},
        pages = {A30},
          doi = {10.1051/0004-6361/201832892},
archivePrefix = {arXiv},
       eprint = {1804.09373},
 primaryClass = {astro-ph.SR},
       adsurl = {https://ui.adsabs.harvard.edu/abs/2018A&A...618A..30H}
}

@ARTICLE{eyer2017gaiadr1summary,
       author = {{Eyer}, L. and {Mowlavi}, N. and {Evans}, D.~W. and {Nienartowicz}, K. and {Ordonez}, D. and {Holl}, B. and {Lecoeur-Taibi}, I. and {Riello}, M. and {Clementini}, G. and {Cuypers}, J. and {De Ridder}, J. and {Lanzafame}, A.~C. and {Sarro}, L.~M. and {Charnas}, J. and {Guy}, L.~P. and {Jevardat de Fombelle}, G. and {Rimoldini}, L. and {S{\"u}veges}, M. and {Mignard}, F. and {Busso}, G. and {De Angeli}, F. and {van Leeuwen}, F. and {Dubath}, P. and {Beck}, M. and {Aguado}, J.~J. and {Debosscher}, J. and {Distefano}, E. and {Fuchs}, J. and {Koubsky}, P. and {Lebzelter}, T. and {Leccia}, S. and {Lopez}, M. and {Moitinho}, A. and {Regibo}, S. and {Ripepi}, V. and {Roelens}, M. and {Szabados}, L. and {Tingley}, B. and {Votruba}, V. and {Zucker}, S. and {Aerts}, C. and {Barblan}, F. and {Blanco-Cuaresma}, S. and {Grenon}, M. and {Jan}, A. and {Lorenz}, D. and {Miranda}, B. and {Morgenthaler}, S. and {Ordenovic}, C. and {Palaversa}, L. and {Prsa}, A. and {Ruiz-Fuertes}, M.~I. and {Anderson}, R.~I. and {Delgado}, H.~E. and {Dzigan}, Y. and {Hudec}, R. and {Jonckheere}, A. and {Klagyivik}, P. and {Kutka}, A. and {Moniez}, M. and {Nicoletti}, J. -M. and {Park}, P. and {Van Hemelryck}, E. and {Varadi}, M. and {Kochoska}, A. and {Lanza}, A.~F. and {Marconi}, M. and {Marschalko}, G. and {Messina}, S. and {Musella}, I. and {Pagano}, I. and {Sadowski}, G. and {Schultheis}, M.},
        title = "{Gaia Data Release 1: The variability processing \& analysis and its application to the south ecliptic pole region}",
      journal = {arXiv e-prints},
         year = 2017,
        month = feb,
          eid = {arXiv:1702.03295},
        pages = {arXiv:1702.03295},
          doi = {10.48550/arXiv.1702.03295},
archivePrefix = {arXiv},
       eprint = {1702.03295},
 primaryClass = {astro-ph.IM},
       adsurl = {https://ui.adsabs.harvard.edu/abs/2017arXiv170203295E}
}

@ARTICLE{ranaivomanana2023meerlichtSubdwarfs,
       author = {{Ranaivomanana}, P. and {Johnston}, C. and {Groot}, P.~J. and {Aerts}, C. and {Lees}, R. and {IJspeert}, L. and {Bloemen}, S. and {Klein-Wolt}, M. and {Woudt}, P. and {K{\"o}rding}, E. and {Le Poole}, R. and {Pieterse}, D.},
        title = "{Identifying and characterising the population of hot sub-luminous stars with multi-colour MeerLICHT data}",
      journal = {\aap},
         year = 2023,
        month = apr,
       volume = {672},
          eid = {A69},
        pages = {A69},
          doi = {10.1051/0004-6361/202245560},
archivePrefix = {arXiv},
       eprint = {2302.07266},
 primaryClass = {astro-ph.SR},
       adsurl = {https://ui.adsabs.harvard.edu/abs/2023A&A...672A..69R}
}

@ARTICLE{wozniak2004nsvs,
       author = {{Wo{\'z}niak}, P.~R. and {Vestrand}, W.~T. and {Akerlof}, C.~W. and {Balsano}, R. and {Bloch}, J. and {Casperson}, D. and {Fletcher}, S. and {Gisler}, G. and {Kehoe}, R. and {Kinemuchi}, K. and {Lee}, B.~C. and {Marshall}, S. and {McGowan}, K.~E. and {McKay}, T.~A. and {Rykoff}, E.~S. and {Smith}, D.~A. and {Szymanski}, J. and {Wren}, J.},
        title = "{Northern Sky Variability Survey: Public Data Release}",
      journal = {\aj},
         year = 2004,
        month = apr,
       volume = {127},
       number = {4},
        pages = {2436-2449},
          doi = {10.1086/382719},
archivePrefix = {arXiv},
       eprint = {astro-ph/0401217},
 primaryClass = {astro-ph},
       adsurl = {https://ui.adsabs.harvard.edu/abs/2004AJ....127.2436W}
}

@ARTICLE{becker2004deeplenssurvey,
       author = {{Becker}, A.~C. and {Wittman}, D.~M. and {Boeshaar}, P.~C. and {Clocchiatti}, A. and {Dell'Antonio}, I.~P. and {Frail}, D.~A. and {Halpern}, J. and {Margoniner}, V.~E. and {Norman}, D. and {Tyson}, J.~A. and {Schommer}, R.~A.},
        title = "{The Deep Lens Survey Transient Search. I. Short Timescale and Astrometric Variability}",
      journal = {\apj},
         year = 2004,
        month = aug,
       volume = {611},
       number = {1},
        pages = {418-433},
          doi = {10.1086/421994},
archivePrefix = {arXiv},
       eprint = {astro-ph/0404416},
 primaryClass = {astro-ph},
       adsurl = {https://ui.adsabs.harvard.edu/abs/2004ApJ...611..418B}
}

@ARTICLE{catelan2023review,
       author = {{Catelan}, M.},
        title = "{Stellar variability in ground-based photometric surveys: an overview}",
      journal = {MemSAIt},
         year = 2023,
       volume = {94},
        month = dec,
        pages = {56},
          doi = {10.36116/MEMSAIT_94N4.2023.56},
archivePrefix = {arXiv},
       eprint = {2302.01436},
 primaryClass = {astro-ph.SR},
       adsurl = {https://ui.adsabs.harvard.edu/abs/2023MmSAI..94d..56C}
}

@ARTICLE{huijse2018mutualinformation,
       author = {{Huijse}, Pablo and {Est{\'e}vez}, Pablo A. and {F{\"o}rster}, Francisco and {Daniel}, Scott F. and {Connolly}, Andrew J. and {Protopapas}, Pavlos and {Carrasco}, Rodrigo and {Pr{\'\i}ncipe}, Jos{\'e} C.},
        title = "{Robust Period Estimation Using Mutual Information for Multiband Light Curves in the Synoptic Survey Era}",
      journal = {\apjs},
         year = 2018,
        month = may,
       volume = {236},
       number = {1},
          eid = {12},
        pages = {12},
          doi = {10.3847/1538-4365/aab77c},
archivePrefix = {arXiv},
       eprint = {1709.03541},
 primaryClass = {astro-ph.IM},
       adsurl = {https://ui.adsabs.harvard.edu/abs/2018ApJS..236...12H}
}

@ARTICLE{eyerblake2005asas,
       author = {{Eyer}, L. and {Blake}, C.},
        title = "{Automated classification of variable stars for All-Sky Automated Survey 1-2 data}",
      journal = {\mnras},
         year = 2005,
        month = mar,
       volume = {358},
       number = {1},
        pages = {30-38},
          doi = {10.1111/j.1365-2966.2005.08651.x},
archivePrefix = {arXiv},
       eprint = {astro-ph/0406333},
 primaryClass = {astro-ph},
       adsurl = {https://ui.adsabs.harvard.edu/abs/2005MNRAS.358...30E}
}

@INPROCEEDINGS{eyerblake2002asas,
       author = {{Eyer}, L. and {Blake}, C.},
        title = "{Automated Classification of Variable Stars for ASAS Data}",
    booktitle = {IAU Colloq. 185: Radial and Nonradial Pulsationsn as Probes of Stellar Physics},
         year = 2002,
       editor = {{Aerts}, Conny and {Bedding}, Timothy R. and {Christensen-Dalsgaard}, J{\o}rgen},
       series = {ASP Conference Series},
       volume = {259},
      address = {San Francisco},
    publisher = {Astronomical Society of the Pacific},
        month = jan,
        pages = {160},
          doi = {10.48550/arXiv.astro-ph/0110071},
archivePrefix = {arXiv},
       eprint = {astro-ph/0110071},
 primaryClass = {astro-ph},
       adsurl = {https://ui.adsabs.harvard.edu/abs/2002ASPC..259..160E}
}

@ARTICLE{gavras2023xm,
       author = {{Gavras}, Panagiotis and {Rimoldini}, Lorenzo and {Nienartowicz}, Krzysztof and {de Fombelle}, Gr{\'e}gory Jevardat and {Holl}, Berry and {{\'A}brah{\'a}m}, P{\'e}ter and {Audard}, Marc and {Carnerero}, Maria I. and {Clementini}, Gisella and {De Ridder}, Joris and {Distefano}, Elisa and {Garcia-Lario}, Pedro and {Garofalo}, Alessia and {K{\'o}sp{\'a}l}, {\'A}gnes and {Kruszy{\'n}ska}, Katarzyna and {Kun}, M{\'a}ria and {Lecoeur-Ta{\"\i}bi}, Isabelle and {Marton}, G{\'a}bor and {Mazeh}, Tsevi and {Mowlavi}, Nami and {Raiteri}, Claudia M. and {Ripepi}, Vincenzo and {Szabados}, L{\'a}szl{\'o} and {Zucker}, Shay and {Eyer}, Laurent},
        title = "{Gaia Data Release 3. Cross-match of Gaia sources with variable objects from the literature}",
      journal = {\aap},
         year = 2023,
        month = jun,
       volume = {674},
          eid = {A22},
        pages = {A22},
          doi = {10.1051/0004-6361/202244367},
archivePrefix = {arXiv},
       eprint = {2207.01946},
 primaryClass = {astro-ph.IM},
       adsurl = {https://ui.adsabs.harvard.edu/abs/2023A&A...674A..22G}
}

@ARTICLE{garg2010supermacho,
       author = {{Garg}, A. and {Cook}, K.~H. and {Nikolaev}, S. and {Huber}, M.~E. and {Rest}, A. and {Becker}, A.~C. and {Challis}, P. and {Clocchiatti}, A. and {Miknaitis}, G. and {Minniti}, D. and {Morelli}, L. and {Olsen}, K. and {Prieto}, J.~L. and {Suntzeff}, N.~B. and {Welch}, D.~L. and {Wood-Vasey}, W.~M.},
        title = "{High-amplitude {\ensuremath{\delta}}-Scutis in the Large Magellanic Cloud}",
      journal = {\aj},
         year = 2010,
        month = aug,
       volume = {140},
       number = {2},
        pages = {328-338},
          doi = {10.1088/0004-6256/140/2/328},
archivePrefix = {arXiv},
       eprint = {1004.0955},
 primaryClass = {astro-ph.SR},
       adsurl = {https://ui.adsabs.harvard.edu/abs/2010AJ....140..328G}
}

@INPROCEEDINGS{huber2005supermacho,
       author = {{Huber}, M.~E. and {Nikolaev}, S. and {Cook}, K.~H. and {Rest}, A. and {Smith}, C. and {Olsen}, K. and {Suntzeff}, N. and {Aguilera}, C. and {Stubbs}, C. and {Garg}, A. and {Challis}, P. and {Becker}, A. and {Covarrubias}, R. and {Miceli}, A. and {Welch}, D. and {Miknaitis}, G. and {Prieto}, J.~L. and {Clocchiatti}, A. and {Minniti}, D. and {Morelli}, L.},
        title = "{Mining the Variables Out of the SuperMACHO Dataset}",
    booktitle = {American Astronomical Society Meeting Abstracts},
         year = 2005,
       series = {American Astronomical Society Meeting Abstracts},
       volume = {207},
        month = dec,
          eid = {122.16},
        pages = {122.16},
       adsurl = {https://ui.adsabs.harvard.edu/abs/2005AAS...20712216H}
}

@ARTICLE{noda2002moalmc,
       author = {{Noda}, S. and {Takeuti}, M. and {Abe}, F. and {Bond}, I.~A. and {Dodd}, R.~J. and {Hearnshaw}, J.~B. and {Honda}, M. and {Honma}, M. and {Jugaku}, J. and {Kabe}, S. and {Kan-ya}, Y. and {Kato}, Y. and {Kilmartin}, P.~M. and {Matsubara}, Y. and {Masuda}, K. and {Muraki}, Y. and {Nakamura}, T. and {Nankivell}, G.~R. and {Noguchi}, C. and {Ohnishi}, K. and {Reid}, M. and {Rattenbury}, N.~J. and {Saito}, To. and {Sato}, H. and {Sekiguchi}, M. and {Skuljan}, J. and {Sullivan}, D.~J. and {Sumi}, T. and {Watase}, Y. and {Wilkinson}, S. and {Yamada}, R. and {Yanagisawa}, T. and {Yock}, P.~C.~M. and {Yoshizawa}, M.},
        title = "{Study of variable stars in the MOA data base: long-period red variables in the Large Magellanic Cloud}",
      journal = {\mnras},
         year = 2002,
        month = feb,
       volume = {330},
       number = {1},
        pages = {137-152},
          doi = {10.1046/j.1365-8711.2002.05055.x},
archivePrefix = {arXiv},
       eprint = {astro-ph/0111355},
 primaryClass = {astro-ph},
       adsurl = {https://ui.adsabs.harvard.edu/abs/2002MNRAS.330..137N}
}

@ARTICLE{law2009ptfoverview,
       author = {{Law}, Nicholas M. and {Kulkarni}, Shrinivas R. and {Dekany}, Richard G. and {Ofek}, Eran O. and {Quimby}, Robert M. and {Nugent}, Peter E. and {Surace}, Jason and {Grillmair}, Carl C. and {Bloom}, Joshua S. and {Kasliwal}, Mansi M. and {Bildsten}, Lars and {Brown}, Tim and {Cenko}, S. Bradley and {Ciardi}, David and {Croner}, Ernest and {Djorgovski}, S. George and {van Eyken}, Julian and {Filippenko}, Alexei V. and {Fox}, Derek B. and {Gal-Yam}, Avishay and {Hale}, David and {Hamam}, Nouhad and {Helou}, George and {Henning}, John and {Howell}, D. Andrew and {Jacobsen}, Janet and {Laher}, Russ and {Mattingly}, Sean and {McKenna}, Dan and {Pickles}, Andrew and {Poznanski}, Dovi and {Rahmer}, Gustavo and {Rau}, Arne and {Rosing}, Wayne and {Shara}, Michael and {Smith}, Roger and {Starr}, Dan and {Sullivan}, Mark and {Velur}, Viswa and {Walters}, Richard and {Zolkower}, Jeff},
        title = "{The Palomar Transient Factory: System Overview, Performance, and First Results}",
      journal = {\pasp},
         year = 2009,
        month = dec,
       volume = {121},
       number = {886},
        pages = {1395},
          doi = {10.1086/648598},
archivePrefix = {arXiv},
       eprint = {0906.5350},
 primaryClass = {astro-ph.IM},
       adsurl = {https://ui.adsabs.harvard.edu/abs/2009PASP..121.1395L}
}

@PHDTHESIS{vanroestel2018phdptf,
       author = {{van Roestel}, Jan},
        title = "{Optical Variability with the Palomar Transient Factory}",
       school = {Radboud University Nijmegen, Department of Astronomy and Physics},
         year = 2018,
        month = nov,
        url = {https://ru.on.worldcat.org/oclc/1443254059},
       adsurl = {https://ui.adsabs.harvard.edu/abs/2018PhDT........23V}
}

@ARTICLE{eyer2019camd,
       author = {{Gaia Collaboration} and {Eyer}, L. and {Rimoldini}, L. and {Audard}, M. and {Anderson}, R.~I. and {Nienartowicz}, K. and {Glass}, F. and {Marchal}, O. and {Grenon}, M. and {Mowlavi}, N. and {Holl}, B. and {Clementini}, G. and {Aerts}, C. and {Mazeh}, T. and {Evans}, D.~W. and {Szabados}, L. and {Brown}, A.~G.~A. and {Vallenari}, A. and {Prusti}, T. and {de Bruijne}, J.~H.~J. and {Babusiaux}, C. and {Bailer-Jones}, C.~A.~L. and {Biermann}, M. and {Jansen}, F. and {Jordi}, C. and {Klioner}, S.~A. and {Lammers}, U. and {Lindegren}, L. and {Luri}, X. and {Mignard}, F. and {Panem}, C. and {Pourbaix}, D. and {Randich}, S. and {Sartoretti}, P. and {Siddiqui}, H.~I. and {Soubiran}, C. and {van Leeuwen}, F. and {Walton}, N.~A. and {Arenou}, F. and {Bastian}, U. and {Cropper}, M. and {Drimmel}, R. and {Katz}, D. and {Lattanzi}, M.~G. and {Bakker}, J. and {Cacciari}, C. and {Casta{\~n}eda}, J. and {Chaoul}, L. and {Cheek}, N. and {De Angeli}, F. and {Fabricius}, C. and {Guerra}, R. and {Masana}, E. and {Messineo}, R. and {Panuzzo}, P. and {Portell}, J. and {Riello}, M. and {Seabroke}, G.~M. and {Tanga}, P. and {Th{\'e}venin}, F. and {Gracia-Abril}, G. and {Comoretto}, G. and {Garcia-Reinaldos}, M. and {Teyssier}, D. and {Altmann}, M. and {Andrae}, R. and {Bellas-Velidis}, I. and {Benson}, K. and {Berthier}, J. and {Blomme}, R. and {Burgess}, P. and {Busso}, G. and {Carry}, B. and {Cellino}, A. and {Clotet}, M. and {Creevey}, O. and {Davidson}, M. and {De Ridder}, J. and {Delchambre}, L. and {Dell'Oro}, A. and {Ducourant}, C. and {Fern{\'a}ndez-Hern{\'a}ndez}, J. and {Fouesneau}, M. and {Fr{\'e}mat}, Y. and {Galluccio}, L. and {Garc{\'\i}a-Torres}, M. and {Gonz{\'a}lez-N{\'u}{\~n}ez}, J. and {Gonz{\'a}lez-Vidal}, J.~J. and {Gosset}, E. and {Guy}, L.~P. and {Halbwachs}, J. -L. and {Hambly}, N.~C. and {Harrison}, D.~L. and {Hern{\'a}ndez}, J. and {Hestroffer}, D. and {Hodgkin}, S.~T. and {Hutton}, A. and {Jasniewicz}, G. and {Jean-Antoine-Piccolo}, A. and {Jordan}, S. and {Korn}, A.~J. and {Krone-Martins}, A. and {Lanzafame}, A.~C. and {Lebzelter}, T. and {L{\"o}ffler}, W. and {Manteiga}, M. and {Marrese}, P.~M. and {Mart{\'\i}n-Fleitas}, J.~M. and {Moitinho}, A. and {Mora}, A. and {Muinonen}, K. and {Osinde}, J. and {Pancino}, E. and {Pauwels}, T. and {Petit}, J. -M. and {Recio-Blanco}, A. and {Richards}, P.~J. and {Robin}, A.~C. and {Sarro}, L.~M. and {Siopis}, C. and {Smith}, M. and {Sozzetti}, A. and {S{\"u}veges}, M. and {Torra}, J. and {van Reeven}, W. and {Abbas}, U. and {Abreu Aramburu}, A. and {Accart}, S. and {Altavilla}, G. and {{\'A}lvarez}, M.~A. and {Alvarez}, R. and {Alves}, J. and {Andrei}, A.~H. and {Anglada Varela}, E. and {Antiche}, E. and {Antoja}, T. and {Arcay}, B. and {Astraatmadja}, T.~L. and {Bach}, N. and {Baker}, S.~G. and {Balaguer-N{\'u}{\~n}ez}, L. and {Balm}, P. and {Barache}, C. and {Barata}, C. and {Barbato}, D. and {Barblan}, F. and {Barklem}, P.~S. and {Barrado}, D. and {Barros}, M. and {Barstow}, M.~A. and {Bartholom{\'e} Mu{\~n}oz}, S. and {Bassilana}, J. -L. and {Becciani}, U. and {Bellazzini}, M. and {Berihuete}, A. and {Bertone}, S. and {Bianchi}, L. and {Bienaym{\'e}}, O. and {Blanco-Cuaresma}, S. and {Boch}, T. and {Boeche}, C. and {Bombrun}, A. and {Borrachero}, R. and {Bossini}, D. and {Bouquillon}, S. and {Bourda}, G. and {Bragaglia}, A. and {Bramante}, L. and {Breddels}, M.~A. and {Bressan}, A. and {Brouillet}, N. and {Br{\"u}semeister}, T. and {Brugaletta}, E. and {Bucciarelli}, B. and {Burlacu}, A. and {Busonero}, D. and {Butkevich}, A.~G. and {Buzzi}, R. and {Caffau}, E. and {Cancelliere}, R. and {Cannizzaro}, G. and {Cantat-Gaudin}, T. and {Carballo}, R. and {Carlucci}, T. and {Carrasco}, J.~M. and {Casamiquela}, L. and {Castellani}, M. and {Castro-Ginard}, A. and {Charlot}, P. and {Chemin}, L. and {Chiavassa}, A. and {Cocozza}, G. and {Costigan}, G. and {Cowell}, S. and {Crifo}, F. and {Crosta}, M. and {Crowley}, C. and {Cuypers}, J. and {Dafonte}, C. and {Damerdji}, Y. and {Dapergolas}, A. and {David}, P. and {David}, M. and {de Laverny}, P. and {De Luise}, F. and {De March}, R. and {de Martino}, D. and {de Souza}, R. and {de Torres}, A. and {Debosscher}, J. and {del Pozo}, E. and {Delbo}, M. and {Delgado}, A. and {Delgado}, H.~E. and {Diakite}, S. and {Diener}, C. and {Distefano}, E. and {Dolding}, C. and {Drazinos}, P. and {Dur{\'a}n}, J. and {Edvardsson}, B. and {Enke}, H. and {Eriksson}, K. and {Esquej}, P. and {Eynard Bontemps}, G. and {Fabre}, C. and {Fabrizio}, M. and {Faigler}, S. and {Falc{\~a}o}, A.~J. and {Farr{\`a}s Casas}, M. and {Federici}, L. and {Fedorets}, G. and {Fernique}, P. and {Figueras}, F. and {Filippi}, F. and {Findeisen}, K. and {Fonti}, A. and {Fraile}, E. and {Fraser}, M. and {Fr{\'e}zouls}, B. and {Gai}, M. and {Galleti}, S. and {Garabato}, D. and {Garc{\'\i}a-Sedano}, F. and {Garofalo}, A. and {Garralda}, N. and {Gavel}, A. and {Gavras}, P. and {Gerssen}, J. and {Geyer}, R. and {Giacobbe}, P. and {Gilmore}, G. and {Girona}, S. and {Giuffrida}, G. and {Gomes}, M. and {Granvik}, M. and {Gueguen}, A. and {Guerrier}, A. and {Guiraud}, J. and {Guti{\'e}rrez-S{\'a}nchez}, R. and {Haigron}, R. and {Hatzidimitriou}, D. and {Hauser}, M. and {Haywood}, M. and {Heiter}, U. and {Helmi}, A. and {Heu}, J. and {Hilger}, T. and {Hobbs}, D. and {Hofmann}, W. and {Holland}, G. and {Huckle}, H.~E. and {Hypki}, A. and {Icardi}, V. and {Jan{\ss}en}, K. and {Jevardat de Fombelle}, G. and {Jonker}, P.~G. and {Juh{\'a}sz}, {\'A}. L. and {Julbe}, F. and {Karampelas}, A. and {Kewley}, A. and {Klar}, J. and {Kochoska}, A. and {Kohley}, R. and {Kolenberg}, K. and {Kontizas}, M. and {Kontizas}, E. and {Koposov}, S.~E. and {Kordopatis}, G. and {Kostrzewa-Rutkowska}, Z. and {Koubsky}, P. and {Lambert}, S. and {Lanza}, A.~F. and {Lasne}, Y. and {Lavigne}, J. -B. and {Le Fustec}, Y. and {Le Poncin-Lafitte}, C. and {Lebreton}, Y. and {Leccia}, S. and {Leclerc}, N. and {Lecoeur-Taibi}, I. and {Lenhardt}, H. and {Leroux}, F. and {Liao}, S. and {Licata}, E. and {Lindstr{\o}m}, H.~E.~P. and {Lister}, T.~A. and {Livanou}, E. and {Lobel}, A. and {L{\'o}pez}, M. and {Lorenz}, D. and {Managau}, S. and {Mann}, R.~G. and {Mantelet}, G. and {Marchant}, J.~M. and {Marconi}, M. and {Marinoni}, S. and {Marschalk{\'o}}, G. and {Marshall}, D.~J. and {Martino}, M. and {Marton}, G. and {Mary}, N. and {Massari}, D. and {Matijevi{\v{c}}}, G. and {McMillan}, P.~J. and {Messina}, S. and {Michalik}, D. and {Millar}, N.~R. and {Molina}, D. and {Molinaro}, R. and {Moln{\'a}r}, L. and {Montegriffo}, P. and {Mor}, R. and {Morbidelli}, R. and {Morel}, T. and {Morgenthaler}, S. and {Morris}, D. and {Mulone}, A.~F. and {Muraveva}, T. and {Musella}, I. and {Nelemans}, G. and {Nicastro}, L. and {Noval}, L. and {O'Mullane}, W. and {Ord{\'e}novic}, C. and {Ord{\'o}{\~n}ez-Blanco}, D. and {Osborne}, P. and {Pagani}, C. and {Pagano}, I. and {Pailler}, F. and {Palacin}, H. and {Palaversa}, L. and {Panahi}, A. and {Pawlak}, M. and {Piersimoni}, A.~M. and {Pineau}, F. -X. and {Plachy}, E. and {Plum}, G. and {Poggio}, E. and {Poujoulet}, E. and {Pr{\v{s}}a}, A. and {Pulone}, L. and {Racero}, E. and {Ragaini}, S. and {Rambaux}, N. and {Ramos-Lerate}, M. and {Regibo}, S. and {Reyl{\'e}}, C. and {Riclet}, F. and {Ripepi}, V. and {Riva}, A. and {Rivard}, A. and {Rixon}, G. and {Roegiers}, T. and {Roelens}, M. and {Romero-G{\'o}mez}, M. and {Rowell}, N. and {Royer}, F. and {Ruiz-Dern}, L. and {Sadowski}, G. and {Sagrist{\`a} Sell{\'e}s}, T. and {Sahlmann}, J. and {Salgado}, J. and {Salguero}, E. and {Sanna}, N. and {Santana-Ros}, T. and {Sarasso}, M. and {Savietto}, H. and {Schultheis}, M. and {Sciacca}, E. and {Segol}, M. and {Segovia}, J.~C. and {S{\'e}gransan}, D. and {Shih}, I. -C. and {Siltala}, L. and {Silva}, A.~F. and {Smart}, R.~L. and {Smith}, K.~W. and {Solano}, E. and {Solitro}, F. and {Sordo}, R. and {Soria Nieto}, S. and {Souchay}, J. and {Spagna}, A. and {Spoto}, F. and {Stampa}, U. and {Steele}, I.~A. and {Steidelm{\"u}ller}, H. and {Stephenson}, C.~A. and {Stoev}, H. and {Suess}, F.~F. and {Surdej}, J. and {Szegedi-Elek}, E. and {Tapiador}, D. and {Taris}, F. and {Tauran}, G. and {Taylor}, M.~B. and {Teixeira}, R. and {Terrett}, D. and {Teyssandier}, P. and {Thuillot}, W. and {Titarenko}, A. and {Torra Clotet}, F. and {Turon}, C. and {Ulla}, A. and {Utrilla}, E. and {Uzzi}, S. and {Vaillant}, M. and {Valentini}, G. and {Valette}, V. and {van Elteren}, A. and {Van Hemelryck}, E. and {van Leeuwen}, M. and {Vaschetto}, M. and {Vecchiato}, A. and {Veljanoski}, J. and {Viala}, Y. and {Vicente}, D. and {Vogt}, S. and {von Essen}, C. and {Voss}, H. and {Votruba}, V. and {Voutsinas}, S. and {Walmsley}, G. and {Weiler}, M. and {Wertz}, O. and {Wevers}, T. and {Wyrzykowski}, {\L}. and {Yoldas}, A. and {{\v{Z}}erjal}, M. and {Ziaeepour}, H. and {Zorec}, J. and {Zschocke}, S. and {Zucker}, S. and {Zurbach}, C. and {Zwitter}, T.},
        title = "{Gaia Data Release 2. Variable stars in the colour-absolute magnitude diagram}",
      journal = {\aap},
         year = 2019,
        month = mar,
       volume = {623},
          eid = {A110},
        pages = {A110},
          doi = {10.1051/0004-6361/201833304},
archivePrefix = {arXiv},
       eprint = {1804.09382},
 primaryClass = {astro-ph.SR},
       adsurl = {https://ui.adsabs.harvard.edu/abs/2019A&A...623A.110G}
}

@ARTICLE{baron2019mlinastro,
       author = {{Baron}, Dalya},
        title = "{Machine Learning in Astronomy: a practical overview}",
      journal = {arXiv e-prints},
         year = 2019,
        month = apr,
          eid = {arXiv:1904.07248},
        pages = {arXiv:1904.07248},
          doi = {10.48550/arXiv.1904.07248},
archivePrefix = {arXiv},
       eprint = {1904.07248},
 primaryClass = {astro-ph.IM},
       adsurl = {https://ui.adsabs.harvard.edu/abs/2019arXiv190407248B}
}

@BOOK{morgankeenenkellman1943,
       author = {{Morgan}, William Wilson and {Keenan}, Philip Childs and {Kellman}, Edith},
        title = "{An atlas of stellar spectra, with an outline of spectral classification}",
    publisher = {University of Chicago Press},
         year = 1943,
       adsurl = {https://ui.adsabs.harvard.edu/abs/1943assw.book.....M}
}

@ARTICLE{aerts2021astroseismologyreview,
       author = {{Aerts}, C.},
        title = "{Probing the interior physics of stars through asteroseismology}",
      journal = {Rev. Mod. Phys.},
         year = 2021,
        month = jan,
       volume = {93},
       number = {1},
          eid = {015001},
        pages = {015001},
          doi = {10.1103/RevModPhys.93.015001},
archivePrefix = {arXiv},
       eprint = {1912.12300},
 primaryClass = {astro-ph.SR},
       adsurl = {https://ui.adsabs.harvard.edu/abs/2021RvMP...93a5001A}
}

@INPROCEEDINGS{mignard2008gaiaconsortium,
       author = {{Mignard}, F. and {Bailer-Jones}, C. and {Bastian}, U. and {Drimmel}, R. and {Eyer}, L. and {Katz}, D. and {van Leeuwen}, F. and {Luri}, X. and {O'Mullane}, W. and {Passot}, X. and {Pourbaix}, D. and {Prusti}, T.},
        title = "{Gaia: organisation and challenges for the data processing}",
    booktitle = {A Giant Step: from Milli- to Micro-arcsecond Astrometry},
         year = 2008,
       editor = {{Jin}, W.~J. and {Platais}, I. and {Perryman}, M.~A.~C.},
       volume = {248},
        month = jul,
        pages = {224-230},
          doi = {10.1017/S1743921308019145},
archivePrefix = {arXiv},
       eprint = {0712.0889},
 primaryClass = {astro-ph},
       adsurl = {https://ui.adsabs.harvard.edu/abs/2008IAUS..248..224M}
}

@ARTICLE{evans2023gaps,
       author = {{Evans}, D.~W. and {Eyer}, L. and {Busso}, G. and {Riello}, M. and {De Angeli}, F. and {Burgess}, P.~W. and {Audard}, M. and {Clementini}, G. and {Garofalo}, A. and {Holl}, B. and {Jevardat de Fombelle}, G. and {Lanzafame}, A.~C. and {Lecoeur-Taibi}, I. and {Mowlavi}, N. and {Nienartowicz}, K. and {Palaversa}, L. and {Rimoldini}, L.},
        title = "{Gaia Data Release 3. The Gaia Andromeda Photometric Survey}",
      journal = {\aap},
         year = 2023,
        month = jun,
       volume = {674},
          eid = {A4},
        pages = {A4},
          doi = {10.1051/0004-6361/202244204},
archivePrefix = {arXiv},
       eprint = {2206.05591},
 primaryClass = {astro-ph.IM},
       adsurl = {https://ui.adsabs.harvard.edu/abs/2023A&A...674A...4E}
}

@ARTICLE{hosenie2019crtsmulticlasshierarchical,
       author = {{Hosenie}, Zafiirah and {Lyon}, Robert J. and {Stappers}, Benjamin W. and {Mootoovaloo}, Arrykrishna},
        title = "{Comparing Multiclass, Binary, and Hierarchical Machine Learning Classification schemes for variable stars}",
      journal = {\mnras},
         year = 2019,
        month = oct,
       volume = {488},
       number = {4},
        pages = {4858-4872},
          doi = {10.1093/mnras/stz1999},
archivePrefix = {arXiv},
       eprint = {1907.08189},
 primaryClass = {astro-ph.IM},
       adsurl = {https://ui.adsabs.harvard.edu/abs/2019MNRAS.488.4858H}
}

@ARTICLE{kuegler2015featurelessclassification,
       author = {{K{\"u}gler}, S.~D. and {Gianniotis}, N. and {Polsterer}, K.~L.},
        title = "{Featureless classification of light curves}",
      journal = {\mnras},
         year = 2015,
        month = aug,
       volume = {451},
       number = {4},
        pages = {3385-3392},
          doi = {10.1093/mnras/stv1181},
archivePrefix = {arXiv},
       eprint = {1504.04455},
 primaryClass = {astro-ph.IM},
       adsurl = {https://ui.adsabs.harvard.edu/abs/2015MNRAS.451.3385K}
}

@INPROCEEDINGS{wozniak2001svm,
       author = {{Wo{\'z}niak}, P.~R. and {Akerlof}, C. and {Amrose}, S. and {Brumby}, S. and {Casperson}, D. and {Gisler}, G. and {Kehoe}, R. and {Lee}, B. and {Marshall}, S. and {McGowan}, K.~E. and {McKay}, T. and {Perkins}, S. and {Priedhorsky}, W. and {Rykoff}, E. and {Smith}, D.~A. and {Theiler}, J. and {Vestrand}, W.~T. and {Wren}, J. and {ROTSE Collaboration}},
        title = "{Classification of ROTSE Variable Stars using Machine Learning}",
    booktitle = {American Astronomical Society Meeting Abstracts},
         year = 2001,
       series = {American Astronomical Society Meeting Abstracts},
       volume = {199},
        month = dec,
          eid = {130.04},
        pages = {130.04},
       adsurl = {https://ui.adsabs.harvard.edu/abs/2001AAS...19913004W}
}

@ARTICLE{wozniak2004svm,
       author = {{Wo{\'z}niak}, P.~R. and {Williams}, S.~J. and {Vestrand}, W.~T. and {Gupta}, V.},
        title = "{Identifying Red Variables in the Northern Sky Variability Survey}",
      journal = {\aj},
         year = 2004,
        month = dec,
       volume = {128},
       number = {6},
        pages = {2965-2976},
          doi = {10.1086/425526},
       adsurl = {https://ui.adsabs.harvard.edu/abs/2004AJ....128.2965W}
}

@ARTICLE{brett2004som,
       author = {{Brett}, David R. and {West}, Richard G. and {Wheatley}, Peter J.},
        title = "{The automated classification of astronomical light curves using Kohonen self-organizing maps}",
      journal = {\mnras},
         year = 2004,
        month = sep,
       volume = {353},
       number = {2},
        pages = {369-376},
          doi = {10.1111/j.1365-2966.2004.08093.x},
archivePrefix = {arXiv},
       eprint = {astro-ph/0408118},
 primaryClass = {astro-ph},
       adsurl = {https://ui.adsabs.harvard.edu/abs/2004MNRAS.353..369B}
}

@ARTICLE{belokurov2004neuralnetworks,
       author = {{Belokurov}, Vasily and {Evans}, N. Wyn and {Le Du}, Yann},
        title = "{Light-curve classification in massive variability surveys - II. Transients towards the Large Magellanic Cloud}",
      journal = {\mnras},
         year = 2004,
        month = jul,
       volume = {352},
       number = {1},
        pages = {233-242},
          doi = {10.1111/j.1365-2966.2004.07917.x},
archivePrefix = {arXiv},
       eprint = {astro-ph/0404232},
 primaryClass = {astro-ph},
       adsurl = {https://ui.adsabs.harvard.edu/abs/2004MNRAS.352..233B}
}

@ARTICLE{bailey2007sne,
       author = {{Bailey}, S. and {Aragon}, C. and {Romano}, R. and {Thomas}, R.~C. and {Weaver}, B.~A. and {Wong}, D.},
        title = "{How to Find More Supernovae with Less Work: Object Classification Techniques for Difference Imaging}",
      journal = {\apj},
         year = 2007,
        month = aug,
       volume = {665},
       number = {2},
        pages = {1246-1253},
          doi = {10.1086/519832},
archivePrefix = {arXiv},
       eprint = {0705.0493},
 primaryClass = {astro-ph},
       adsurl = {https://ui.adsabs.harvard.edu/abs/2007ApJ...665.1246B}
}

@ARTICLE{wyrzykowski2003neuralnetworks,
       author = {{Wyrzykowski}, L. and {Udalski}, A. and {Kubiak}, M. and {Szymanski}, M. and {Zebrun}, K. and {Soszynski}, I. and {Wozniak}, P.~R. and {Pietrzynski}, G. and {Szewczyk}, O.},
        title = "{The Optical Gravitational Lensing Experiment. Eclipsing Binary Stars in the Large Magellanic Cloud}",
      journal = {\actaa},
         year = 2003,
        month = mar,
       volume = {53},
        pages = {1-25},
          doi = {10.48550/arXiv.astro-ph/0304458},
archivePrefix = {arXiv},
       eprint = {astro-ph/0304458},
 primaryClass = {astro-ph},
       adsurl = {https://ui.adsabs.harvard.edu/abs/2003AcA....53....1W}
}

@ARTICLE{debosscher2007methodology,
       author = {{Debosscher}, J. and {Sarro}, L.~M. and {Aerts}, C. and {Cuypers}, J. and {Vandenbussche}, B. and {Garrido}, R. and {Solano}, E.},
        title = "{Automated supervised classification of variable stars. I. Methodology}",
      journal = {\aap},
         year = 2007,
        month = dec,
       volume = {475},
       number = {3},
        pages = {1159-1183},
          doi = {10.1051/0004-6361:20077638},
archivePrefix = {arXiv},
       eprint = {0711.0703},
 primaryClass = {astro-ph},
       adsurl = {https://ui.adsabs.harvard.edu/abs/2007A&A...475.1159D}
}

@ARTICLE{sarro2009ogleapplication,
       author = {{Sarro}, L.~M. and {Debosscher}, J. and {L{\'o}pez}, M. and {Aerts}, C.},
        title = "{Automated supervised classification of variable stars. II. Application to the OGLE database}",
      journal = {\aap},
         year = 2009,
        month = feb,
       volume = {494},
       number = {2},
        pages = {739-768},
          doi = {10.1051/0004-6361:200809918},
archivePrefix = {arXiv},
       eprint = {0806.3386},
 primaryClass = {astro-ph},
       adsurl = {https://ui.adsabs.harvard.edu/abs/2009A&A...494..739S}
}

@ARTICLE{karpenka2013sneshallownn,
       author = {{Karpenka}, N.~V. and {Feroz}, F. and {Hobson}, M.~P.},
        title = "{A simple and robust method for automated photometric classification of supernovae using neural networks}",
      journal = {\mnras},
         year = 2013,
        month = feb,
       volume = {429},
       number = {2},
        pages = {1278-1285},
          doi = {10.1093/mnras/sts412},
archivePrefix = {arXiv},
       eprint = {1208.1264},
 primaryClass = {astro-ph.CO},
       adsurl = {https://ui.adsabs.harvard.edu/abs/2013MNRAS.429.1278K}
}

@ARTICLE{hambleton2023lsstroadmap,
       author = {{Hambleton}, Kelly M. and {Bianco}, Federica B. and {Street}, Rachel and {Bell}, Keaton and {Buckley}, David and {Graham}, Melissa and {Hernitschek}, Nina and {Lund}, Michael B. and {Mason}, Elena and {Pepper}, Joshua and {Pr{\v{s}}a}, Andrej and {Rabus}, Markus and {Raiteri}, Claudia M. and {Szab{\'o}}, R{\'o}bert and {Szkody}, Paula and {Andreoni}, Igor and {Antoniucci}, Simone and {Balmaverde}, Barbara and {Bellm}, Eric and {Bonito}, Rosaria and {Bono}, Giuseppe and {Botticella}, Maria Teresa and {Brocato}, Enzo and {Bu{\v{c}}ar Bricman}, Katja and {Cappellaro}, Enrico and {Carnerero}, Maria Isabel and {Chornock}, Ryan and {Clarke}, Riley and {Cowperthwaite}, Phil and {Cucchiara}, Antonino and {D'Ammando}, Filippo and {Dage}, Kristen C. and {Dall'Ora}, Massimo and {Davenport}, James R.~A. and {de Martino}, Domitilla and {de Somma}, Giulia and {Di Criscienzo}, Marcella and {Di Stefano}, Rosanne and {Drout}, Maria and {Fabrizio}, Michele and {Fiorentino}, Giuliana and {Gandhi}, Poshak and {Garofalo}, Alessia and {Giannini}, Teresa and {Gomboc}, Andreja and {Greggio}, Laura and {Hartigan}, Patrick and {Hundertmark}, Markus and {Johnson}, Elizabeth and {Johnson}, Michael and {Jurkic}, Tomislav and {Khakpash}, Somayeh and {Leccia}, Silvio and {Li}, Xiaolong and {Magurno}, Davide and {Malanchev}, Konstantin and {Marconi}, Marcella and {Margutti}, Raffaella and {Marinoni}, Silvia and {Mauron}, Nicolas and {Molinaro}, Roberto and {M{\"o}ller}, Anais and {Moniez}, Marc and {Muraveva}, Tatiana and {Musella}, Ilaria and {Ngeow}, Chow-Choong and {Pastorello}, Andrea and {Petrecca}, Vincenzo and {Piranomonte}, Silvia and {Ragosta}, Fabio and {Reguitti}, Andrea and {Righi}, Chiara and {Ripepi}, Vincenzo and {Rivera Sandoval}, Liliana and {Stassun}, Keivan G. and {Stroh}, Michael and {Terreran}, Giacomo and {Trimble}, Virginia and {Tsapras}, Yiannis and {van Velzen}, Sjoert and {Venuti}, Laura and {Vink}, Jorick S.},
        title = "{Rubin Observatory LSST Transients and Variable Stars Roadmap}",
      journal = {\pasp},
         year = 2023,
        month = oct,
       volume = {135},
       number = {1052},
          eid = {105002},
        pages = {105002},
          doi = {10.1088/1538-3873/acdb9a},
archivePrefix = {arXiv},
       eprint = {2208.04499},
 primaryClass = {astro-ph.IM},
       adsurl = {https://ui.adsabs.harvard.edu/abs/2023PASP..135j5002H}
}

@ARTICLE{szklenar2020ogleimagebasedclassif,
       author = {{Szklen{\'a}r}, T. and {B{\'o}di}, A. and {Tarczay-Neh{\'e}z}, D. and {Vida}, K. and {Marton}, G. and {Mez{\H{o}}}, Gy. and {Forr{\'o}}, A. and {Szab{\'o}}, R.},
        title = "{Image-based Classification of Variable Stars: First Results from Optical Gravitational Lensing Experiment Data}",
      journal = {\apjl},
         year = 2020,
        month = jul,
       volume = {897},
       number = {1},
          eid = {L12},
        pages = {L12},
          doi = {10.3847/2041-8213/ab9ca4},
archivePrefix = {arXiv},
       eprint = {2006.07614},
 primaryClass = {astro-ph.SR},
       adsurl = {https://ui.adsabs.harvard.edu/abs/2020ApJ...897L..12S}
}

@ARTICLE{kessler2019plasticcsims,
       author = {{Kessler}, R. and {Narayan}, G. and {Avelino}, A. and {Bachelet}, E. and {Biswas}, R. and {Brown}, P.~J. and {Chernoff}, D.~F. and {Connolly}, A.~J. and {Dai}, M. and {Daniel}, S. and {Di Stefano}, R. and {Drout}, M.~R. and {Galbany}, L. and {Gonz{\'a}lez-Gait{\'a}n}, S. and {Graham}, M.~L. and {Hlo{\v{z}}ek}, R. and {Ishida}, E.~E.~O. and {Guillochon}, J. and {Jha}, S.~W. and {Jones}, D.~O. and {Mandel}, K.~S. and {Muthukrishna}, D. and {O'Grady}, A. and {Peters}, C.~M. and {Pierel}, J.~R. and {Ponder}, K.~A. and {Pr{\v{s}}a}, A. and {Rodney}, S. and {Villar}, V.~A. and {LSST Dark Energy Science Collaboration} and {Transient and Variable Stars Science Collaboration}},
        title = "{Models and Simulations for the Photometric LSST Astronomical Time Series Classification Challenge (PLAsTiCC)}",
      journal = {\pasp},
         year = 2019,
        month = sep,
       volume = {131},
       number = {1003},
        pages = {094501},
          doi = {10.1088/1538-3873/ab26f1},
archivePrefix = {arXiv},
       eprint = {1903.11756},
 primaryClass = {astro-ph.HE},
       adsurl = {https://ui.adsabs.harvard.edu/abs/2019PASP..131i4501K}
}

@inproceedings{grinsztajn2022tree,
  title={Why do tree-based models still outperform deep learning on typical tabular data?},
  author={Grinsztajn, L{\'e}o and Oyallon, Edouard and Varoquaux, Ga{\"e}l},
  booktitle={Advances in Neural Information Processing Systems 35 (NeurIPS 2022)},
  publisher = {Curran Associates, Inc.},
  pages={507--520},
  year={2022},
  archivePrefix = {arXiv},
       eprint = {2207.08815},
 primaryClass = {cs.LG}
}

@inproceedings{chen2016xgboost,
  title="{{XGBoost}: A scalable tree boosting system}",
  author={Chen, Tianqi and Guestrin, Carlos},
  booktitle={Proceedings of the 22nd ACM SIGKDD international conference on knowledge discovery and data mining},
  publisher = {Association for Computing Machinery},
  address = {New York},
  doi = {10.1145/2939672.2939785},
  pages={785--794},
  year = {2016}
}

@article{breiman2001random,
  title={Random forests},
  author={Breiman, Leo},
  journal={Mach. Learn.},
  volume={45},
  pages={5--32},
  year={2001},
  doi={10.1023/A:1010933404324},
  publisher={Springer}
}

@ARTICLE{healy2024ztfvariables,
       author = {{Healy}, Brian F. and {Coughlin}, Michael W. and {Mahabal}, Ashish A. and {Jegou du Laz}, Theophile and {Drake}, Andrew and {Graham}, Matthew J. and {Hillenbrand}, Lynne A. and {van Roestel}, Jan and {Szkody}, Paula and {Zielske}, LeighAnna and {Guiga}, Mohammed and {Hassan}, Muhammad Yusuf and {Hughes}, Jill L. and {Nir}, Guy and {Parikh}, Saagar and {Park}, Sungmin and {Purohit}, Palak and {Rebbapragada}, Umaa and {Reed}, Draco and {Warshofsky}, Daniel and {Wold}, Avery and {Bloom}, Joshua S. and {Masci}, Frank J. and {Riddle}, Reed and {Smith}, Roger},
        title = "{The ZTF Source Classification Project. III. A Catalog of Variable Sources}",
      journal = {\apjs},
         year = 2024,
        month = may,
       volume = {272},
       number = {1},
          eid = {14},
        pages = {14},
          doi = {10.3847/1538-4365/ad33c6},
archivePrefix = {arXiv},
       eprint = {2312.00143},
 primaryClass = {astro-ph.IM},
       adsurl = {https://ui.adsabs.harvard.edu/abs/2024ApJS..272...14H}
}

@ARTICLE{richards2012calibratedasas,
       author = {{Richards}, Joseph W. and {Starr}, Dan L. and {Miller}, Adam A. and {Bloom}, Joshua S. and {Butler}, Nathaniel R. and {Brink}, Henrik and {Crellin-Quick}, Arien},
        title = "{Construction of a Calibrated Probabilistic Classification Catalog: Application to 50k Variable Sources in the All-Sky Automated Survey}",
      journal = {\apjs},
         year = 2012,
        month = dec,
       volume = {203},
       number = {2},
          eid = {32},
        pages = {32},
          doi = {10.1088/0067-0049/203/2/32},
archivePrefix = {arXiv},
       eprint = {1204.4180},
 primaryClass = {astro-ph.IM},
       adsurl = {https://ui.adsabs.harvard.edu/abs/2012ApJS..203...32R}
}

@ARTICLE{bailerjones2008dsc,
       author = {{Bailer-Jones}, C.~A.~L. and {Smith}, K.~W. and {Tiede}, C. and {Sordo}, R. and {Vallenari}, A.},
        title = "{Finding rare objects and building pure samples: probabilistic quasar classification from low-resolution Gaia spectra}",
      journal = {\mnras},
         year = 2008,
        month = dec,
       volume = {391},
       number = {4},
        pages = {1838-1853},
          doi = {10.1111/j.1365-2966.2008.13983.x},
       adsurl = {https://ui.adsabs.harvard.edu/abs/2008MNRAS.391.1838B}
}

@ARTICLE{ishida2019spectroscopicactivelearning,
       author = {{Ishida}, E.~E.~O. and {Beck}, R. and {Gonz{\'a}lez-Gait{\'a}n}, S. and {de Souza}, R.~S. and {Krone-Martins}, A. and {Barrett}, J.~W. and {Kennamer}, N. and {Vilalta}, R. and {Burgess}, J.~M. and {Quint}, B. and {Vitorelli}, A.~Z. and {Mahabal}, A. and {Gangler}, E. and {COIN Collaboration}},
        title = "{Optimizing spectroscopic follow-up strategies for supernova photometric classification with active learning}",
      journal = {\mnras},
         year = 2019,
        month = feb,
       volume = {483},
       number = {1},
        pages = {2-18},
          doi = {10.1093/mnras/sty3015},
archivePrefix = {arXiv},
       eprint = {1804.03765},
 primaryClass = {astro-ph.IM},
       adsurl = {https://ui.adsabs.harvard.edu/abs/2019MNRAS.483....2I}
}

@inproceedings{blum1998cotraining,
  title="{Combining labeled and unlabeled data with co-training}",
  author={Blum, Avrim and Mitchell, Tom},
  booktitle={Proceedings of the eleventh annual conference on computational learning theory},
  publisher = {Association for Computing Machinery},
  address = {New York},
  doi = {10.1145/279943.279962},
  pages={92--100},
  year={1998}
}

@ARTICLE{debosscher2009corot,
       author = {{Debosscher}, J. and {Sarro}, L.~M. and {L{\'o}pez}, M. and {Deleuil}, M. and {Aerts}, C. and {Auvergne}, M. and {Baglin}, A. and {Baudin}, F. and {Chadid}, M. and {Charpinet}, S. and {Cuypers}, J. and {De Ridder}, J. and {Garrido}, R. and {Hubert}, A.~M. and {Janot-Pacheco}, E. and {Jorda}, L. and {Kaiser}, A. and {Kallinger}, T. and {Kollath}, Z. and {Maceroni}, C. and {Mathias}, P. and {Michel}, E. and {Moutou}, C. and {Neiner}, C. and {Ollivier}, M. and {Samadi}, R. and {Solano}, E. and {Surace}, C. and {Vandenbussche}, B. and {Weiss}, W.~W.},
        title = "{Automated supervised classification of variable stars in the CoRoT programme. Method and application to the first four exoplanet fields}",
      journal = {\aap},
         year = 2009,
        month = oct,
       volume = {506},
       number = {1},
        pages = {519-534},
          doi = {10.1051/0004-6361/200911618},
       adsurl = {https://ui.adsabs.harvard.edu/abs/2009A&A...506..519D}
}

@ARTICLE{iwanek2019spottedstars,
       author = {{Iwanek}, P. and {Soszy{\'n}ski}, I. and {Skowron}, J. and {Udalski}, A. and {St{\k{e}}pie{\'n}}, K. and {Koz{\l}owski}, S. and {Mr{\'o}z}, P. and {Poleski}, R. and {Skowron}, D. and {Szyma{\'n}ski}, M.~K. and {Pietrukowicz}, P. and {Ulaczyk}, K. and {Wyrzykowski}, {\L}. and {Kruszy{\'n}ska}, K. and {Rybicki}, K.},
        title = "{12,660 Spotted Stars toward the OGLE Galactic Bulge Fields}",
      journal = {\apj},
         year = 2019,
        month = jul,
       volume = {879},
       number = {2},
          eid = {114},
        pages = {114},
          doi = {10.3847/1538-4357/ab23f6},
archivePrefix = {arXiv},
       eprint = {1903.05651},
 primaryClass = {astro-ph.SR},
       adsurl = {https://ui.adsabs.harvard.edu/abs/2019ApJ...879..114I}
}

@ARTICLE{brink2013realbogus,
       author = {{Brink}, Henrik and {Richards}, Joseph W. and {Poznanski}, Dovi and {Bloom}, Joshua S. and {Rice}, John and {Negahban}, Sahand and {Wainwright}, Martin},
        title = "{Using machine learning for discovery in synoptic survey imaging data}",
      journal = {\mnras},
         year = 2013,
        month = oct,
       volume = {435},
       number = {2},
        pages = {1047-1060},
          doi = {10.1093/mnras/stt1306},
archivePrefix = {arXiv},
       eprint = {1209.3775},
 primaryClass = {astro-ph.IM},
       adsurl = {https://ui.adsabs.harvard.edu/abs/2013MNRAS.435.1047B}
}

@ARTICLE{iwanek2022miras,
       author = {{Iwanek}, Patryk and {Soszy{\'n}ski}, Igor and {Koz{\l}owski}, Szymon and {Poleski}, Rados{\l}aw and {Pietrukowicz}, Pawe{\l} and {Skowron}, Jan and {Wrona}, Marcin and {Mr{\'o}z}, Przemys{\l}aw and {Udalski}, Andrzej and {Szyma{\'n}ski}, Micha{\l} K. and {Skowron}, Dorota M. and {Ulaczyk}, Krzysztof and {Gromadzki}, Mariusz and {Rybicki}, Krzysztof and {Ratajczak}, Milena},
        title = "{The OGLE Collection of Variable Stars: Nearly 66,000 Mira Stars in the Milky Way}",
      journal = {\apjs},
         year = 2022,
        month = jun,
       volume = {260},
       number = {2},
          eid = {46},
        pages = {46},
          doi = {10.3847/1538-4365/ac6676},
archivePrefix = {arXiv},
       eprint = {2203.16552},
 primaryClass = {astro-ph.SR},
       adsurl = {https://ui.adsabs.harvard.edu/abs/2022ApJS..260...46I}
}

@ARTICLE{jamal2020neuralarchitectures,
       author = {{Jamal}, Sara and {Bloom}, Joshua S.},
        title = "{On Neural Architectures for Astronomical Time-series Classification with Application to Variable Stars}",
      journal = {\apjs},
         year = 2020,
        month = oct,
       volume = {250},
       number = {2},
          eid = {30},
        pages = {30},
          doi = {10.3847/1538-4365/aba8ff},
archivePrefix = {arXiv},
       eprint = {2003.08618},
 primaryClass = {astro-ph.IM},
       adsurl = {https://ui.adsabs.harvard.edu/abs/2020ApJS..250...30J}
}

@ARTICLE{naul2018rnnsvariablestars,
       author = {{Naul}, Brett and {Bloom}, Joshua S. and {P{\'e}rez}, Fernando and {van der Walt}, St{\'e}fan},
        title = "{A recurrent neural network for classification of unevenly sampled variable stars}",
      journal = {Nature Astronomy},
         year = 2018,
        month = nov,
       volume = {2},
        pages = {151-155},
          doi = {10.1038/s41550-017-0321-z},
archivePrefix = {arXiv},
       eprint = {1711.10609},
 primaryClass = {astro-ph.IM},
       adsurl = {https://ui.adsabs.harvard.edu/abs/2018NatAs...2..151N}
}

@ARTICLE{cabreravives2024alercetransformers,
       author = {{Cabrera-Vives}, G. and {Moreno-Cartagena}, D. and {Astorga}, N. and {Reyes-Jainaga}, I. and {F{\"o}rster}, F. and {Huijse}, P. and {Arredondo}, J. and {Mu{\~n}oz Arancibia}, A.~M. and {Bayo}, A. and {Catelan}, M. and {Est{\'e}vez}, P.~A. and {S{\'a}nchez-S{\'a}ez}, P. and {{\'A}lvarez}, A. and {Castellanos}, P. and {Gallardo}, P. and {Moya}, A. and {Rodriguez-Mancini}, D.},
        title = "{ATAT: Astronomical Transformer for time series and Tabular data}",
      journal = {\aap},
         year = 2024,
        month = sep,
       volume = {689},
          eid = {A289},
        pages = {A289},
          doi = {10.1051/0004-6361/202449475},
archivePrefix = {arXiv},
       eprint = {2405.03078},
 primaryClass = {astro-ph.IM},
       adsurl = {https://ui.adsabs.harvard.edu/abs/2024A&A...689A.289C}
}

@ARTICLE{nun2015fats,
       author = {{Nun}, Isadora and {Protopapas}, Pavlos and {Sim}, Brandon and {Zhu}, Ming and {Dave}, Rahul and {Castro}, Nicolas and {Pichara}, Karim},
        title = "{FATS: Feature Analysis for Time Series}",
      journal = {arXiv e-prints},
         year = 2015,
        month = may,
          eid = {arXiv:1506.00010},
        pages = {arXiv:1506.00010},
          doi = {10.48550/arXiv.1506.00010},
archivePrefix = {arXiv},
       eprint = {1506.00010},
 primaryClass = {astro-ph.IM},
       adsurl = {https://ui.adsabs.harvard.edu/abs/2015arXiv150600010N}
}

@ARTICLE{rimoldini2023gaiadr3,
       author = {{Rimoldini}, Lorenzo and {Holl}, Berry and {Gavras}, Panagiotis and {Audard}, Marc and {De Ridder}, Joris and {Mowlavi}, Nami and {Nienartowicz}, Krzysztof and {Jevardat de Fombelle}, Gr{\'e}gory and {Lecoeur-Ta{\"\i}bi}, Isabelle and {Karbevska}, Lea and {Evans}, Dafydd W. and {{\'A}brah{\'a}m}, P{\'e}ter and {Carnerero}, Maria I. and {Clementini}, Gisella and {Distefano}, Elisa and {Garofalo}, Alessia and {Garc{\'\i}a-Lario}, Pedro and {Gomel}, Roy and {Klioner}, Sergei A. and {Kruszy{\'n}ska}, Katarzyna and {Lanzafame}, Alessandro C. and {Lebzelter}, Thomas and {Marton}, G{\'a}bor and {Mazeh}, Tsevi and {Molinaro}, Roberto and {Panahi}, Aviad and {Raiteri}, Claudia M. and {Ripepi}, Vincenzo and {Szabados}, L{\'a}szl{\'o} and {Teyssier}, David and {Trabucchi}, Michele and {Wyrzykowski}, {\L}ukasz and {Zucker}, Shay and {Eyer}, Laurent},
        title = "{Gaia Data Release 3. All-sky classification of 12.4 million variable sources into 25 classes}",
      journal = {\aap},
         year = 2023,
        month = jun,
       volume = {674},
          eid = {A14},
        pages = {A14},
          doi = {10.1051/0004-6361/202245591},
archivePrefix = {arXiv},
       eprint = {2211.17238},
 primaryClass = {astro-ph.GA},
       adsurl = {https://ui.adsabs.harvard.edu/abs/2023A&A...674A..14R}
}

@inproceedings{cheeseman1996autoclass,
author = {Cheeseman, Peter and Stutz, John},
title = "{Bayesian classification (AutoClass): theory and results}",
year = {1996},
editor = {Usama M. Fayyad and others},
publisher = {American Association for Artificial Intelligence},
address = {Menlo Park, CA},
booktitle = {Advances in Knowledge Discovery and Data Mining},
pages = {153–180},
numpages = {28}
}

@inproceedings{lundberg2017shap,
author = {Lundberg, Scott M. and Lee, Su-In},
title = "{A unified approach to interpreting model predictions}",
year = {2017},
isbn = {9781510860964},
publisher = {Curran Associates, Inc.},
booktitle = {Advances in Neural Information Processing Systems 30 (NIPS 2017)},
editor = {I. Guyon and others},
pages = {4768–4777},
numpages = {10},
location = {Long Beach, California, USA},
 url = {https://proceedings.neurips.cc/paper_files/paper/2017/file/8a20a8621978632d76c43dfd28b67767-Paper.pdf}
}

@ARTICLE{naul2016cesium,
       author = {{Naul}, Brett and {van der Walt}, St{\'e}fan and {Crellin-Quick}, Arien and {Bloom}, Joshua S. and {P{\'e}rez}, Fernando},
        title = "{cesium: Open-Source Platform for Time-Series Inference}",
      journal = {arXiv e-prints},
         year = 2016,
        month = sep,
          eid = {arXiv:1609.04504},
        pages = {arXiv:1609.04504},
          doi = {10.48550/arXiv.1609.04504},
archivePrefix = {arXiv},
       eprint = {1609.04504},
 primaryClass = {cs.MS},
       adsurl = {https://ui.adsabs.harvard.edu/abs/2016arXiv160904504N}
}

@ARTICLE{monsalves2024oglecnns,
       author = {{Monsalves}, N. and {Jaque Arancibia}, M. and {Bayo}, A. and {S{\'a}nchez-S{\'a}ez}, P. and {Angeloni}, R. and {Damke}, G. and {Segura Van de Perre}, J.},
        title = "{Application of Convolutional Neural Networks to time domain astrophysics. 2D image analysis of OGLE light curves}",
      journal = {\aap},
         year = 2024,
        month = nov,
       volume = {691},
          eid = {A106},
        pages = {A106},
          doi = {10.1051/0004-6361/202449995},
archivePrefix = {arXiv},
       eprint = {2408.11960},
 primaryClass = {astro-ph.IM},
       adsurl = {https://ui.adsabs.harvard.edu/abs/2024A&A...691A.106M}
}

@inproceedings{mahabal2017dmdt,
  title={Deep-learnt classification of light curves},
  author={Mahabal, Ashish and Sheth, Kshiteej and Gieseke, Fabian and Pai, Akshay and Djorgovski, S George and Drake, Andrew J and Graham, Matthew J},
  booktitle={2017 IEEE symposium series on computational intelligence (SSCI)},
  pages={1--8},
  year={2017},
  organization={IEEE}
}

@article{breiman1996stacked,
  title={Stacked regressions},
  author={Breiman, Leo},
  journal={Mach. Learn.},
  volume={24},
  pages={49--64},
  year={1996},
  doi={10.1007/BF00117832},
  publisher={Springer}
}
